\documentclass[a4paper,11pt,reqno,english]{amsart}
\usepackage[utf8]{inputenc}
\usepackage{mathrsfs}
\usepackage{dsfont}
\usepackage{amsmath}
\usepackage{amssymb}
\usepackage{amsthm}
\usepackage{amsfonts}
\usepackage{amstext}
\usepackage{amsopn}
\usepackage{amsxtra}
\usepackage[foot]{amsaddr}
\usepackage{dsfont}
\usepackage{color}
\usepackage{esint}
\usepackage{graphicx}
\usepackage{thmtools}
\usepackage[margin=3cm]{geometry}
\usepackage[iso]{isodate}
\usepackage{xcolor}
\usepackage{todonotes}
\setuptodonotes{inline}
\usepackage[shortlabels]{enumitem}
\usepackage{bbm}
\usepackage{braket}
\usepackage{hyperref}
\usepackage[capitalise,sort]{cleveref}
\hypersetup{hypertexnames=false}
\AtBeginEnvironment{appendices}{\crefalias{section}{appendix}}

\usetikzlibrary{decorations.pathreplacing, patterns, hobby}

\usepackage{chngcntr}
\counterwithin{figure}{section}
\counterwithin{equation}{section}
\counterwithin{table}{section}

\usepackage[style=alphabetic,
  sorting = nyt,
  sortcites=true,
  giveninits=true,
  date=year,
  isbn=false,
  maxbibnames=99,
  maxalphanames=4,
  backend=biber]{biblatex}
\DeclareFieldFormat*{titlecase}{\MakeSentenceCase{#1}}

\DeclareSourcemap{
  \maps[datatype=bibtex]{
    \map[overwrite]{
      \step[fieldsource=doi, final]
      \step[fieldset=url, null]
      \step[fieldset=eprint, null]
    }  
  }
}

\DeclareSourcemap{
  \maps[datatype=bibtex, overwrite]{
    \map{
      \step[fieldset=language, null]
      \step[fieldset=month, null]
      \step[fieldset=urldate, null]
    }
  }
}

\AtEveryBibitem{%
  \clearlist{language}%
  \clearlist{month}%
  \clearlist{urldate}%
  \clearfield{urldate}%
  \ifentrytype{inproceedings}
    {\clearlist{booktitle}%
     \clearlist{publisher}%
     \clearlist{location}}
}

\renewbibmacro{in:}{}

\DeclareFieldFormat[misc]{title}{\mkbibquote{#1}}
\DeclareFieldFormat[article,inproceedings]{volume}{\mkbibbold{#1}}
\DeclareFieldFormat[inproceedings]{series}{\mkbibitalic{#1}}
\DeclareFieldFormat{titlecase}{#1}
\renewcommand*{\bibfont}{\footnotesize}
\appto\bibfont{\setlength{\emergencystretch}{2em}}

\usepackage{seqsplit}
\usepackage[notcite,notref,final]{showkeys}

\ExplSyntaxOn
\renewcommand*\showkeyslabelformat[1]{%
\setlength{\fboxsep}{2pt}%
\fbox{\parbox[t]{2.3cm}{%
\raggedright
\normalfont
\scriptsize
\ttfamily
\str_map_inline:nn{#1}{##1\hspace{0pt}}%
}}}%
\ExplSyntaxOff

\theoremstyle{plain}

\newtheorem{theorem}{Theorem}[section]
\newtheorem{corollary}[theorem]{Corollary}
\newtheorem{lemma}[theorem]{Lemma}
\newtheorem{proposition}[theorem]{Proposition}
\theoremstyle{definition}
\newtheorem{notation}[theorem]{Notation}

\newtheorem{remark}[theorem]{Remark}
\newtheorem{definition}[theorem]{Definition}
\newtheorem{assumption}[theorem]{Assumption}
\newtheorem{example}[theorem]{Example}

\newtheorem{'definition}[theorem]{``Definition''}
\newtheorem{'proposition}[theorem]{``Proposition''}

\crefname{assumption}{Assumption}{Assumptions}

\newcommand{\R}{\mathbb{R}}
\newcommand{\Z}{\mathbb{Z}}
\newcommand{\C}{\mathbb{C}}

\newcommand{\bS}{\mathbb{S}}

\newcommand{\dps}{\displaystyle}
\newcommand{\ii}{\infty}

\newcommand{\cS}{\mathcal{S}}

\newcommand{\cP}{\mathcal{P}}
\newcommand{\cT}{\mathcal{T}}
\newcommand{\cA}{\mathcal{A}}
\newcommand{\cQ}{\mathcal{Q}}
\newcommand{\cV}{\mathcal{V}}

\newcommand{\cM}{\mathcal{M}}

\newcommand{\cB}{\mathcal{B}}

\newcommand{\cK}{\mathcal{K}}

\newcommand{\cF}{\mathcal{F}}
\newcommand{\cG}{\mathcal{G}}
\newcommand{\cN}{\mathcal{N}}

\newcommand{\cH}{\mathcal{H}}
\newcommand{\cL}{\mathcal{L}}

\newcommand{\mfh}{\mathfrak{h}}

\newcommand\pscal[1]{{\ensuremath{\left\langle #1 \right\rangle}}}
\newcommand{\norm}[1]{ \left\| #1 \right\|}
\newcommand{\snorm}[1]{ \| #1 \|}
\newcommand{\abs}[1]{{\left | #1 \right |}}
\newcommand{\nnorm}[1]{{\left\vert\kern-0.25ex\left\vert\kern-0.25ex\left\vert #1 
    \right\vert\kern-0.25ex\right\vert\kern-0.25ex\right\vert}}

\DeclareMathOperator{\Tr}{Tr}

\let\Re\relax
\let\Im\relax
\DeclareMathOperator{\Im}{Im}
\DeclareMathOperator{\Re}{Re}

\renewcommand{\geq}{\geqslant}
\renewcommand{\leq}{\leqslant}
\renewcommand{\hat}{\widehat}
\renewcommand{\tilde}{\widetilde}

\newcommand{\eps}{\varepsilon}

\newcommand{\nn}{\nonumber}
\newcommand{\rd}{\mathrm{d}}
\newcommand{\dx}{\rd x}

\newcommand{\boldphi}{{\boldsymbol{\varphi}}}

\title[Geometric Kohn--Sham equations]{Well-posedness of the geometric time-dependent Kohn--Sham equations on the torus}

\date{\today.}

\author[A.~B.~Lauritsen]{Asbjørn~Bækgaard~Lauritsen$^*$}
\email{$^*$lauritsen@ceremade.dauphine.fr}

\author[M.~Lewin]{Mathieu~Lewin$^\dagger$}
\email{$^\dagger$mathieu.lewin@math.cnrs.fr}

\author[J.~Oldenburg]{Jakob~Oldenburg$^\ddagger$}
\email{$^\ddagger$jakob.oldenburg@cnrs.fr}

\address{$^*$$^\dagger$$^\ddagger$CEREMADE, CNRS, Université Paris-Dauphine, PSL Research University, Place de Lattre de Tassigny, 75016 Paris, France}

\allowdisplaybreaks

\begin{document}

\begin{abstract} 
The geometric time-dependent Kohn--Sham equations form a system of coupled degenerate quasi-linear Schrödinger equations; the principal symbol is a non-invertible matrix for all $x$ and $t$, and they exhibit a loss of derivatives. 
This model arises from adding a nonlinear imaginary potential to a linear Schrödinger equation. This imaginary potential can be interpreted as a Lagrange multiplier chosen to enforce that the particle density coincides with any function prescribed in advance as is appropriate for time-dependent density functional theory.
We prove well-posedness using a Nash--Moser iteration scheme to handle the loss of derivatives, together with a topological deformation argument to control the degeneracy of the principal symbol. 
\end{abstract}
\maketitle

\setcounter{tocdepth}{1}
\tableofcontents

\section{Introduction}
The time-dependent many-particle Schrödinger equation governs, in principle, the full dynamics of electrons within atoms and molecules~\cite{Lewin-Spectral}. Its practical use, however, is severely limited by the curse of dimensionality: it is a linear partial differential equation (PDE) posed in space dimension $3N$, where $N$ denotes the number of electrons, so that direct numerical treatment becomes intractable as $N$ grows. A standard approach to circumventing this difficulty is time-dependent density functional theory (TDDFT), based on the Kohn--Sham formalism~\cite{KohSha-PR-65,RunGro-84,ParYan-94,CanFri-DFT,MarUllNogRubBurGro-06,Ullrichs-11,MarMaiNogGroRub-12,vanLeeuwen-99}. Rather than evolving the full many-body wavefunction, the Kohn--Sham equations consist of a system of $N$ coupled nonlinear equations in dimension $3$, describing $N$ fictitious, non-interacting electrons. The main claim of TDDFT is that the nonlinear terms can be chosen so that the Kohn--Sham equations will exactly reproduce the density $\rho(t,x)$ of the exact $N$-particle Schrödinger solution. 

Despite numerous attempts, a rigorous proof of this claim remained elusive for many years \cite{MaiTodWooBur-10,FouLamLewSor-16,DFT-22,vanLeeuwen-99}. The nonlinear Kohn--Sham equations in question exhibit a loss of derivatives, an obstruction that has so far defeated standard fixed-point and energy methods \cite{MaiTodWooBur-10,RugLee-11,RugGiePenLee-12,RugPenLee-15}. In a recent paper~\cite{LauLewOld-V-26_ppt} (see also \cite{LauLewOld-V-short-26_ppt,LauLewOld-V-Sobolev-26_ppt}) we provided the first resolution of this conjecture for electrons evolving on the torus. The classical mean-field problem (Vlasov--Poisson system) \cite{ChaFin-05,Manfredi-20} was also recently solved \cite{Bouedec-26_ppt}.

In this paper, we consider a different model, called the \textbf{geometric Kohn--Sham equations}
\cite{MAQUI_TDDFT-26,MAQUI_finite-26,MAQUI_continuous_long-26}. 
In the standard Kohn--Sham equations, the nonlinearity takes the form of an external potential $V$ applied to the fictitious $N$ electrons. In \cite{MAQUI_TDDFT-26,MAQUI_finite-26,MAQUI_continuous_long-26}, geometric considerations suggested submitting the particles to a \textbf{purely imaginary nonlinear potential $iW$} instead. 
The so-obtained equations have a very different structure compared with the standard Kohn--Sham equations studied in~\cite{LauLewOld-V-26_ppt}. In short, the geometric Kohn--Sham equations take the general matrix form
\begin{equation}
    \boxed{i\partial_t\boldphi=\left(1-\frac{\boldphi\boldphi^*}{|\boldphi|^2}\right)(-\Delta\boldphi)+\cG(t,\boldphi)}
    \label{eq:geometric_KS_vague}
\end{equation}
where $\boldphi = (\varphi_1,\ldots,\varphi_N)$ is the vector of one-body wavefunctions (i.e., orbitals) describing the $N$ independent electrons,
and $\cG$ is a nonlinear functional depending on some other parameters of the model, but which loses at most one derivative of $\boldphi$. The first term on the right side of~\eqref{eq:geometric_KS_vague} means that the Laplacian vector $-\Delta\boldphi(x)$ is projected onto the orthogonal to $\boldphi(x)\in\C^N$ at every point $x$. This projection comes from some geometric considerations that will be explained in Section~\ref{sec:explain_GKS} below. The imaginary potential mentioned above is, essentially, the imaginary part of $\boldphi^*(-\Delta\boldphi)/|\boldphi|^2$. The projection has a zero-eigenvalue and thus, Equation~\eqref{eq:geometric_KS_vague} can be seen as a system of \textbf{degenerate quasi-linear Schrödinger equations displaying a loss of derivatives and no energy conservation}, for which none of the standard works~\cite{LanPopTei-99,Poppenberg-01,KenPonVeg-04,MarMetTat-21,FeoIan-22,Iandoli-24} seem to apply. Degenerate quasi-linear Schrödinger equations have attracted a lot of interest recently~\cite{GerHarMar-19,HarMar-22,JeoOh-26} but so far most works were restricted to particular equations with a Hamiltonian structure in dimension $D=1$.

In this paper we construct solutions to~\eqref{eq:geometric_KS_vague}  by means of a Nash--Moser iteration scheme \cite{Nash-56,Moser-66,Moser-66a} inspired by an implicit function theorem of Zehnder~\cite{Zehnder-75,Zehnder-76}. 
A key ingredient in the analysis of the degenerate term is a topological deformation of the $N$ orbitals. This has the effect of replacing the space-time dependent degeneracy by a constant one, which can be handled more easily. This allows us to control the projection term appearing on the right side and prove the well-posedness of the linearized equation required for the convergence of the Nash--Moser iteration. 

\medskip
\paragraph{\textbf{Structure of the paper.}}
In the next section we quickly describe our main abstract result, that covers any nonlinearity $\cG$ in~\eqref{eq:geometric_KS_vague} losing at most one derivative. In Section~\ref{sec.TDDFT} we apply this abstract result to the equations of TDDFT. The rest of the paper is devoted to the proof of our results. We start with the statement of an abstract Nash--Moser existence result in analytic-type spaces, inspired by the existing literature~\cite{Zehnder-75,Zehnder-76} but particularly tailored to our setting. It might be of independent interest. We then turn to the proof of our main theorem which is divided into many steps for convenience.

\medskip

\paragraph{\textbf{Acknowledgment.}} This work has benefited from French State support managed by ANR under the France 2030 program through the MaQuI CNRS Risky and High-Impact Research program (RI)$^2$ (grant agreement ANR-24-RRII-0001). We thank \'Eric Cancès, Théo Duez, Jari van Gog, \'Eric Séré, and Julien Toulouse for stimulating discussions within this project.

\medskip
\paragraph{\textbf{AI statement.}} Large Language Models (GPT-6.2 Astra and Claude Opus 5.5) were used in the final stage of preparing the manuscript for proofreading. In the process they suggested to introduce \cref{lem.abstract.sequence} to upgrade continuity of the Nash--Moser solutions to Lipschitz continuity.
All the other results of the paper are solely due to the authors.

\section{Main results}
We next describe our main results on the well-posedness of the equation \eqref{eq:geometric_KS_vague}. 
We work in the class of real analytic-in-space functions. Analytic spaces have been used in several works on quasi-linear Schrödinger equations~\cite{Hayashi-90,HayNauPip-00,LanPopTei-99,HarMar-22}. This choice is justified physically for the setting of geometric time-dependent density functional theory (TDDFT) \cite{MAQUI_TDDFT-26,MAQUI_continuous_long-26,LauLewOld-V-26_ppt,LauLewOld-V-short-26_ppt}. Indeed, as we explain later the functional $\cG$ is chosen there to ensure that $|\boldphi(t,x)|^2 = \rho(t,x)$ for a given prescribed density $\rho(t,x)$, often occurring from the dynamics of the true interacting Schrödinger equation. We proved in~\cite{LauLewOld-V-26_ppt} that the latter density is analytic in space whenever the external potential is, even with the (singular) Coulomb interaction between the electrons. Such analytic external potentials model, for instance, extended nuclei and  other simple external electric fields. It is therefore physically natural to work in the class of analytic functions and thus to look for a solution $\boldphi$ that is also analytic.

Throughout this paper we work on the unit $D$-dimensional torus $\Lambda$, which we can think of as $\Lambda=(-1/2,1/2)^D$ with periodic boundary conditions. We now introduce the spaces of analytic functions we shall use.

\begin{definition}[Spaces of analytic functions]\label{def.norms.sigma}
For any $\sigma \geq 0$ and $f\in L^2(\Lambda)$, we define the norm $\norm{f}_\sigma$ by 
\begin{equation*}
\norm{f}_{\sigma}^2
=
\sum_{k\in 2\pi\Z^D} e^{2\sigma|k|} \left(1+ k^2\right)^2 \big|\hat{f}(k)\big|^2
=\norm{e^{\sigma \sqrt{-\Delta}}f}_{H^2}^2. 
\end{equation*}
(We use the convention $\hat f(k) = \int_{\Lambda} f(x) e^{-ik\cdot x} \,\rd x$ for $k\in \Lambda^* = 2\pi \Z^D$ for the Fourier coefficients of a function $f\in L^2(\Lambda)$.) 
We denote the associated Banach space by\footnote{These spaces are in fact algebras, motivating the notation $\cA_\sigma$. The notation here agrees with that of \cite{LauLewOld-V-26_ppt}.} 
\begin{equation*}
    \cA_\sigma 
    = \left\{ f\in L^2(\Lambda) : \norm{f}_\sigma < \infty \right\}. 
\end{equation*}
\end{definition}

Any function $f\in \cA_\sigma$ is real-analytic. More precisely, its Taylor series around any point converges uniformly on any ball of radius $R<\sigma$. Conversely, any real-analytic function whose Taylor series around any point converges uniformly on a ball of radius $R$ is in $\cA_\sigma$ for any $\sigma < R$, see \cite{LauLewOld-V-26_ppt}.

The $H^2$-weight in \cref{def.norms.sigma} naturally arises as the operator domain of the Laplacian. Moreover, in dimensions $D=1,2,3$, $H^2$ is in fact an algebra, which will play an important role in the analysis.

\begin{notation}[Spaces of vectors]    
We use the norms $\norm{\cdot}_\sigma$ and spaces $\cA_\sigma$ for functions taking values in $\C$ as well as vectors, such as $\boldphi$, taking values in $\C^N$, or matrices taking values in $\C^{N\times N}$. 
We use the same notation for all cases and hope this does not create any confusion. More precisely, we use for vectors $\boldphi$ and matrices $A$
$$\norm{\boldphi}_\sigma^2:=\sum_{j=1}^N\norm{\varphi_j}_\sigma^2, 
\qquad \norm{A}_\sigma^2 := \sum_{n,m=1}^N \norm{A_{nm}}_\sigma^2$$
to preserve the Hilbert space structure. 
\end{notation}

We can now state our assumptions on the nonlinear functional $\cG$ and our main theorem. 

\begin{assumption}[Assumptions on $\cG$]
\label{ass.G.abstract}
We assume that $\cG$ is bounded in the neighborhood of any given initial condition $\boldphi_0\in\cA_\sigma$ uniformly on some time interval $[0,T]$, in the following sense: There exist constants $C > 0$, $R_0>0$, $\sigma>0$ and $a \geq 0$ such that for all $0\leq t\leq T$ and $0\leq \sigma' \leq \sigma$
\begin{equation*}
    \norm{\cG(t,\boldphi)}_{\sigma'} \leq C \norm{(1-\Delta)^{a/2} \boldphi}_{\sigma'}
\end{equation*}
for all $\boldphi \in \cA_{\sigma'}$ with $\norm{(1-\Delta)^{a/2}(\boldphi-\boldphi_0)}_{\sigma'} \leq R_0$.
We assume that $\cG$ is continuous in time for fixed $\boldphi$ in this neighborhood of the initial condition, i.e., if $\norm{(1-\Delta)^{a/2}(\boldphi-\boldphi_0)}_{\sigma'} \leq R_0$ we have $\cG(\cdot,\boldphi)\in C^0([0,T];\cA_{\sigma'})$.

Moreover, we assume that $\cG$ is $C^2$ in the direction $\boldphi$ in the sense that it admits a Taylor expansion around any $\boldphi_1$  with a linear operator $F_{t,\boldphi_1}^{(\cG)}$ as 
\begin{equation}
    \cG(t,\boldphi_2) = \cG(t,\boldphi_1) + F_{t,\boldphi_1}^{(\cG)} (\boldphi_2 - \boldphi_1) + \cQ^{(\cG)}(t, \boldphi_2, \boldphi_1)
    \label{eq:linearize_abstract}
\end{equation}
with the bounds 
\begin{align}
    \norm{F_{t,\boldphi_1}^{(\cG)}h}_{\sigma'} & \leq C \norm{(1-\Delta)^{1/2}h}_{\sigma'}
    ,
    \label{eqn.loss.linear.G}
    \\
    \norm{\cQ^{(\cG)}(t,\boldphi_2,\boldphi_1)}_{\sigma'} & \leq C \norm{(1-\Delta)^{a/2}(\boldphi_2 - \boldphi_1)}_{\sigma'}^2
    \nn
\end{align}
for any $\boldphi_j$'s such that $\norm{(1-\Delta)^{a/2}(\boldphi_j - \boldphi_0)}_{\sigma'} \leq R_0$.
\end{assumption}

\begin{remark}[Loss of derivatives]
It will be important that the linear operator $F_{t,\boldphi_1}^{(\cG)}$ only has a loss of one derivative cf.~\eqref{eqn.loss.linear.G}. This is the precise version of the statement that $\cG$ loses at most one derivative. The other exponent $a\geq0$ can be arbitrary, however. For the setting of the geometric Kohn--Sham equations studied in \cref{sec.TDDFT} below, we have $a=2$. 
\end{remark}

We can now state the main abstract result of this paper.

\begin{theorem}[Abstract geometric Kohn--Sham equations]
\label{thm.main.W}
Assume $D\in\{1,2,3\}$. Let $T>0$, $\sigma>0$ and $\boldphi_0 \in \cA_\sigma$ with $|\boldphi_0| >0$
and assume that $\cG$ satisfies \cref{ass.G.abstract} (on $[0,T]$ with regularity $\sigma$). 
Then, there exists $0 < T' \leq T$ and $0 < \sigma' \leq \sigma$ such that
the equation
\begin{equation}
\label{eqn.nonlinear.main.geo}
    i\partial_t\boldphi
    =
    \left(1-\frac{\boldphi\boldphi^*}{|\boldphi|^2}\right)(-\Delta\boldphi) 
        + \cG(t, \boldphi), 
    \qquad \boldphi(t=0) = \boldphi_0
\end{equation}
admits a unique solution $\boldphi\in C^1([0,T'];\cA_{\sigma'})$. This solution depends locally Lipschitz continuously on the initial condition $\boldphi_0$ in these spaces.
\end{theorem}

\begin{remark}[Stronger uniqueness]\label{rmk:main_stronger_uniqueness}
It follows immediately from the proof of \cref{thm.main.W} that the solution is also unique in $C^1([0,T''];\cA_{\sigma''})$ for any $0 < T'' \leq T'$ and $0 < \sigma'' \leq \sigma'$.
\end{remark}

\begin{remark}[Other boundary conditions]
    Periodic boundary conditions are physically important for solid state physics.
    Our main result works similarly for Neumann.
    Dirichlet boundary conditions are more challenging, however, because the orbitals will have to vanish at the boundary. 
\end{remark}

\begin{remark}[A simplified geometric equation]\label{rmk.Schrodinger.simple}
The simplest equation of the family of equations we look at is
\begin{equation}
    i\partial_t\boldphi=\left(1-\frac{\boldphi\boldphi^*}{|\boldphi|^2}\right)(-\Delta\boldphi),
    \label{eq:geometric_Schrodinger_simple}
\end{equation}
when $\cG=0$. In this case the kinetic energy is (formally) conserved because
\begin{equation*}
    \partial_t\int_\Lambda \!|\nabla\boldphi(x)|^2\,\dx
    =\partial_t \pscal{(-\Delta)\boldphi,\boldphi}_{L^2}
    =2\Im\pscal{(-\Delta\boldphi),\left(1-\frac{\boldphi\boldphi^*}{|\boldphi|^2}\right)(-\Delta\boldphi)}_{L^2}\!\!
    =0,
\end{equation*}
the projection being a hermitian matrix for every $x$. By construction, this equation also preserves the density at every $x\in\Lambda$, namely
\begin{align*}
    \partial_t |\boldphi(x)|^2
    &=2\Im \boldphi(x)^*\left(1-\frac{\boldphi(x)\boldphi(x)^*}{|\boldphi(x)|^2}\right)(-\Delta\boldphi)(x)=0
\end{align*}
due to the projection. These conservation laws make \eqref{eq:geometric_Schrodinger_simple} better behaved than the general setting with non-vanishing $\cG$. For the applications to TDDFT the functional $\cG$ will not vanish, however, and we thus do not study \eqref{eq:geometric_Schrodinger_simple} further.
\end{remark}

\subsection{Ideas of proof}

We handle the loss of derivatives in Equation~\eqref{eqn.nonlinear.main.geo} by means of a Nash--Moser scheme. In short, this is an implicit Newton scheme on the whole trajectory, where at each step the linearized equation at the current trajectory $\boldphi_n$ is solved exactly. The increment $h_{n+1} = \boldphi_{n+1}-\boldphi_n$ is controlled in a norm that requires less and less regularity along the iterations. Simultaneously, the final time of the trajectory gets smaller. In our case this amounts to defining a decreasing sequence of analytic regularity parameters $\sigma_n,T_n$ converging to the final $\sigma',T'$ of the statement of Theorem~\ref{thm.main.W}. The Nash--Moser scheme we have just described is very classical and has been used in many situations. Its applicability to a particular equation requires to overcome many technical difficulties that depend a lot on the problem at hand, however. No existing abstract result seems applicable to our problem, so we had to devise our own, Theorem ~\ref{thm.abstract} below. 

The main bottleneck of the method is the solvability of the linearized equation. In our case it can be written in the general form 
\begin{equation*}
    i\partial_t h_{n+1}=-\nabla\cdot \left(1-\frac{\boldphi_n\boldphi_n^*}{|\boldphi_n|^2}\right)\nabla h_{n+1}
    + \tilde F^{(\cG)}_{t,\boldphi_n} h_{n+1} + g_{t,\boldphi_n}
\end{equation*}
where $\tilde F^{(\cG)}_{t,\boldphi_n}$ is a slightly modified form of the linear operator from~\eqref{eq:linearize_abstract} with a loss of at most one derivative and $g_{t,\boldphi_n}$ is an arbitrary source term. 
We have here written the first term in a self-adjoint manner (the missing term is included in $\tilde F^{(\cG)}_{t,\boldphi_n}$).
The difficulty is of course that the term with two derivatives now depends on $\boldphi_n$ through the pointwise projection to $\{\boldphi_n(x)\}^\perp$. Its associated unitary evolution must thus be controlled uniformly along the Nash--Moser iteration procedure (in the analytic spaces). We handle this issue as follows. We start by showing using a \textbf{topological argument} that all vectors of orbitals $\boldphi(t,x)$ of interest can be mapped to a constant direction, in the form $\boldphi(t,x)=|\boldphi(t,x)|\,U(t,x)e_1$ with $e_1=(1,0,...,0)$ and $U(t,x)$ an $N\times N$ unitary matrix that has the same regularity as $\boldphi(t,x)$. Using this unitary transformation on $h_{n+1}$ provides a better behaved equation involving a degenerate elliptic operator with constant coefficients $-\nabla\cdot(1-e_1e_1^*)\nabla = (1-e_1e_1^*)(-\Delta)$, that is self-adjoint and preserves analytic regularity. With this change of variables many derivatives of $\boldphi_n$ appear but those are allowed in our abstract Nash--Moser scheme stated in Theorem~\ref{thm.abstract} below, where we work with \textbf{two different norms} to overcome this difficulty. This is also why we have to allow a  parameter $a$ in Assumption~\ref{ass.G.abstract} that can be larger than $1$.

\section{Application to time-dependent density functional theory}
\label{sec.TDDFT}
In this section we explain how \cref{thm.main.W} can be used to give the existence and uniqueness of solutions to several equations arising in  geometric time-dependent density functional theory (TDDFT) \cite{MAQUI_TDDFT-26,MAQUI_finite-26,MAQUI_continuous_long-26}. More precisely, this theory is posed as an \emph{inverse problem} where one has to determine an unknown function $W$ appearing in the equation so that its solution $\boldphi$ satisfies some constraint. The constraint implies some relations between the unknown $W$ and $\boldphi$ which, when added to the problem, lead to  
a nonlinear equation in terms of $\boldphi$ only, taking the general form of~\eqref{eq:geometric_KS_vague} for some rather involved $\cG$.

In the first subsection we explain the problem in a slightly simplified setting, before we turn to the exact geometric Kohn--Sham inverse problem in Section~\ref{sec:geom_inverse}.

\subsection{A constrained time-dependent Schrödinger equation}\label{sec:explain_GKS}
In this subsection, we briefly describe the (geometric) origin of the geometric Kohn--Sham equations \eqref{eq:geometric_KS_vague} and give details for a slightly simplified case. The geometric interpretation is also explained at length in \cite{MAQUI_TDDFT-26,MAQUI_finite-26,MAQUI_continuous_long-26}. 
More technical details can be found in \cref{sec:geometric_equation}.

We consider $N$ non-interacting electrons evolving on the unit torus $\Lambda$ in dimension $D\in\{1,2,3\}$. We assume that they are submitted to an external potential $V(t,x)$. The corresponding Schrödinger equation is
\begin{equation}
    i\partial_t\boldphi=\big(-\Delta+V(t,x)\big)\boldphi,\qquad \boldphi(0,x)=\boldphi_0(x),
    \label{eq:Schrodinger_non_interacting}
\end{equation}
where the vector $\boldphi=(\varphi_1, \ldots, \varphi_N)\in L^2(\Lambda;\C^N)$ is the collection of the $N$ wavefunctions (i.e., orbitals) describing the $N$ independent electrons. The operator $-\Delta+V$ is here understood as a diagonal $N\times N$ matrix, namely it applies to each of the components $\varphi_n$ of $\boldphi$ separately. This is the independence of the $N$ electrons.

Next, we give ourselves a time-dependent density $\rho(t,x)\geq0$.
This  will later be the density of an (interacting) $N$-particle Schrödinger solution but for the moment we do not need to specify the origin of $\rho$. Our goal is to modify the non-interacting Schrödinger equation~\eqref{eq:Schrodinger_non_interacting} so as to enforce the constraint that the fictitious independent electrons have this density:
\begin{equation}
\boxed{|\boldphi(t,x)|^2=\sum_{j=1}^N|\varphi_j(t,x)|^2=\rho(t,x)}
\label{eq:constraint_rho}
\end{equation}
for all $t$ and $x\in \Lambda$. We of course assume this is already true at the initial time, $|\boldphi_0|^2=\rho(0)$. 

There exist several nonequivalent ways of modifying a Schrödinger equation to enforce constraints of this type. The standard approach is due to Dirac~\cite{Dirac-30} and Frenkel~\cite[p.~253]{Frenkel-34}, but it is often stated in the particular case of holomorphic constraints (Kähler manifolds), where different formulations turn out to be equivalent. Our constraint~\eqref{eq:constraint_rho} being real, these different approaches in fact lead to different equations and solutions~\cite{KucMeyCed-88,BroLatKesLeu-88,Raab-00,HacGuaShiHaeDemCir-20,MarBur-20,LasSu-22,MAQUI_finite-26,MAQUI_continuous_long-26}. The first, standard, approach is to require the action to be stationary, which is often called the \emph{variational} or \emph{Kramer--Saraceno} principle in the literature~\cite{KraSar-81}. The outcome of this method is that the external potential $V$ must be modified so as to impose the constraint~\eqref{eq:constraint_rho}. Writing the constraint~\eqref{eq:constraint_rho} leads to an equation that $V$ must solve in terms of $\rho$ and $\boldphi$, which finally provides a nonlinear equation in $\boldphi$ that is solved in our recent paper~\cite{LauLewOld-V-26_ppt} in a more general setting. 

\begin{figure}[htb]
    \centering
    \includegraphics{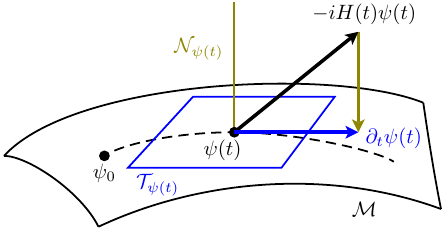}
    \caption{Illustration of the geometric Dirac--Frenkel principle. 
    The trajectory is given by $\partial_t \psi=\cP_{\psi(t)}(-iH(t)\psi)$ with $\cP_{\psi(t)}$ the projection onto the tangent space $\cT_{\psi(t)}$.}
    \label{fig:Dirac-Frenkel}
\end{figure}

Here we are rather interested in the \emph{geometric} formulation of the Dirac--Frenkel principle (also known as the \emph{McLachlan} principle~\cite{McLachlan-64}). The latter states that, to force a Schrödinger evolution to stay on a given (time-independent) manifold $\cM$, one should replace the generic linear equation $i\partial_t \psi=H(t)\psi$ by $\partial_t \psi=\cP_{\psi(t)}(-iH(t)\psi)$ where $\cP_{\psi(t)}$ is the projection onto the tangent space on $\cM$ at the current $\psi(t)$, see~\cite{Lubich-08,LasSu-22,BenSokSol-18} and Figure~\ref{fig:Dirac-Frenkel}. The projection is very natural since it makes the derivative of the trajectory the closest it can be to the exact Schrödinger at all times, while taking into account the constraint that the trajectory must stay on $\cM$. 

The set of $\boldphi$'s satisfying the density constraint in \eqref{eq:constraint_rho} is a $C^\ii$ manifold, under appropriate regularity (e.g.~analyticity) assumptions, see \cite[Sec.~IV.C]{MAQUI_continuous_long-26}. The tangent space is the set of $\boldphi$-variations preserving the density to first order. It is easily computed as
\begin{equation*}
    \cT_\boldphi =\left\{\boldsymbol\delta\in \cA_\sigma\ :\  \Re\big(\boldphi(x)^*\boldsymbol\delta(x)\big)=0,\quad \text{for a.e. $x\in \Lambda$}\right\}.
\end{equation*}
Assuming $|\boldphi|>0$, the normal space, defined as the \emph{real}-orthogonal space (meaning with respect to the \emph{real} inner product $\Re \pscal{\cdot, \cdot}_{L^2}$), can be proved to be 
\begin{equation*}
\cN_\boldphi = \big\{W(x)\boldphi(x),\quad W\in\cA_\sigma\ \text{real-valued}\big\},
\end{equation*}
by following the arguments in~\cite[Sec.~IV.C]{MAQUI_continuous_long-26}. We conclude that, for a time-independent fixed density $\rho(x)$, the geometric Dirac--Frenkel (or McLachlan) projected equation reads 
$$\partial_t\boldphi = \cP_{\boldphi(t)}(-i(-\Delta + V)\boldphi)=-i(-\Delta + V)\boldphi+W\boldphi,$$
where $W\boldphi$ is the projection of $i(-\Delta + V)\boldphi$ on the normal space. Finally, for time-dependent constraints one in fact obtains the same form of equation. This is because we only need to take into account the direction of change of the manifold, which is also a vector in the normal space, hence its effect is to change the unknown $W$~\cite{MAQUI_TDDFT-26,MAQUI_finite-26,MAQUI_continuous_long-26}. We thus arrive at the equation
\begin{equation}
    \boxed{\partial_t\boldphi
    = -i(-\Delta + V)\boldphi + W\boldphi, }
    \label{eq:geometric_KS_noM}
\end{equation}
where the real-valued function $W(t,x)$ is to be determined by the density-constraint in \eqref{eq:constraint_rho}. This is an \emph{inverse problem}. 

Next, we quickly explain how this inverse problem can be transformed into a nonlinear equation. There is no unique way to do this, because it depends on how we use the desired constraint. The final solution solves several nonlinear equations. Since $|\boldphi(0)|^2=\rho(0)$, the constraint $|\boldphi|^2=\rho$ is valid for all times, if and only if
\begin{equation}
\partial_t\rho=2\Re(\boldphi^*\partial_t\boldphi)=-2\Im(\boldphi^*\Delta\boldphi)+2|\boldphi|^2W.
    \label{eq:W_KS_noM}
\end{equation}
This provides a relation between $W$ and $\boldphi$. Adding and subtracting the missing 
$$2\Re(\boldphi^*\Delta\boldphi)=\Delta|\boldphi|^2-2|\nabla\boldphi|^2$$
and replacing many $|\boldphi|^2$ by the desired $\rho$, leads for instance to the nonlinear equation 
\begin{equation}
  i\partial_t\boldphi=\left(1-\frac{\boldphi\boldphi^*}{|\boldphi|^2}\right)(-\Delta\boldphi)+\left(V+i\frac{\partial_t\rho}{2\rho}-\frac{\Delta\rho}{2\rho}+\frac{|\nabla\boldphi|^2}{\rho}\right)\boldphi.
    \label{eq:geometric_KS_noM.expanded}
\end{equation}
This is clearly of the form \eqref{eq:geometric_KS_vague}. Theorem~\ref{thm.main.W} applies to~\eqref{eq:geometric_KS_noM.expanded} and provides the existence of a unique solution $\boldphi$ for some short time, under the sole condition that $\rho$ and $\boldphi_0$ are analytic in space with $\rho>0$ everywhere. It is here crucial that we have replaced $\Delta|\boldphi|^2$ by $\Delta\rho$, otherwise the corresponding $\cG$ would lose two derivatives instead of one. A similar strategy was used in~\cite{LauLewOld-V-26_ppt,LauLewOld-V-short-26_ppt}. In contrast, we could perfectly have kept $|\boldphi|^2$ in the denominator instead of $\rho$, which would provide a different nonlinear equation, whose solution should coincide with that of~\eqref{eq:geometric_KS_noM.expanded}. Because we have replaced many $|\boldphi|^2$'s by $\rho$, we still need to verify that $|\boldphi|^2=\rho$ as we wanted. This follows from the fact that the solution $\boldphi$ to~\eqref{eq:geometric_KS_noM.expanded} satisfies 
$\partial_t|\boldphi|^2=|\boldphi|^2\partial_t\rho / \rho$
by a calculation similar to~\eqref{eq:W_KS_noM}, and thus $|\boldphi|^2=\rho$ as we wanted. In particular, $\boldphi$ solves~\eqref{eq:geometric_KS_noM} with $W$ given by~\eqref{eq:W_KS_noM} and we have solved the inverse problem. We do not provide the exact statement here and leave the details to the reader, because~\eqref{eq:geometric_KS_noM} is in fact not the full geometric Kohn--Sham equation we need to solve. The full one is more complicated and the proof we give in Section~\ref{sec:geometric_equation} covers the simple case~\eqref{eq:geometric_KS_noM} as well.

\subsection{The geometric Kohn--Sham inverse problem}\label{sec:geom_inverse}
\Cref{eq:geometric_KS_noM.expanded} is not the full geometric Kohn--Sham equation useful for TDDFT. Indeed, under the flow \eqref{eq:geometric_KS_noM} the orbitals $\boldphi$ do not stay orthonormal, as must be the case for fermions~\cite{LieSei-09}. Adding in addition the orthonormality constraint,\footnote{Note that for the  density and orthonormality constraints (\eqref{eq:constraint_rho} and \eqref{eq:orthonormality}) to be compatible, we need $\int \rho = \int |\boldphi|^2 = \Tr_{\C^{N\times N}} \int \boldphi \boldphi^* = \Tr_{\C^{N\times N}} 1_N = N$. This is of course satisfied for a density arising from an (interacting) $N$-particle Schrödinger solution.} which can be compactly written 
\begin{equation}
\label{eq:orthonormality}
    \int_\Lambda \boldphi(x)\boldphi(x)^*\,\rd x = 1_N
    ,
\end{equation} 
with $1_N$ the identity $N\times N$ matrix, we arrive at (see details in \cref{sec:geometric_equation}) the \emph{geometric Kohn--Sham equations}
\begin{equation}
    \boxed{\partial_t\boldphi
    = -i(-\Delta + V)\boldphi + (W - M)\boldphi,}
    \label{eq:geometric_KS_matrixM}
\end{equation}
where $M=M(t)$ is a time-dependent hermitian $N\times N$ matrix used to impose the orthonormality constraint~\eqref{eq:orthonormality}.
Now our inverse problem has two unknowns, $W$ and $M$. The problem is not much more complicated than~\eqref{eq:geometric_KS_noM} because we have added a finite-dimensional unknown, but it is rather cumbersome to write down explicitly. 

Note that~\eqref{eq:geometric_KS_matrixM} enjoys a gauge freedom. We can add a time-dependent constant $c(t)$ to $W$ and the corresponding diagonal matrix $c(t)1_N$ to $M$ without changing anything. This justifies the convention of putting a minus sign in front of the matrix $M(t)$. The minus sign has another natural origin, see Remarks~\ref{rmk:commutator}--\ref{rmk.hermitian.rewriting} below.

We explain in Section~\ref{sec:geometric_equation} how to express $W$ and $M$ as functions of $\boldphi$ only. Like for~\eqref{eq:geometric_KS_noM} there are several possibilities, depending on how we use the desired two constraints~\eqref{eq:constraint_rho} and~\eqref{eq:orthonormality} to simplify the final nonlinear equation. The formulas we use are not as easy to write down as in~\eqref{eq:geometric_KS_noM.expanded} and they are provided in Definition~\ref{def:WM_formulas}. The final nonlinear equation we use is~\eqref{eqn.nonlinear.main.geoKS}. It is of the form \eqref{eq:geometric_KS_vague} with a nonlinear term $\cG$ satisfying Assumption~\ref{ass.G.abstract}. 

We do not provide these technical details here and hope that the presentation of the previous section suffices to explain the general spirit. We only state results concerning the inverse problem~\eqref{eq:geometric_KS_matrixM}, which is the important one for TDDFT. We start by considering the ``direct'' result, solving \eqref{eq:geometric_KS_matrixM} with externally given $V,W,M$.

\begin{proposition}[Geometric Kohn--Sham direct problem]
\label{prop.direct.geometric}
Let $T>0$, $\sigma > 0$, $\boldphi_0\in \cA_{\sigma}$, and let $V,W \in C^0([0,T];\cA_{\sigma})$ and $M\in C^0([0,T];\C^{N\times N})$. Then Equation~\eqref{eq:geometric_KS_matrixM} admits a unique solution $\boldphi\in C^0([0,T];\cA_\sigma)$. 
Moreover, $\boldphi\in C^1([0,T];\cA_{\sigma'})$ for any $\sigma' < \sigma$. 
If, in addition, $V,W \in C^k([0,T];\cA_{\sigma})$ and $M\in C^k([0,T];\C^{N\times N})$, then $\boldphi \in C^{k+1}([0,T];\cA_{\sigma'})$ for any $\sigma' < \sigma$. 
\end{proposition}

The proof of \cref{prop.direct.geometric} follows that of \cite[Thm.~2.3]{LauLewOld-V-26_ppt} and is left to the reader. We can then state our main result.

\begin{theorem}[Geometric Kohn--Sham inverse problem]
\label{thm.geo.W.exists}
Let $T>0$, let $\sigma>0$, let $\boldphi_0\in\cA_\sigma$ satisfy the orthonormality condition \eqref{eq:orthonormality}, let $V\in C^0([0,T];\cA_\sigma)$ be a real-valued external potential, and let $\rho\in C^1([0,T];\cA_\sigma)$ with 
\begin{equation*}
    \int_\Lambda \rho(t) \, \rd x = N,\qquad 
    \rho(t) \geq c > 0, \qquad
    \rho(0)=|\boldphi_0|^2.
\end{equation*}
Then, there exists a $0 < \sigma' \leq \sigma$, a $0 < T' \leq T$, a real-valued $W\in C^0([0,T'];\cA_{\sigma'})$, and a hermitian $M\in C^0([0,T'];\C^{N\times N})$ such that the unique solution of \eqref{eq:geometric_KS_matrixM} (which exists by \cref{prop.direct.geometric}) stays orthonormal and satisfies $|\boldphi(t)|^2 = \rho(t)$ for all $0\leq t \leq T'$. The solution is unique in the following sense: If there is a real-valued $\tilde W\in C^0([0,T''];\cA_{\sigma''})$ and hermitian $\tilde M\in C^0([0,T''];\C^{N\times N})$ for some $0<T''\leq T'$ and $0<\sigma''\leq \sigma'$ with $\int \tilde W\rho = \int W\rho$ such that the solution to \eqref{eq:geometric_KS_matrixM} with $\tilde W$ and $\tilde M$ is orthonormal with $|\tilde\boldphi|^2=\rho$, then $\tilde W = W$ and $\tilde M=M$. Finally, if in addition $\rho\in C^2([0,T];\cA_\sigma)$, then $W\in C^1([0,T'];\cA_{\sigma'})$ and $M\in C^1([0,T'];\C^{N\times N})$.
\end{theorem}

\begin{remark}[The $N=1$ case]\label{rmk:N=1}
If we have only one function ($N=1$ or equivalently, a two-electron spin-singlet), then the `matrix' $M$ is just a constant that can be included in $W$ and we are back to the simpler equation~\eqref{eq:geometric_KS_noM} for $N=1$. We can then rewrite the one-particle equation $i\partial_t\varphi=(-\Delta+V+iW)\varphi$ in hydrodynamics form as
$$
\left\{
\begin{aligned}
    \partial_t\rho+2\nabla\cdot(\rho\nabla \theta)
    & =2\rho W
    \\
    \partial_t\theta+|\nabla\theta|^2+V-\frac{\Delta\sqrt\rho}{\sqrt\rho}
    & =0
\end{aligned}
\right.
$$
with $\varphi=\sqrt{\rho}e^{i\theta}$, see~\cite{MAQUI_TDDFT-26, MAQUI_continuous_long-26}. We thus have to solve the second Hamilton--Jacobi equation in $\theta$ and then we get $W$ from the first equation. Under our assumptions, the Hamilton--Jacobi equation admits a unique \emph{viscosity solution}~\cite{CraLio-83} for all times, but which might have shocks forming in finite time, corresponding to the crossing of characteristics of the associated classical trajectories. The corresponding $W$ given by the first equation is then merely a distribution after the first shock. Some preliminary numerical results in 1D on the circle $\Lambda=\bS^1$ suggest these shocks indeed occur, even for analytic $\rho$'s, in which case $W$ contains some Dirac $\delta$'s. This says that one cannot expect the analytic solution $W$ given by Theorem~\ref{thm.geo.W.exists} to exist for all times and the smallness of $T'$ is probably unavoidable. It is an interesting problem to prove the existence and uniqueness of global viscosity-type solutions for $N\geq2$. 
\end{remark}

\begin{remark}[Not a Schrödinger map type flow]\label{rmk.Schrodinger.map}
Note that we could also rewrite our unknown in the form $\boldphi=\sqrt{\rho}\,\boldsymbol{\Omega}$ with $\boldsymbol\Omega$ thus taking values in the unit sphere of $\C^N$ (by the constraint $|\boldphi|^2=\rho$). This is in the spirit of the hydrodynamics equation of Remark~\ref{rmk:N=1} for $N\geq2$. The corresponding equation for $\boldsymbol\Omega$ is somewhat in the spirit of Schrödinger map flows, but it is still quite different from the standard ones studied for instance in~\cite{DinWan-98,ChaShaUhl-00,NahSteUhl-02}. Our equations are not Hamiltonian flows associated with a symplectic structure since the unit sphere of $\C^N$ has odd (real) dimension. 
\end{remark}

\begin{remark}[Reproducing an interacting density]
\label{rmk.reproduce.rho.S.initial}
\Cref{thm.geo.W.exists} shows that we can reproduce the exact density of an interacting system using the non-interacting geometric Kohn--Sham equations~\eqref{eq:geometric_KS_matrixM}, after taking the appropriate $W$ and $M$. This scheme is however not predictive since $W$ and $M$ depend indirectly on the unknown Schrödinger density. 
We discuss in Appendix~\ref{app:universal_fn} and in \cite{MAQUI_TDDFT-26,MAQUI_continuous_long-26} how to remedy this and construct instead a predictive scheme, based on a nonlinear equation that does not involve the Schrödinger density directly. The latter is what is usually referred to as the ``(geometric) Kohn--Sham equations'' in the literature.
\end{remark}

\subsection{Idea of proof and other geometric equations}
As we have explained, the proof of Theorem~\ref{thm.geo.W.exists} is based on expressing $W$ and $M$ as functions of $\boldphi$, leading to a nonlinear equation for $\boldphi$ only, in the general form~\eqref{eq:geometric_KS_vague}. Recall that several nonlinear equations can serve this purpose, depending on how we insert the desired constraints.

A first strategy is to start removing the matrix $M$ from the problem, that is, express it as a function of the unknown $W$ using the orthonormality constraint~\eqref{eq:orthonormality}. Differentiating the ``overlap matrix'' in time for the solution to~\eqref{eq:geometric_KS_matrixM} leads to
\begin{equation}    
    \partial_t\int_\Lambda {\boldphi} {\boldphi}^* \rd x 
    = \int_\Lambda 
    \left(
    2 W {\boldphi} {\boldphi}^* 
    + i (\Delta{\boldphi} {\boldphi}^* - {\boldphi} \Delta{\boldphi}^*)
    \right)\, \rd x
    - M \int_\Lambda\boldphi\boldphi^*\,\dx-\int_\Lambda\boldphi\boldphi^*\,\dx \; M. 
\label{eqn.derive.formula.M}
\end{equation}
After integrating by parts, the terms involving $\Delta\boldphi$ vanish. 
Hence, the orthonormality constraint~\eqref{eq:orthonormality} holds if and only if $M(t)=\int_\Lambda W(t,x)\boldphi(x)\boldphi(x)^*\,\dx$.
Inserting this in~\eqref{eq:geometric_KS_matrixM} leads to a nonlinear equation involving $W$ only,
\begin{equation}
    {\partial_t\boldphi
    = -i(-\Delta + V)\boldphi + W\boldphi - \left(\int_\Lambda W(t,y) \boldphi(t,y)\boldphi(t,y)^* \, \rd y\right)\boldphi.}
    \label{eq:geometric_KS}
\end{equation}
If we try to go further and express $W$ as a function of $\boldphi$, we end up having to invert a matrix-valued nonlocal linear operator, similar to an operator $S_\Psi$ that we studied in~\cite[Sec.~IV]{MAQUI_continuous_long-26}, which is quite involved.  

To avoid having to invert this nonlocal operator, our main idea is to turn things the other way around. Namely, we first express $W$ as a function of $M$ and $\boldphi$ and then we use this relation to write $M$ as a function of $\boldphi$ only. The exact formulas are given in \cref{eqn.def.W.phi,eqn.def.M.phi} below, leading to a nonlinear equation~\eqref{eqn.nonlinear.main.geoKS} that takes the abstract form studied in Theorem~\ref{thm.main.W}.

\begin{remark}[Commutator form of the geometric equation]\label{rmk:commutator}
Let us introduce the orthogonal projection $\gamma=\sum_{j=1}^N|\varphi_j\rangle\langle\varphi_j|$ onto the space $\textnormal{span}(\varphi_1,\ldots,\varphi_N)$ in $L^2(\Lambda)$, called the one-particle density matrix in the physics literature. This is also the operator with integral kernel $\gamma(x,y)=\sum_{j=1}^N\varphi_j(x)\overline{\varphi_j(y)}=\boldphi(y)^*\boldphi(x)$. Then we can rewrite~\eqref{eq:geometric_KS} in the hermitian form
\begin{equation}
    i\partial_t\varphi_j=\big(-\Delta+V+i[W,\gamma]\big)\varphi_j.
    \label{eq:geometric_orbitals_commutator}
\end{equation}
The same can be expressed in the von Neumann operator form
$$i\partial_t\gamma=\big[-\Delta+V+i[W,\gamma]\,,\,\gamma\big].$$
The geometric Kohn--Sham equation~\eqref{eq:geometric_KS} thus corresponds to adding a nonlocal commutator perturbation $i[W,\gamma]$ with $W$ a real-valued function to the usual non-interacting equations.
\end{remark}

\begin{remark}[Slater determinant rewriting]
Equations \eqref{eq:geometric_KS} and~\eqref{eq:geometric_orbitals_commutator} can also be written in the $N$-particle space. We introduce the Slater determinant 
$$\Phi =\varphi_1\wedge\cdots\wedge\varphi_N= (N!)^{-\frac12}\det(\varphi_j(x_k))$$ 
representing the $N$ independent electrons in the anti-symmetric $N$-particle space $L^2_a(\Lambda^N) = \bigwedge^NL^2(\Lambda)\subset L^2(\Lambda^N)$. 
Assuming that $W$ is chosen so that $\int_\Lambda W\rho=\Tr(M)=0$ at all times, Equation~\eqref{eq:geometric_KS} simply becomes
\begin{equation}\label{eqn.Geo.Slater}
    i \partial_t \Phi(t) = \sum_{j=1}^N \left(-\Delta_{x_j} + V(t,x_j) + i W(t,x_j)\right)\Phi(t).
\end{equation}
The matrix $M = \int W \boldphi\boldphi^*$ disappears in this rewriting. For instance, the part acting on $\varphi_1$ gives
$\sum_{\ell=1}^NM_{1,\ell}\varphi_\ell\wedge \varphi_2 \wedge \cdots \wedge \varphi_N=M_{11}\varphi_1\wedge\cdots \wedge \varphi_N$ and by acting similarly on the other components we get $\Tr M$ which has been set to $0$. 

We remark further that the Slater determinant rewriting commutes with the geometric Dirac--Frenkel principle. More precisely, applying the geometric Dirac--Frenkel principle discussed in \cref{sec:explain_GKS} above to the many-body non-interacting equation $i\partial_t \Phi = \sum_j(-\Delta_{x_j} + V(t,x_j))\Phi$ to enforce the constraint $\rho_\Phi = \rho$ one arrives at \eqref{eqn.Geo.Slater}. We refer to \cite{MAQUI_TDDFT-26,MAQUI_finite-26,MAQUI_continuous_long-26} for the details.
\end{remark}

\begin{remark}[Hermitian rewriting]\label{rmk.hermitian.rewriting}
We can also rewrite \eqref{eqn.Geo.Slater} in a hermitian form similar to~\eqref{eq:geometric_orbitals_commutator}. Assuming again that $W$ is chosen so that 
$$\pscal{\Phi(t), \sum_{j=1}^N W(t,x_j) \Phi(t)} = \int \rho_\Phi W =\int \rho W= 0,$$ 
we can rewrite~\eqref{eqn.Geo.Slater} in the form
\begin{equation*}
    i \partial_t \Phi(t) = \sum_{j=1}^N \left(-\Delta_{x_j} + V(t,x_j) + i \Bigl[W(t,x_j) \, , \, \ket{\Phi(t)}\bra{\Phi(t)} \Bigr]\right)\Phi(t).
\end{equation*}
\end{remark}

\begin{remark}[Geometric Hartree--Fock and other DFT models]\label{rmk:HF}
    Instead of a given external potential $V$ as in~\eqref{eq:geometric_KS}, one can also use as reference an approximate nonlinear model that is then corrected to ensure the precise reproduction of the given density. This corresponds to replacing $V$ in~\eqref{eq:geometric_KS} by a general $N\times N$ matrix-valued function $\cV[\boldphi]$, that is $C^2$ with respect to $\boldphi$ in the analytic space $\cA_\sigma$ (one can also allow a loss of derivative as in Assumption~\ref{ass.G.abstract}). For usual adiabatic DFT models such as the Local Density Approximation (LDA)~\cite{LewLieSei-23_DFT}, this nonlinear term is an explicit function of the density, of the form
    $$\cV_{\rm DFT}[\boldphi]=|\boldphi|^2\ast V_{ee}(x)+V_{\rm xc}^{\rm app}(|\boldphi(x)|^2),$$
    with $\rho \mapsto V_{\rm xc}^{\rm app}(\rho)$ real-analytic on $(0,\ii)$ and $V_{ee}$ the (Coulomb) interaction. This is covered by our theory. In Generalized Gradient Approximations (GGAs), the function $V_{\rm xc}^{\rm app}$ also depends on $\nabla\boldphi$ so that one derivative is lost, which also fits into our general framework. 
    In Hartree--Fock theory~\cite{LieSim-77,Lions-87}, the nonlinear term is in fact a matrix that can be expressed as
    $$\cV_{\rm HF}[\boldphi]=|\boldphi|^2\ast V_{ee}(x)-(\boldphi\boldphi^*)\ast V_{ee}(x),$$
    with the second term called the \emph{exchange term}. Finally, \emph{hybrid functionals} are a mixture of these two possibilities, retaining part of the exchange term,
    $$\cV_{\rm hybrid}[\boldphi]=|\boldphi|^2\ast V_{ee}(x)-\alpha (\boldphi\boldphi^*)\ast V_{ee}(x)+\tilde V_{\rm xc}^{\rm app}(|\boldphi(x)|^2),$$
    with $0<\alpha\leq1$.    
    In all these cases we can introduce the equation corresponding to~\eqref{eq:geometric_KS} with an appropriately modified functional $W$ so as to reproduce a given density $\rho(t)$. For simplicity we do not state any explicit result for these models, they all fit into our framework. We could also deal with multiconfiguration methods~\cite{Lewin-04a} but this would imply coupling our equation to an ODE describing the evolution of the linear CI coefficients. 
\end{remark}

\begin{remark}[Interacting systems]
\label{rmk.interacting}
Since \cref{thm.geo.W.exists} concerns non-interacting systems, a natural question is whether an analogous result can be given for interacting systems. More precisely, we consider (compare to \eqref{eqn.Geo.Slater})
\begin{equation*}
    i\partial_t \Psi = \left[\sum_{j=1}^N (-\Delta_{x_j} + V(t,x_j) + i W(t,x_j)) + \sum_{1\leq j < k \leq N} V_{ee}(x_j-x_k)\right] \Psi. 
\end{equation*}
The question is then to show that given $\rho$, there exists a $W$ such that the solution $\Psi$ has $\rho_\Psi = \rho$.
This is substantially more difficult and our proof does not apply to this setting. One key difficulty in treating interacting systems is that expressing $W$ in terms of $\rho$ and $\Psi$ using the constraint $\rho_\Psi = \rho$ involves inverting an operator on some appropriate infinite-dimensional space of functions, see \cite{MAQUI_TDDFT-26,MAQUI_continuous_long-26}. 
For the non-interacting problem considered in \cref{thm.geo.W.exists}, a particular rewriting of the problem makes it so that we only need to invert an operator on a finite-dimensional space (of matrices), see \cref{rmk.order.solving.constraints,rmk.interacting.details}. The non-interacting problem is thus much more well-behaved. As explained in Appendix~\ref{app:universal_fn} and \cite{MAQUI_TDDFT-26,MAQUI_continuous_long-26}, for applications to TDDFT it is fortunately sufficient to study the non-interacting problem. 
\end{remark}

\section{An abstract Nash--Moser theorem for time-dependent equations}\label{sec.abstract}

In this section we consider the abstract problem of solving a nonlinear equation of the form 
\begin{equation}
    \partial_t u(t)= \cF(t,u(t)),\qquad u(0)=u_0, 
\label{eq:abstract_PDE}
\end{equation}
where $\cF$ is some nonlinear operator with a ``loss of derivatives''. 
This is a key technical step in the proof of \cref{thm.main.W}. 
We consider solutions of \eqref{eq:abstract_PDE} in Duhamel form, to be explained precisely below.

To study the equation \eqref{eq:abstract_PDE}, we give versions of the Nash--Moser \cite{Nash-56,Moser-66,Moser-66a} and (linearized) Cauchy--Kovalevskaya \cite{Kowalevsky-1875,Nirenberg-72,Nishida-77} theorems adapted for nonlinear PDEs and scales of Banach spaces of analytic functions.

Our statement of the Nash--Moser theorem, stated in \cref{thm.abstract} below, is adapted from that of Zehnder \cite{Zehnder-75,Zehnder-76} to the setting of nonlinear PDEs, with two different norms. Next, we also use a linear version of the Cauchy--Kovalevskaya theorem, stated in \cref{lem:CauchyKowalesvski} below, that is an adaptation of a nonlinear result of Baouendi--Goulaouic \cite{BaoGou-77,BaoGou-77b} with rather minor changes to adapt it to our setting.

\subsection{Setup and assumptions}\label{sec.abstract.setup}

We introduce multiple Banach spaces as the appropriate function spaces for both the initial condition $u_0$ and the trajectories $u(t)$ solving \eqref{eq:abstract_PDE}.

Let $(\cB_\sigma, \norm{\cdot}_\sigma)$ and $(\cB_\sigma', \norm{\cdot}_\sigma')$, $\sigma \geq 0$ be two scales of Banach spaces. 
We assume that the initial condition $u_0$ satisfies $u_0 \in \cB_{\sigma_0}'$ for some $\sigma_0 > 0$.
Furthermore, we assume a compatibility between the various norms as follows.  
\begin{assumption}[Compatibility of norms]\label{ass.norms}
For any $0 \leq \sigma' < \sigma \leq \sigma_0$ we have
\begin{equation*}
    \norm{u}_{\sigma'} \leq \norm{u}_{\sigma}, 
    \qquad 
    \norm{u}_{\sigma'}' \leq \norm{u}_{\sigma}'. 
\end{equation*}
Also, there exist constants $\kappa_1 > 0$ and $a_1 \geq 0$ such that 
\begin{equation}
 \norm{u}_{\sigma'}
 \leq 
 \norm{u}'_{\sigma'}
\leq \frac{\kappa_1}{(\sigma-\sigma')^{a_1}}\norm{u}_{\sigma}
.
    \label{eq:new_norm}
\end{equation}
We lastly assume the following continuity property: If $\norm{u_n}_\sigma,\norm{u}_\sigma \leq C$ and $u_n\to u$ in $\cB_0$, 
then $u_n\to u$ in $\cB_{\sigma'}$.
\end{assumption}
The continuity property follows immediately if the spaces satisfy a Hölder-type interpolation inequality.

\begin{example}[Applications]
In our application $\norm{\cdot}_\sigma$ is the analytic norm introduced in \cref{def.norms.sigma}. The stronger norm $\norm{\cdot}_\sigma'$ contains additional derivatives and it is introduced later in \cref{def.norm.prime} below. That this choice of norms satisfies the above assumption is verified in \cref{lem.bdd.gradient} below, see \cref{rmk.Ass.norms.verified}. 
\end{example}

It follows that $\cB_{\sigma}\subset \cB_{\sigma'}' \subset \cB_{\sigma'}$ for any $0 \leq \sigma' < \sigma \leq \sigma_0$.

\begin{definition}[Spaces of trajectories]
For any $T>0$ and $\sigma>0$ we define the following norm for trajectories $u\in C^0([0,T]; \cB_0)$: 
$$\norm{u}_{T,\sigma}:=\sup_{\substack{0\leq t\leq T\\ 0\leq\sigma'\leq \sigma(t)}}\norm{u(t)}_{\sigma'}=\sup_{0\leq t\leq T}\norm{u(t)}_{\sigma(t)}, 
\qquad \sigma(t) := \sigma\left(1 - \frac{t}{T}\right).$$
We denote by $\cB_{T,\sigma}$ the associated Banach space. More precisely, 
\begin{equation*}
    \cB_{T,\sigma} = 
    \left\{u \in C^0\left([0,T]; {\textstyle\cB_0}\right) 
    : \norm{u}_{T,\sigma} < \infty 
    \right\}.
\end{equation*}
We construct similarly the Banach spaces $(\cB_{T,\sigma}', \norm{\cdot}_{T,\sigma}')$. 
\end{definition}

Next, we consider a $T_0>0$ and assume that $\cF$ is smooth enough (in a way to be explained below) on $[0,T_0]$.
For applications it will be useful to require that our assumptions only hold for vectors in a neighborhood of $u_0$ satisfying additional assumptions. 
We model this using the stronger norms $\norm{\cdot}_\sigma'$.

\begin{assumption}[Assumptions on the nonlinearity $\cF$]\label{ass.bdd.nonlinearity}
We assume that $\cF$ is bounded near the initial condition $u_0$ in the following sense:

We assume that there exists $R_0>0$, $\kappa_2>0$ and $a_2\geq 0$ such that 
\begin{equation}
\norm{\cF(t,v)}_{\sigma'}
\leq \frac{\kappa_2}{(\sigma-\sigma')^{a_2}}\norm{v}_{\sigma}
\label{eq:F_bounded}
\end{equation}
for all $v\in \cB_{\sigma}$ with $0\leq\sigma'<\sigma\leq \sigma_0$ and $\norm{v-u_0
}'_{\sigma}\leq R_0$, and all $t\leq T_0$. This allows us to give a meaning to the equation. 
Then we assume that $\cF$ is essentially $C^2$ with respect to $u$. Namely, for every $v_1,v_2\in\cB_{\sigma}$ with $\norm{v_j-u_0}'_{\sigma}\leq R_0$ we have 
$$\cF(t,v_2)=\cF(t,v_1)+\cL_{t,v_1}(v_2-v_1)+\cQ(t,v_2,v_1)$$
where $\cL_{t,v_1}$ is the linearized operator and $\cQ$ is the remainder. We assume that 
\begin{align}
\norm{\cL_{t,v_1}(h)}_{\sigma'}
&\leq \frac{\kappa_2}{(\sigma-\sigma')^{a_2}}\norm{h}_{\sigma}
,
\label{eq:cL_estim}
\\
\norm{\cQ(t,v_2,v_1)}_{\sigma'}
&\leq \frac{\kappa_2}{(\sigma-\sigma')^{2a_2}}\norm{v_2-v_1}^2_{\sigma}
\label{eq:cQ_estim}
\end{align}
for all $v_1,v_2\in \cB_{\sigma}$ with $0\leq \sigma'<\sigma\leq \sigma_0$, $\norm{v_j-u_0}'_{\sigma}\leq R_0$ and all $t\leq T_0$. 
We furthermore assume that $\cF(\cdot, v)$ and $\cL_{\cdot,v}h$ are continuous in time for $v,h$ and the regularity parameters as above.
\end{assumption}

\begin{remark}[Lipschitz continuty in the state]
Under \cref{ass.bdd.nonlinearity} all of $\cF$, $\cL$, and $\cQ$ are in fact locally Lipschitz continuous in the state(s) with a loss as in \eqref{eq:F_bounded}--\eqref{eq:cQ_estim}. 
As we shall not need it, we omit the proof. 
\end{remark}

Note that the stronger norm $\norm{\cdot}'_\sigma$ is here only used to quantify what it means to stay close to the initial condition $u_0$. All the other estimates involve the original norm $\norm{\cdot}_\sigma$. We can now state precisely what is meant by a solution to \eqref{eq:abstract_PDE}.

\begin{definition}[Notion of solution]
\label{def.solution.abstract}
Let $0 < T \leq T_0$ and $0< \sigma\leq \sigma_0$.
We say that $u\in \cB_{T,\sigma}'$ with $\norm{u - u_0}_{T,\sigma}'\leq R_0$ is a solution to \eqref{eq:abstract_PDE} if $u(0) = u_0$ and 
\begin{equation}\label{eqn.def.solution}
    u(t) = u_0 + \int_0^t \cF(s,u(s)) \, \rd s
\end{equation}
for all $0 < t < T$. 
\end{definition}

Note that if $\norm{u-u_0}_{T,\sigma}'\leq R_0$, using \eqref{eq:F_bounded} we find for any $\sigma' < \sigma(1-t/T)$
\begin{align*}
    \norm{\int_0^t \cF(s,u(s)) \, \rd s}_{\sigma'}
    & \leq  \kappa_2 \int_0^t \frac{1}{(\sigma(1-s/T) - \sigma')^{a_2}} \norm{u(s)}_{\sigma(1-s/T)} \, \rd s 
    \\ & 
    \leq  \kappa_2 \norm{u}_{T,\sigma} \frac{1}{(\sigma(1-t/T) - \sigma')^{a_2}} t < \infty.
\end{align*}
Hence, $\int_0^t \cF(s,u(s)) \, \rd s$ defines a function in $\cB_{T',\sigma'}$ for any $\sigma' < \sigma$ and $T' = T \sigma'/\sigma$. Thus, \eqref{eqn.def.solution} makes sense as an equality between functions in $\cB_{T',\sigma'}$. 
Hence, \cref{def.solution.abstract} is a well-defined notion of a solution.

Finally we have the assumption of solvability of the linear problem which we only assume to hold for $u$'s near $u_0$. 

\begin{figure}[htb]
\centering
\begin{tikzpicture}
    \draw[->, thick] (0,0) -- (10.5,0);
    \draw[->, thick] (0,0) -- (0,3.5);
    \draw (0,3) -- (8,0);
    \draw (0,1.5) -- (4,0);
    \draw (0,1.125) -- (3,0);
    \draw (2,1.5) -- (6,0);
    \filldraw (2,1.5) circle (1.5pt); 
    \draw[dashed] (0,3) -- (10,0);
    \draw[dashed] (2,0) -- (2,1.5);
    \draw[dashed] (0,1.5) -- (2,1.5);
    \node[anchor=east] at (0,3) {$\sigma_0$};
    \node[anchor=east] at (0,1.5) {$\sigma$};
    \node[anchor=east] at (0,1.125) {$\sigma'$};
    \node[anchor=north] at (10,0) {$T_0$};
    \node[anchor=north] at (8,0) {$\tilde T$};
    \node[anchor=north] at (6,0) {$t_0 + T$};
    \node[anchor=north] at (2,0) {$t_0$};
    \node[anchor=north] at (4,0) {$T$};
    \node[anchor=north] at (3,0) {$T'$};
\end{tikzpicture}
\caption{Regularity parameters of the linearized problem. The regularity decreases linearly in time with slope $-\sigma_0/ T_{\rm lin}$. In particular, all relevant pairs of time and regularity parameters fall within the triangle spanned by $(T_0, \sigma_0)$. The solution $h$ lives in the smallest triangle on the left whereas the triangle involving $t_0$ is only relevant for ensuring that $\cL_{t_0+t,u(t)}$ is of the desired regularity.}
\label{fig.triangle}
\end{figure}
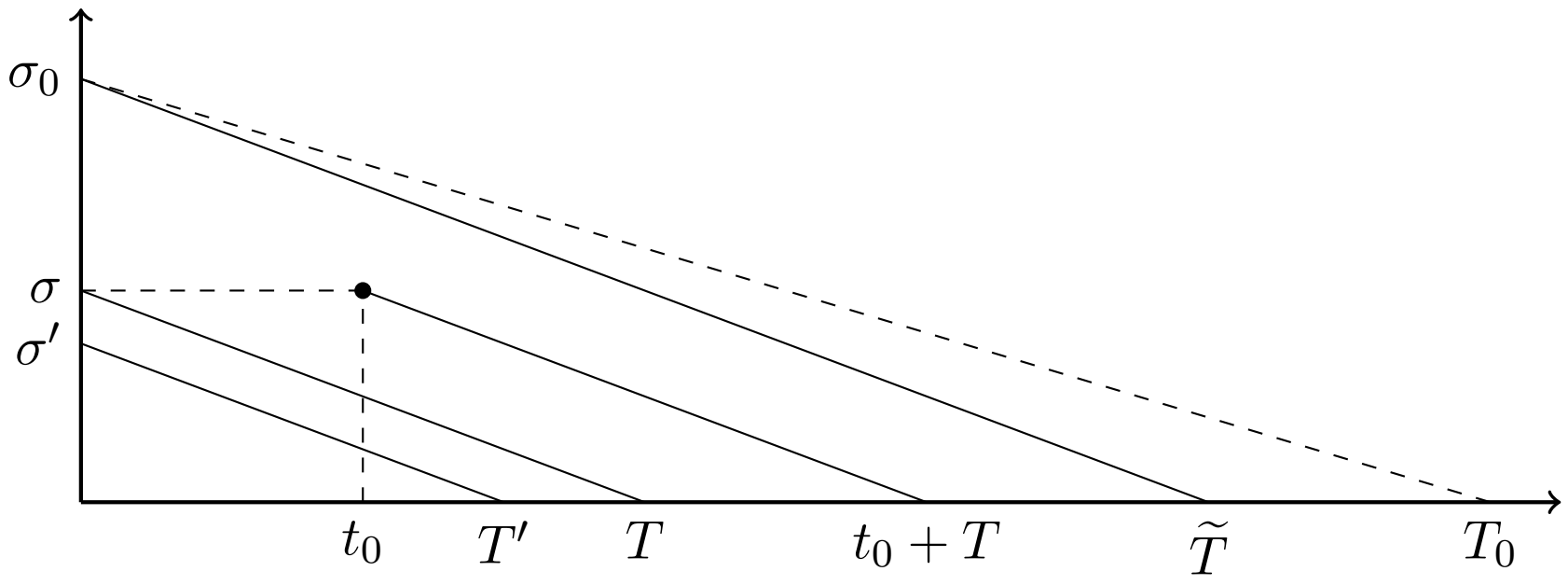

\begin{assumption}[Linearized problem]\label{ass.lin.solve}
Let $ 0 < K_0 \leq +\infty$.
We assume that there exists an $R_0>0$, a time $0 < T_{\rm lin} \leq T_0$, and parameters $\kappa_3>0$ and $a_3 \geq 0$ such that, for any regularity $0 < \sigma \leq \sigma_0$, time $0<T\leq  T_{\rm lin} \frac{\sigma}{\sigma_0}$, starting time $0\leq t_0 \leq T_{\rm lin}-T$ (see \cref{fig.triangle}),
and any trajectories $u,g\in \cB_{T,\sigma}$
with 
$\norm{u-u_0}'_{T,\sigma}\leq R_0$, 
satisfying 
\begin{equation*}
    \norm{\partial_t u}_{T,\sigma} \leq K_0,
\end{equation*}
the linearized equation
\begin{equation*}
    \partial_t h(t)
    =
    \cL_{t_0+t,u(t)}h(t)+g(t),\qquad h(0)=0
\end{equation*}
admits a unique solution (understood in the Duhamel form as in \cref{def.solution.abstract}) $h\in \cB_{T',\sigma'}$ for all $\sigma'<\sigma$, with $T'=T\sigma'/\sigma$, satisfying
\begin{equation}
    \norm{h}_{T',\sigma'}\leq \frac{\kappa_3T}{(\sigma-\sigma')^{a_3}}\norm{g}_{T,\sigma}.
    \label{eq:ass_linearized}
\end{equation}
\end{assumption}

Finally, to state the theorem, we introduce
\begin{definition}[Norm-operator compatibility]\label{def.KF.B'.to.B.norm}
We define the following quantity measuring the norm $\cB_\sigma'\to\cB_\sigma$ of the nonlinearity $\cF$, the linearized operator $\cL$, and the remainder $\cQ$. Note that it may be infinite. 
\begin{align*}
    K_\cF 
& 
    = \sup_{\substack{
    0 < \sigma \leq \sigma_0,  \, 
    0 \leq t \leq T_0
    \\
    u_1,u_2 \in \cB_{\sigma}'
    \\ 
    \norm{u_j - u_0}_{\sigma}'\leq R_0, \, j=1,2
    }}
    \Biggl(
    \frac{\norm{\cF(t,u_0)}_\sigma}{\norm{u_0}_\sigma'}
    +
    \frac{\norm{\cL_{t,u_1}(u_2-u_1)}_{\sigma}}{\norm{u_2-u_1}_{\sigma}'}
    + 
    \frac{\norm{\cQ(t,u_2,u_1)}_{\sigma}}{(\norm{u_2-u_1}_{\sigma}')^2}
    \Biggr). 
\end{align*}
It depends on the reference $T_0>0, \sigma_0> 0$, and $R_0>0$. 
\end{definition}

\begin{theorem}[Nash--Moser]
\label{thm.abstract}
Let $\sigma_0 > 0$, let $u_0\in \cB_{\sigma_0}'$, and assume \cref{ass.bdd.nonlinearity,ass.lin.solve,ass.norms} (with this $\sigma_0$) and with the constant $K_0 \geq 2 K_\cF (\norm{u_0}_{\sigma_0}'+1)$ in \cref{ass.lin.solve}. Then for every $\sigma_*$ with $\sigma_0/2 \leq \sigma_*<\sigma_0$, there exists a final time 
$$ T_*\geq C(\sigma_0-\sigma_*)^{a_1+2a_2+a_3}>0$$ 
so that Equation~\eqref{eq:abstract_PDE} admits a unique solution $u\in\cB_{T_*,\sigma_*}$ with $\norm{u-u_0}'_{T_*,\sigma_*}\leq R_0$.
(That $u$ is a solution should be understood as in \cref{def.solution.abstract}.) 
Finally, the solution $u$ is locally Lipschitz continuous in the initial datum in $\cB_{T_*,\sigma_*}$.
\end{theorem}

The proof of this result is provided in Appendix~\ref{app:Nash-Moser-proof}. 
It follows the well known Moser iteration technique, with an additional control of the distance from $u_0$, measured in terms of the norm $\norm{\cdot}'_\sigma$ along the iterations.

\begin{remark}[Bound on velocity]
In the statement we allow $K_0=+\infty$. This choice, of course, gives rise to a simpler, but weaker, statement. For our application, however, we can only verify \cref{ass.lin.solve} for a finite $K_0$.
\end{remark}

\begin{remark}[Smoothness in time]
\label{rmk.abstract.smooth.in.time}
In \cref{thm.abstract} we give only the statement that the solution $u(t)$ is continuous in time. Inspecting \eqref{eq:abstract_PDE}, however, we conclude that the solution $u(t)$ is in fact continuously differentiable in time since  $\cF(t,u(t))$ is continuous in time (with values in some appropriate $\cB_\sigma$-space). 
\end{remark}

\begin{remark}[Values of $a_i$]
When proving \cref{thm.main.W}, we use the values 
\begin{equation*}
    a_1 = \max\{2, a\}, \qquad a_2=\max\{2, a\}, \qquad a_3=0, \qquad K_0 < \infty, \qquad K_\cF < \infty,
\end{equation*}
where $a\geq 0$ is as in \cref{ass.G.abstract}.  In other words, at least two derivatives are needed when measuring the distance to $u_0$, even if our nonlinearity loses only one. This is of course due to the particular form of our equation~\eqref{eqn.nonlinear.main.geo} that involves a Laplacian.
\end{remark}

\subsection{Solving the linearized problem}
In order to verify Assumption \ref{ass.lin.solve} concerning the linearized problem, we show solvability of a general linear equation 
\begin{equation*}
    \partial_t h(t) = Lh(t) + F(t) h(t) + g(t), 
    \qquad h(0) = 0
\end{equation*}
consisting of a leading order part $L$ that can be factored out (one should have in mind a free Schrödinger evolution), a remainder that loses only one derivative $F(t)$, and a source term $g(t)$.

To state the result, we state first the assumptions on the leading order part: 
\begin{assumption}[Continuous group]
\label{ass.unitary.group}
Let $\sigma > 0$. We assume for any $0\leq \sigma' \leq \sigma$ that $L\colon D(L) \subset \cB_{\sigma'} \to \cB_{\sigma'} $ is the generator of a strongly continuous group $G(t)$ in $\cB_{\sigma'}$. That is, $G(0)=1$ and 
for all $t,s\in \R$, all $u\in \cB_{\sigma'}$, and $v\in D(L)$ we have
\begin{equation*}
    G(t+s) = G(t)G(s),
    \qquad
    \lim_{t\to 0}\norm{G(t)u - u}_{\sigma'} = 0, 
\qquad 
    \lim_{t\to 0} \norm{\frac{G(t)v - v}{t} - Lv}_{\sigma'} = 0. 
\end{equation*}
Moreover, we assume that, for some $T>0$,
\begin{equation*}
    \norm{G(t)}_{\cB_{\sigma'} \to \cB_{\sigma'}} \leq C_L
\end{equation*}
uniformly in $-T \leq t \leq T$ and $0 \leq \sigma' \leq \sigma$. 
\end{assumption}

\begin{remark}[Exponential notation]
We write $G(t) = e^{tL}$. For our applications, $L$ will be an anti-self-adjoint operator ($i$ times a Laplacian) and $G(t)$ will thus be a strongly continuous unitary group. 
\end{remark}

\begin{proposition}[Linearized Cauchy--Kovalevskaya]
\label{lem:CauchyKowalesvski}
Consider some $\sigma, T >0$.
Let $L$ be the generator of a strongly continuous group $G(t)=e^{tL}$ satisfying \cref{ass.unitary.group} for this $T$, so that
\begin{equation}
    \norm{e^{tL}}_{\cB_{\sigma'} \to \cB_{\sigma'}} \leq C_L
    \label{eq:group_L_bounded}
\end{equation}
uniformly in $t\in [-T,T]$, $0\leq\sigma'\leq \sigma.$
Let $g\in \cB_{T,\sigma}$ be some function and 
$F(t)$ be a continuous-in-time family of operators with 
\begin{equation}
    \norm{F(t)}_{\cB_{\sigma'} \to \cB_{\sigma''}} \leq \frac{C_F}{\sigma'-\sigma''} 
    \quad \textnormal{for all } 0 < \sigma'' < \sigma' \leq \sigma, \, \sigma '' \leq \sigma (t)
    \textnormal{ and all } 0\leq t \leq T, 
    \label{eq:loss_one_derivative_CK}
\end{equation}
for some $C_F>0$, where again $\sigma(t) = \sigma (1-t/T)$. 
Concretely, the continuity in time is in the strong operator topology given by \eqref{eq:loss_one_derivative_CK}.
Then the linear equation
\begin{equation}\label{eq:linearizedgeneral}
\begin{aligned}
    \partial_t h
     = L h + F(t)h + g, \qquad
    h(0)  = 0
\end{aligned}
\end{equation}
admits a unique solution $h\in \cB_{T',\sigma}$ (in Duhamel form $h(t) = \int_0^t e^{(t-s)L} (F(s)h(s) + g(s)) \, \rd s$)
satisfying
\begin{equation}
    \norm{h}_{T',\sigma} \leq 4 C_L^2 T' \norm{g}_{T',\sigma}
    \label{eq:estim_linearized.explicit}
\end{equation}
for any $T' \leq \min\left\{\frac{\sigma}{16C_F C_L^2} , T \right\}$.
\end{proposition}

This result is a linear version of the Cauchy--Kovalevskaya theorem~\cite{Nirenberg-72,Nishida-77}, because~\eqref{eq:loss_one_derivative_CK} essentially means that only one derivative is lost. More derivatives can appear in $L$, but our assumption~\eqref{eq:group_L_bounded} means that the corresponding dynamics can be factored out without affecting the regularity encoded in the $\cB_\sigma$-spaces. The proof of \cref{lem:CauchyKowalesvski} is provided in Appendix~\ref{sec.abstract.proof.CK} and follows closely~\cite{BaoGou-77,BaoGou-77b}.

\begin{remark}[Loss for the solution]
We note that there is no loss of derivatives for the solution to the linear equation~\eqref{eq:linearizedgeneral}. Namely, we can take the same $\sigma$ on the left and right of~\eqref{eq:estim_linearized.explicit}. This means we will have $a_3=0$ in~\eqref{eq:ass_linearized}. When using this result  in the context of the previous Nash--Moser scheme, $F$ and $g$ will in fact involve higher derivatives of the trajectory $u(t)$ at which the linearized operator is computed. Controlling this loss is the reason for introducing the stronger norm $\norm{\cdot}_\sigma'$.
\end{remark}

\section{The abstract geometric Kohn--Sham equations: Preliminaries}
In this section we begin the proof of well-posedness of the abstract geometric Kohn--Sham equations in \cref{thm.main.W}. The proof uses the abstract \cref{thm.abstract}. We first introduce appropriate norms and verify \cref{ass.norms,ass.bdd.nonlinearity}. 
In the next section, we consider the linearized problem and verify \cref{ass.lin.solve} and finally give the proof of \cref{thm.main.W}.

\subsection{Precise statement of solvability}
With the above analysis we next give the precise statement of solvability of Equation \eqref{eq:geometric_KS_vague}. 

To simplify our argument, we introduce the following assumption on $\boldphi_0$. It can always be ensured for $\boldphi_0$ as in \cref{thm.main.W}, see \cref{lem.assumptions.geo} below. To state it, we first define the stronger norm $\norm{\cdot}'_\sigma$ as follows.

\begin{definition}[Stronger norm]
\label{def.norm.prime}
For any $\sigma \geq 0$ and $f\in L^2(\Lambda)$ we define the norm $\norm{\cdot}_\sigma'$ and space $\cA_\sigma'$ by 
\begin{equation*}
\begin{aligned}
    \norm{f}_\sigma' 
    & = \norm{(1-\Delta)^{\max\{1, a/2\}} f}_\sigma = \norm{e^{\sigma\sqrt{-\Delta}}f}_{H^{\max\{4, 2+a\}}}, 
    \\
    \cA_\sigma' 
    & = \{ f \in L^2(\Lambda) : \norm{f}_\sigma' < \infty \},
\end{aligned}
\end{equation*}
where $a\geq 0$ is as in \cref{ass.G.abstract}. Analogously to the introduction of the $\cB_{T,\sigma}$ and $\cB_{T,\sigma}'$ spaces in \cref{sec.abstract}, we define for $T>0$, $\sigma>0$, and $f\in C^0([0,T];H^2)$
\begin{align*}
    \norm{f}_{T,\sigma} 
    & = \sup_{t\leq T} \norm{f(t)}_{\sigma(1-t/T)},
    & 
    \cA_{T,\sigma} 
    & = \{ f \in C^0([0,T];H^2) : \norm{f}_{T,\sigma} < \infty\}, 
    \\
    \norm{f}_{T,\sigma}' 
    & = \sup_{t\leq T} \norm{f(t)}_{\sigma(1-t/T)}',
    &  
    \cA_{T,\sigma}' 
    & = \{ f \in C^0([0,T];H^2) : \norm{f}_{T,\sigma}' < \infty\}. 
\end{align*}
\end{definition}

\begin{assumption}[Time and regularity parameters]
\label{ass.geo.abstract}
We assume that there exists some $T_0 > 0$ and $\sigma_0 > 0
$ such that $\cG$ satisfies \cref{ass.G.abstract} (on $[0,T_0]$ with regularity $\sigma_0$), 
that ${\boldphi}_0, |\boldphi_0|, \frac{1}{|{\boldphi}_0|}\in\cA_{\sigma_0}'$,  
and that there exists a unitary matrix $U_0\in \cA_{\sigma_0}'$ with $\boldphi_0 = {|\boldphi_0|}U_0 e_1$.
Further, without loss of generality, we assume $\sigma_0\leq 1$. 
\end{assumption}

\begin{lemma}[Validity of \cref{ass.geo.abstract}]
\label{lem.assumptions.geo}
Let $T, \sigma, \boldphi_0$
be as in \cref{thm.main.W}. 
Then, there exists some $0 < T_0\leq T$ and $0 < \sigma_0 \leq \sigma$ such that \cref{ass.geo.abstract} is satisfied. 
\end{lemma}
\begin{proof}
This follows by \cref{lemma.1/f.analytic,prop.everything.is.deform.constant,lem.bdd.gradient} below. 
\end{proof}

We shall henceforth always work under \cref{ass.geo.abstract}. 
We claim the following.

\begin{proposition}[Nonlinear equation]
\label{thm.geo.main}
Let ${\boldphi}_0$ satisfy \cref{ass.geo.abstract}.
Then there exist constants $R_0>0$ and $T>0$ such that
there exists a unique ${\boldphi}\in \cA_{T, \sigma_0/2}'$
with $\norm{{\boldphi} - {\boldphi}_0}_{T, \sigma_0/2}' \leq R_0$
and ${\boldphi}$ solves \eqref{eqn.nonlinear.main.geo}. 
Moreover, the solution $\boldphi$ is locally Lipschitz continuous in the initial data $\boldphi_0$.
\end{proposition}

The proof of \cref{thm.geo.main} uses the abstract \cref{thm.abstract}. 
What is left to do is thus to linearize the equation \eqref{eqn.nonlinear.main.geo}
and verify \cref{ass.lin.solve,ass.bdd.nonlinearity,ass.norms}.
We explain in \cref{sec.proof.main.thm} below how \cref{thm.main.W} follows from \cref{thm.geo.main}.

\subsection{Linearizing the equation}
First, we write \eqref{eqn.nonlinear.main.geo} as $\partial_t \boldphi = \cF(t,\boldphi)$ with 
\begin{equation}
\cF(t,{\boldphi}) = i\left(1 - \frac{\boldphi\boldphi^*}{|\boldphi|^2}\right)\Delta\boldphi - i\cG(t,\boldphi). 
\label{eqn.def.nonlinear.F.geo.abstract}
\end{equation}
This is now of the form \eqref{eq:abstract_PDE}. We thus linearize the nonlinear term $\cF$. To do this, denote by ${\boldphi}_1$ be the state to linearize around and ${\boldphi}_2 = {\boldphi}_1+h$ some other state. 
Taylor expanding we find, with $\phi(s) = \cF(t,s{\boldphi}_2 + (1-s){\boldphi}_1)$, 
\begin{equation*}
    \cF(t,{\boldphi}_2) = \phi(1) 
    = \phi(0) + \phi'(0) + \int_0^1 \phi''(s) (1-s)\rd s
    = \cF(t,{\boldphi}_1) + \cL_{t,{\boldphi}_1}h + \cQ(t,{\boldphi}_2,{\boldphi}_1),
\end{equation*}
whence
\begin{equation*}
    \cL_{t,{\boldphi}_1}h = \phi'(0), 
    \qquad 
    \cQ(t,{\boldphi}_2,{\boldphi}_1) = \int_0^1 \phi''(s) (1-s)\rd s. 
\end{equation*}
Evaluating the linearized operator we find 
\begin{equation}
\cL_{t,{\boldphi}} h=i\Delta h -i\frac{{\boldphi}{\boldphi}^*}{|{\boldphi}|^2}\Delta h 
    + F_{t,{\boldphi}} h
\label{eq:linearized-operator.geo}
\end{equation}
with the ``lower order'' operator $F_{t,{\boldphi}}$ given by 
\begin{equation}
\label{eqn.linearized.geo.lower.order}
    F_{t,\boldphi} h = -i \frac{h {\boldphi}^* + {\boldphi} h^*}{|{\boldphi}|^2}\Delta{\boldphi}
    + i \frac{(h^*{\boldphi} + {\boldphi}^*h){\boldphi}{\boldphi}^* }{|{\boldphi}|^4}\Delta {\boldphi}
    -i F_{t,\boldphi}^{(\cG)} h. 
\end{equation}
The linear problem to study is thus 
\begin{equation}
\begin{aligned}
    \partial_t h(t) 
    = \cL_{t,{\boldphi}(t)} h(t) + g(t), \qquad
    h(0)  = 0
\end{aligned}
\label{eqn.linearized.geo.main}
\end{equation}
for any source term $g(t)$. 
The operator in \eqref{eq:linearized-operator.geo} and the linear problem in \eqref{eqn.linearized.geo.main} are what we will study in the next sections. 
We first collect some important preliminary bounds.

\subsection{Properties of norms}
We collect here some properties of the norms $\norm{\cdot}_\sigma$ and the stronger norms $\norm{\cdot}_\sigma'$ defined in \cref{def.norm.prime,def.norms.sigma}. 
First, we recall from \cite{LauLewOld-V-26_ppt}

\begin{lemma}[{Analyticity of the reciprocal, cf.~\cite[Lems.~6.2 and 6.3]{LauLewOld-V-26_ppt}}]\label{lemma.1/f.analytic}
Let $f\in C^0([0,T];\cA_\sigma)$ be real-valued with $f(t,x) > 0$. Then there exists $0 < \sigma' \leq \sigma$ such that $1/\sqrt{f}\in C^0([0,T];\cA_{\sigma'})$.  
\end{lemma}

\begin{lemma}[Gradient bound]\label{lem.bdd.gradient}
	We have for $0 \leq \sigma' < \sigma $
	\begin{equation*}
  \norm{\abs{\nabla} f}_{\sigma'} \leq \frac{1}{\sigma-\sigma'} \norm{f}_{\sigma}.
\end{equation*}
\end{lemma}

\begin{proof}
    This follows immediately from the definition as $\abs{k} e^{\sigma'\abs{k}} \leq e^{\sigma\abs{k}}/(\sigma-\sigma')$.
\end{proof}

\begin{remark}[{Validity of \cref{ass.norms}}]
\label{rmk.Ass.norms.verified}
From \cref{def.norm.prime} it immediately follows that $\norm{f}_\sigma \leq \norm{f}_\sigma'$. 
Moreover, by \cref{lem.bdd.gradient}, we have that 
\begin{equation*}
    \norm{f}_{\sigma'}' \leq \frac{C}{(\sigma - \sigma')^{\max\{2, a\}}} \norm{f}_\sigma
\end{equation*}
for any $0 \leq \sigma' < \sigma \leq \sigma_0$. That is, \cref{ass.norms} is satisfied with $a_1 = \max\{2, a\}$. (The interpolation property in \cref{ass.norms} is obvious.)
\end{remark}

\begin{lemma}[Products]\label{lem.N=1.algebra}
For any $\sigma > 0$, we have $\norm{fg}_\sigma \leq C \norm{f}_\sigma \norm{g}_\sigma$ and $\norm{fg}_\sigma' \leq C \norm{f}_\sigma' \norm{g}_\sigma'$.
That is, the spaces $\cA_\sigma$ and $\cA_\sigma'$ are unital Banach $\ast$-algebras.
\end{lemma}

\begin{proof}
This follows from the fact that $H^2$ and $H^{\max\{4,2+a\}}$ are algebras in dimensions $D=1,2,3$.
\end{proof}

\begin{remark}[Rescaling]
For simplicity of presentation we rescale in the following the norms $\norm{\cdot}_\sigma$ and $\norm{\cdot}_{\sigma}'$ such that they satisfy \cref{lem.N=1.algebra} with $C\leq 1$. Note that this can trivially be done while still satisfying \cref{ass.norms} as in \cref{rmk.Ass.norms.verified}. 
\end{remark}

\begin{remark}[Not $C^*$-algebras]
Recall that a unital Banach $\ast$-algebra is a Banach space with 
(1) an identity element, (2) an involution playing the role of a complex conjugation, and (3) a continuous product in the sense that $\norm{fg}\leq C \norm{f}\norm{g}$. (Usually it is assumed that $C=1$ and $\norm{1}=1$. Either, but not necessarily both, can trivially be obtained after rescaling the norm.) 
This is different from $C^*$-algebras, which require the additional property (4) that $\norm{f^*f} = \norm{f}^2$. Our algebras $\cA_\sigma$ and $\cA_\sigma'$ do not satisfy this relation, as can be seen by considering $f=e^{i\theta}$. In particular, we do not have a continuous functional calculus on $\cA_\sigma$ or $\cA_\sigma'$.
\end{remark}

\begin{lemma}[Norms of reciprocals]\label{lem.bdd.reciprocals}
Let $(X, \norm{\cdot})$ be either $\cA_\sigma$ or $\cA_\sigma'$ for some $\sigma \geq 0$. 
Let $u_0 \in X$ and assume that $|u_0| = \sqrt{u_0^*u_0} \in X$ and $1/|u_0| \in X$. 
Then, there exists some $c>0$ (uniform in $\sigma \leq \sigma_0$), such that for any $u \in X$ with $\norm{u - u_0} < c$
\begin{equation*}
    \norm{|u|} + \norm{\frac{1}{|u|}} + \norm{\frac{1}{|u_0^*u|}} 
    + \norm{\frac{1}{1 + \frac{|u_0^*u|}{|u_0||u|}}}
    \leq C < \infty. 
\end{equation*}
\end{lemma}

\begin{proof}
Write
\begin{equation*}
    |u| = \sqrt{|u-u_0+u_0|^2} = |u_0| \sqrt{1 + \frac{2}{|u_0|^2}\Re u_0^*(u-u_0) + \frac{|u-u_0|^2}{|u_0|^2}}.
\end{equation*}
We note that $\sqrt{1+x}$ is a real-analytic function with radius of convergence $1$ around $x=0$. Thus, we can write $\sqrt{1+x} = \sum_{n=0}^\infty a_n x^n$ and note that this converges absolutely for $|x|<1$. 
Then we have (note that $|u-u_0|^2 = (u-u_0)^*(u-u_0)$)
\begin{align*}
    \norm{|u|}
    & \leq \norm{|u_0|} \sum_{n=0}^\infty |a_n|
    \left(
        2 \norm{\frac{1}{|u_0|}}^2
        \norm{u_0} \norm{u-u_0}
        +
        \norm{\frac{1}{|u_0|}}^2
        \norm{u-u_0}^2
    \right)^n.
\end{align*}
This clearly converges for $\norm{u-u_0} < c$ small enough.
The bound for $1/|u|$ is similar and so omitted. 
Next, we write 
\begin{align*}
\frac{1}{|u_0^*u|}
& 
    = \frac{1}{|u_0|^2} \frac{1}{\sqrt{1 + \frac{2}{|u_0|^2}\Re u_0^*(u-u_0) 
    + \frac{1}{|u_0|^4} |u_0^*(u-u_0)|^2}}. 
\end{align*}
Using that  $1/\sqrt{1+x} $ is also an analytic function with radius of convergence 1, we find similarly that $\norm{1/|u_0^*u|} < \infty$ if $\norm{u-u_0}<c$ small enough. 
The last bound is again similar and so omitted. 
This concludes the proof. 
\end{proof}

Finally, we can conclude the validity of \cref{ass.bdd.nonlinearity}

\begin{lemma}[{Validity of \cref{ass.bdd.nonlinearity}}]
\label{lem.bdd.linear.operator.geo.abstract}
Let ${\boldphi}_0$ satisfy \cref{ass.geo.abstract}
and let $\cF$ be as defined in \eqref{eqn.def.nonlinear.F.geo.abstract}. 
Then there exists $R_0>0$ and $\kappa_2 > 0$ such that,
for all $0\leq t \leq T_0$, all $0< \sigma' < \sigma \leq \sigma_0$
and all ${\boldphi}\in\cA_{\sigma}'$ with $\norm{{\boldphi} - {\boldphi}_0}_\sigma'\leq R_0$ we have 
\begin{align*}
    \norm{\cF(t,{\boldphi})}_{\sigma'} 
& 
    \leq 
    \frac{\kappa_2}{(\sigma - \sigma')^{\max\{2, a\}}} \norm{{\boldphi}}_\sigma, 
&
    \norm{\cL_{t,{\boldphi}}h}_{\sigma'}
& 
    \leq \frac{\kappa_2}{(\sigma-\sigma')^{\max\{2, a\}}} \norm{h}_\sigma, 
\\
    \norm{\cQ(t,{\boldphi}_2,{\boldphi}_1)}_{\sigma'} 
&
    \leq
    \frac{\kappa_2}{(\sigma-\sigma')^{\max\{2, 2a\}}} \norm{{\boldphi}_2 - {\boldphi}_1}_\sigma^2,
&
    \norm{F_{t,{\boldphi}}h}_{\sigma'}  
& 
    \leq 
    \frac{\kappa_2}{\sigma - \sigma'} \norm{h}_\sigma, 
\end{align*}
and
\begin{equation*}
    \norm{\cF(t,{\boldphi}_0)}_\sigma 
    \leq \kappa_2 \norm{{\boldphi}_0}_\sigma' , 
\quad
    \norm{\cL_{t,{\boldphi}}h}_{\sigma}  
    \leq 
    \kappa_2 \norm{h}_{\sigma}' , 
\quad
    \norm{\cQ(t,{\boldphi}_2,{\boldphi}_1)}_{\sigma} 
    \leq 
    \kappa_2 (\norm{{\boldphi}_2-{\boldphi}_1}_{\sigma}')^2 .
\end{equation*}
All of the above are continuous functions in time for fixed $\boldphi, \boldphi_1,\boldphi_2, h$ of the above regularity.
In particular, \cref{ass.bdd.nonlinearity} is satisfied with $a_2 = \max\{2, a\}$ and $K_\cF < \infty$, recall \cref{def.KF.B'.to.B.norm}.  
\end{lemma}

\begin{proof}
Recall \eqref{eqn.def.nonlinear.F.geo.abstract} and \cref{def.norm.prime}. By \cref{lem.bdd.reciprocals,lem.bdd.gradient,lem.N=1.algebra}, clearly the term $i(1-\frac{\boldphi\boldphi^*}{|\boldphi|^2})\Delta\boldphi$ and its contribution to the linearized operator $\cL_{t,\boldphi}$ and remainder $\cQ$ (recall \eqref{eq:linearized-operator.geo} and \eqref{eqn.linearized.geo.lower.order})
are bounded as claimed. 
Similarly, by \cref{ass.G.abstract}, the term $\cG$ and its contribution to the linearized operator and remainder are bounded as claimed as well.
Lastly, the time continuity of $\cF$ follows from that of $\cG$ assumed in \cref{ass.G.abstract}. The linearized operator is then also a continuous function in time as the uniform limit of the difference quotient and $\cQ$ as well by the exact Taylor decomposition
\end{proof}

\subsection{Unitary deformation of constants}
We prove that all vectors of orbitals $\boldphi$ can be deformed to the space-time constant vector $e_1 = (1,0,\ldots,0)\in \C^N$ using a topological argument. This is an important ingredient in the solution of the linearized problem in \eqref{eqn.linearized.geo.main}. 
More precisely, we claim the following.

\begin{proposition}[Unitary deformation of constants]
\label{prop.everything.is.deform.constant}
Let $\boldphi_0 \in \cA_\sigma'$ be non-vanishing.
Then,  there exists some $0<\sigma'\leq \sigma$ and $R_0>0$ such that: 
For any $T>0$, any $0 \leq \sigma'' \leq \sigma'$ and any $\boldphi\in\cA_{T,\sigma''}'$ with $\norm{\boldphi - \boldphi_0}_{T,\sigma''}' \leq R_0$ there exists a unitary $U\in \cA_{T,\sigma''}'$ with $\boldphi/ |\boldphi| =  U e_1$, where $e_1 = (1,0,\ldots,0)\in \C^N$. 
Moreover, we have the bounds
\begin{equation*}
    \norm{U}_{T,\sigma''}' \leq C_0, 
    \qquad 
    \norm{\partial_t U}_{T,\sigma''} \leq C_0 \norm{\partial_t \boldphi}_{T,\sigma''}
\end{equation*}
for some $C_0>0$ depending only on $\boldphi_0$, (i.e. is uniform in $\boldphi$.)
\end{proposition}

\begin{remark}[Loss of $\sigma$]
\label{rmk.loss.sigma.prop.everything.is.deform.constant}
The possible loss of $\sigma$ is due to finding a unitary for $\boldphi_0$. 
If $\boldphi_0\in \cA_{\sigma}'$ with $|\boldphi_0|, 1/|\boldphi_0|\in \cA_\sigma'$ is such that there exists a unitary $U_0\in \cA_{\sigma}'$ with $\boldphi_0 = |\boldphi_0| U_0 e_1$, then we may take $\sigma' = \sigma$ in \cref{prop.everything.is.deform.constant}. 
This will be clear from the proof. 
\end{remark}

The key step in proving \cref{prop.everything.is.deform.constant} is the following lemma, which states that a unit vector-valued function can be extended to a unitary matrix-valued one.

\begin{lemma}[Vectors extend to unitary matrices]
\label{lem.bloch.frame}
Let $D\leq 3$ and $N\geq 1$. Let $\boldsymbol v = (v_1,\ldots,v_N) \in \cA_\sigma$ satisfy $|\boldsymbol v(x)|= 1$ for all $x\in \Lambda$. Then there exists $0 < \sigma' \leq \sigma$ and a unitary matrix $U\in \cA_{\sigma'}$ with $Ue_1 = \boldsymbol v$.
\end{lemma}

\begin{remark}[Triviality of Bloch bundle]
This result is essentially a special case of what is known as ``triviality of the Bloch bundle'' or, equivalently, ``existence of a Bloch frame'' in the mathematical condensed matter literature, see \cite{Panati-2007,GonLevSir-19,FioMonPan-16} and references therein. More concretely, given an orthogonal projection, (which is $P=1_N - \ket{\boldsymbol v}\bra{\boldsymbol v}$ in our case) one considers the question of when a (smooth) frame exists, spanning the range of $P$. This is equivalent to the existence of a unitary matrix as stated in the lemma.
It is known that topological obstructions may occur for higher dimensions $D$, see \cite[Remark~III.B.2]{GonLevSir-19}. 
\end{remark}

To prove \cref{lem.bloch.frame} we first have

\begin{lemma}[Explicit unitary]
\label{lem.unitary.U0.U}
Let $\boldsymbol u,\boldsymbol v\in\C^N$ with $|\boldsymbol u| = |\boldsymbol v| = 1$ and suppose that $\boldsymbol v^* \boldsymbol u\ne 0$. 
Then $U\in \C^{N\times N}$ given by 
\begin{equation*}
\begin{aligned}
    U
& 
    =\boldsymbol v^* \boldsymbol u\left(\frac{1}{1+|\boldsymbol v^* \boldsymbol u|}
    -\frac1{|\boldsymbol v^*\boldsymbol u|}\right)\boldsymbol u \boldsymbol u^*
    -\frac{\boldsymbol v^*\boldsymbol u}{|\boldsymbol v^*\boldsymbol u|(1+|\boldsymbol v^*\boldsymbol u|)}\boldsymbol v\boldsymbol v^* 
\\ & \qquad 
    -\frac{1}{1+|\boldsymbol v^*\boldsymbol u|}\boldsymbol u\boldsymbol v^*
    +\left(1+\frac{(\boldsymbol v^*\boldsymbol u)^2}{|\boldsymbol v^*\boldsymbol u|(1+|\boldsymbol v^*\boldsymbol u|)}\right)\boldsymbol v\boldsymbol u^*
    +\frac{\boldsymbol v^*\boldsymbol u}{|\boldsymbol v^*\boldsymbol u|}
\end{aligned}
\end{equation*} 
is unitary and has $U\boldsymbol u = \boldsymbol v$. 
\end{lemma}

\begin{proof}
The claim is straightforwardly verified. We give here a proof motivating the construction. Write 
\begin{equation*}
\boldsymbol v=\overline{z}\boldsymbol u+\sqrt{1-|z|^2}\boldsymbol w, \qquad 
\boldsymbol w=\frac{\boldsymbol v-\overline{z}\boldsymbol u}{\sqrt{1-|z|^2}},
\qquad z=\boldsymbol v^*\boldsymbol u. 
\end{equation*}
Note that $\boldsymbol w$ is orthogonal to $\boldsymbol u$ and normalized. 
Let $U$ be the unitary matrix given by 
$$\begin{pmatrix}
    \overline{z}&-\sqrt{1-|z|^2}\\
    \sqrt{1-|z|^2}&z
\end{pmatrix}$$
on the space spanned by $(\boldsymbol u,\boldsymbol w)$ in the basis $(\boldsymbol u,\boldsymbol w)$ and equal to $z/|z|$ on its orthogonal complement. It maps $\boldsymbol u$ onto $\boldsymbol v$ and can be expressed as
\begin{equation*}
    U = \overline{z} \boldsymbol u\boldsymbol u^* + z \boldsymbol w\boldsymbol w^* + \sqrt{1-|z|^2}(\boldsymbol w\boldsymbol u^*-\boldsymbol u\boldsymbol w^*) + \frac{z}{|z|}(1 - \boldsymbol u\boldsymbol u^* - \boldsymbol w\boldsymbol w^*).
\end{equation*}
One verifies that $U$ has the expression given in the lemma. 
\end{proof}

\begin{lemma}[Unitary from trajectory]
\label{lem:deform_path}
Let $\boldsymbol F \in C^0([0,1];\cA_\sigma)$ be vector-valued such that $|\boldsymbol F(\lambda,x)|=1$.  
Then, there exists a unitary matrix $U(x)\in \cA_{\sigma}$
such that $\boldsymbol F(1,x)=U(x)\boldsymbol F(0,x)$.
\end{lemma}

\begin{proof}
First, clearly $1/|\boldsymbol F(\lambda,\cdot)| = 1\in \cA_\sigma$.
Next, since $\boldsymbol F$ is uniformly continuous we can for any $c>0$ find $K$ finite such that
\begin{equation*}
    \norm{\boldsymbol F\left(\frac{k}{K}, \cdot\right) - \boldsymbol  F\left(\frac{k+1}{K}, \cdot\right)}_{\sigma} \leq c, 
    \qquad k=0,\ldots, K-1. 
\end{equation*}
In particular we may ensure that $\snorm{\boldsymbol F\left(k/K, \cdot\right) - \boldsymbol F\left((k+1)/K, \cdot\right)}_{L^\infty} \leq 1/2$.  
By \cref{lem.unitary.U0.U} we can thus construct an explicit unitary matrix $U_k$ with 
\begin{equation*}
   \boldsymbol  F\left(\frac{k+1}K,x\right)=U_k(x)\boldsymbol F\left(\frac{k}K,x\right).
\end{equation*}
From the explicit form of the construction in \cref{lem.unitary.U0.U} and the bounds in \cref{lem.bdd.reciprocals} we conclude that the unitary $U(x)=U_{K-1}(x)\cdots U_{0}(x)$ has the desired properties.
\end{proof}

With the above lemmas, we can give the

\begin{proof}[Proof of \cref{lem.bloch.frame}]
For $N=1$ we may take $U = \boldsymbol v = v_1$. For $N=2$ we may take 
\begin{equation*}
    U = \begin{pmatrix}
        v_1 & \overline{-v_2} \\ v_2 & \overline{v_1}
    \end{pmatrix}.
\end{equation*}
Thus, consider $N\geq 3$. Here we note that $2N-1\geq 5 > D$. Thus, by Sard's theorem \cite[Cor.~6.11]{Lee-12} the map $\boldsymbol v$ is not surjective.
Let $\boldsymbol p\notin \boldsymbol v(\Lambda)$. 
By rotating everything with an $x$-independent unitary, we may without loss of generality assume $\boldsymbol p=-e_1$. 
We next continuously deform $\boldsymbol v$ to the constant function $\tilde{\boldsymbol v}(x) = e_1$.

First, by continuity of $\boldsymbol v$, its image is compact, and we thus have some $\eps>0$ with $\boldsymbol v(\Lambda) \subset \C^N \setminus B(-e_1,\eps)$, i.e., $1 + \Re v_1(x) = |\boldsymbol{v}(x) + e_1|^2/2 \geq \eps^2/2$ for all $x\in \Lambda$. Identifying $\C^N$ with $\R^{2N}$ we identify the unit sphere in $\C^N$ with $\mathbb{S}^{2N-1}$ and consider the stereographic projection $\cS : \mathbb{S}^{2N-1}\setminus\{-e_1\} \to \R^{2N-1}$ with $\cS(e_1) = 0$. 
Define then $\boldsymbol F(\lambda,x) = \cS^{-1}(\lambda\cS \boldsymbol v(x))$. 
This has $\boldsymbol F(0,\cdot) = \tilde{\boldsymbol v}$ and $\boldsymbol F(1,\cdot) = \boldsymbol v$.

We next prove that $\boldsymbol F\in C^0([0,1];\cA_{\sigma'})$ for some $0 < \sigma' \leq \sigma$. 
Note here the explicit expression of the stereographic projection 
\begin{align*}
    \cS& : 
    & \mathbb{S}^{2N-1} \ni (y_1,\ldots,y_{2N}) 
    & \mapsto \frac{1}{1+y_1} (y_2,\ldots,y_{2N}) \in \R^{2N-1},
    \\ 
    \cS^{-1}& : 
    & \R^{2N-1} \ni (z_1,\ldots, z_{2N-1})
    & \mapsto \frac{1}{1+|z|^2}( 1-|z|^2, 2z_1,\ldots, 2z_{2N-1}) \in \mathbb{S}^{2N-1}. 
\end{align*}
From \cref{lemma.1/f.analytic} we see that, for some $0 <\sigma'\leq \sigma$ we have $\cS \boldsymbol v \in \cA_{\sigma'}$ and, applying \cref{lemma.1/f.analytic} a second time 
we find $\boldsymbol F\in C^0([0,1];\cA_{\sigma''})$ for some $0 < \sigma'' \leq \sigma'$. 
Applying \cref{lem:deform_path} we conclude that $\boldsymbol v = U\tilde{\boldsymbol  v}$ with $U\in \cA_{\sigma''}$. 
Renaming $\sigma''$ as $\sigma'$ we arrive at the statement in the lemma.
\end{proof}

We can finally give the 

\begin{proof}[Proof of \cref{prop.everything.is.deform.constant}]
First, by \cref{lemma.1/f.analytic,lem.bdd.gradient} 
we have $|\boldphi_0|, 1/|\boldphi_0|\in \cA_{\sigma'}'$ for some $0 < \sigma' \leq \sigma$. 
Next, write $\boldphi_0 = |\boldphi_0| \frac{\boldphi_0}{|\boldphi_0|}$. Applying \cref{lem.bloch.frame} on the vector $\boldsymbol  v=\frac{\boldphi_0}{|\boldphi_0|}$ we find a $0 < \sigma'' \leq \sigma'$ and a unitary matrix $U_0\in \cA_{\sigma''}$ with $\boldphi_0 = |\boldphi_0| U_0 e_1$. 
Recalling \cref{lem.bdd.gradient} we thus have $U_0 \in \cA_{\sigma'''}'$ for any $0 < \sigma''' < \sigma''$. 
We rename the resulting $\sigma'''$ as $\sigma'$. It is the $\sigma'$ as stated in the proposition.

Let $T>0$, $\sigma'' \leq \sigma'$ and let $\boldphi\in\cA_{T,\sigma''}'$ with $\norm{\boldphi-\boldphi_0}_{T,\sigma''}'\leq R_0$ for some sufficiently small $R_0>0$ to be chosen. That is, for any $0 \leq t \leq T$ we have 
$\norm{\boldphi(t) - \boldphi_0}_{\sigma''(1-t/T)} '\leq R_0$. 
We have thus 
\begin{align*}
    |\boldphi(t)^*\boldphi_0| 
& 
    \geq |\boldphi_0|^2 - |\boldphi(t)-\boldphi_0| |\boldphi_0|
\\ & 
    \geq \norm{\frac{1}{|\boldphi_0|}}_{L^\infty}^{-2} - \norm{\boldphi(t)-\boldphi_0}_{L^\infty} \norm{\boldphi_0}_{L^\infty} 
    \geq c - CR_0  \geq c/2 > 0
\end{align*}
where we used that $\norm{f}_{L^\infty}\leq C \norm{f}_{H^2}\leq C \norm{f}_\sigma$ by the Sobolev embedding theorem and that $R_0$ is sufficiently small. In particular $\boldphi(t)^*\boldphi_0 \ne 0$ for all such $\boldphi$. 
Hence, by \cref{lem.unitary.U0.U}, we can find a unitary $U_1(t)$ with $\boldphi(t)/|\boldphi(t)| = U_1(t) \boldphi_0/|\boldphi_0| = U_1(t) U_0 e_1$. 
The unitary $U = U_1U_0$ is the desired unitary. It remains to prove the claimed bounds on $U$. 
From the explicit expression of $U_1$ in \cref{lem.unitary.U0.U} and the bounds in \cref{lem.bdd.reciprocals} 
we immediately have the bound $\norm{U}_{T,\sigma''}' \leq C_0$, where $C_0$ only depends on $\boldphi_0$. 
Next, since $U_0$ is time-independent, we have $\partial_t U = \partial_t U_1 U_0$. Thus, it suffices to bound $\partial_t U_1$. 
Recalling the explicit formula for $U_1$ from \cref{lem.unitary.U0.U}
we find an explicit formula for $\partial_t U_1$ (by a straightforward but tedious computation). This may be estimated with the bounds from \cref{lem.bdd.reciprocals} yielding the desired bounds.
\end{proof}

\section{Solving the linearized equation}

The last ingredient in the proof of \cref{thm.geo.main} is to verify that the linearized problem~\eqref{eqn.linearized.geo.main} is solvable without any loss of derivative. This is the most important part of the Nash--Moser scheme. Concretely, we prove

\begin{proposition}[Solution of the linearized problem]
\label{prop.geo.linear.is.solvable} 
Let  $\boldphi_0$ satisfy \cref{ass.geo.abstract} and let $K_0\geq 1$ be some constant.
Then, there exists $R_0, \tilde c, \tilde C >0$ such that, for any $0< T\leq T_0$, any $0 < \sigma \leq  \sigma_0$, any $\boldphi\in \cA_{T,\sigma}'$ with $\norm{\boldphi-\boldphi_0}_{T,\sigma}' \leq R_0$ and $\norm{\partial_t \boldphi}_{T,\sigma}\leq K_0$, any $g\in \cA_{T,\sigma}$, and any $T' \leq \min \{T, \tilde c \sigma\}$, 
there exists a unique solution $h\in \cA_{T',\sigma}$ to \eqref{eqn.linearized.geo.main} with $\norm{h}_{T',\sigma} \leq \tilde C T' \norm{g}_{T',\sigma}$. 
The constants $\tilde c, \tilde C > 0$ only depend on $\boldphi_0$, $R_0$, $K_0$ and the constant in \eqref{eqn.loss.linear.G}. In particular, they are uniform in $T$ on some interval and hence for fixed $\sigma$ and $T$ small enough we may choose $T'=T$.
\end{proposition}

\begin{remark}[{Validity of \cref{ass.lin.solve}}]
This immediately gives that the geometric equation \eqref{eqn.nonlinear.main.geo} satisfies \cref{ass.lin.solve} 
for the time $ T_{\rm lin} = \min \{T_0, \tilde c \sigma_0\}$, any constant $K_0\geq 1$ and with $a_3=0$.
The independence from the starting time is clear since \cref{ass.G.abstract} is uniform on the full time interval.
Note that for \eqref{eq:ass_linearized} we can apply \cref{prop.geo.linear.is.solvable} on the smaller triangles (in $(T,\sigma)$-space) as the constants are uniform.
\end{remark}

\begin{proof}[Proof of \cref{prop.geo.linear.is.solvable}]
First, using \cref{lem.bdd.reciprocals} we find that if $R_0$ is small enough, then $\boldphi$ with $\norm{\boldphi-\boldphi_0}_{T,\sigma}' \leq R_0$ satisfies
$\max\{1, \snorm{1/|\boldphi|^2}_{T,\sigma}', \norm{\boldphi}_{T,\sigma}'\} \leq C_1$, 
where $C_1$ depends only on $\boldphi_0$ and $R_0$; it can be chosen uniformly in time. To see this, note that the constant in \cref{lem.bdd.reciprocals} depends only on norms of functions of $\boldphi_0$ and the Taylor coefficients of the relevant analytic functions.

Furthermore, using \cref{prop.everything.is.deform.constant}, up to possibly shrinking $R_0$ we find that for any $\boldphi$ with $\norm{\boldphi-\boldphi_0}_{T,\sigma}' \leq R_0$ we have a unitary $U$ such that 
$\boldphi/|\boldphi| = Ue_1$. (Recall \cref{rmk.loss.sigma.prop.everything.is.deform.constant}, that there is no loss of $\sigma$ in \cref{prop.everything.is.deform.constant} under \cref{ass.geo.abstract}.)
Moreover, 
\begin{equation*}
\norm{U}_{T,\sigma}' \leq C_0, 
\qquad 
\norm{\partial_t U}_{T,\sigma} \leq C_0 \norm{\partial_t \boldphi}_{T,\sigma} \leq C_0 K_0, 
\end{equation*}
with the constant $C_0$ depending only on $\boldphi_0$ and being thus independent of $\boldphi$. 
Recalling \cref{def.norm.prime} we thus note that 
\begin{equation*}
    \norm{\nabla U}_{T,\sigma} \leq \norm{U}_{T,\sigma}' \leq C_0
    \quad \textnormal{and} \quad 
    \norm{\Delta U}_{T,\sigma} \leq \norm{U}_{T,\sigma}' \leq C_0. 
\end{equation*}
All these estimates are again uniform in $T$ and $\sigma$ on some intervals by \cref{prop.everything.is.deform.constant}.

Next, for $h$ solving \eqref{eqn.linearized.geo.main}, we define $k=U^*h$ and rewrite \eqref{eqn.linearized.geo.main} as an equation for $k$. We find  
\begin{align*}
    \partial_t k
& 
    = \partial_t U^* Uk + U^* \partial_t (Uk)
\\ & 
    = \partial_t U^* Uk
    + U^*\left(i \Delta(Uk) - i \frac{\boldphi\boldphi^*}{|\boldphi|^2}\Delta(Uk) + F_{t,\boldphi(t)}Uk + g\right)
\\ & 
    = i \Delta k - i e_1e_1^*\Delta k 
        + U^*F_{t,\boldphi(t)}Uk
\\* & \quad 
        + i\left(1 -  e_1e_1^*\right)
        \left(2 U^*\nabla U \nabla k + U^*\Delta U k\right)
        + \partial_t U^* Uk + U^* g.        
\end{align*}

To solve this equation, we apply \cref{lem:CauchyKowalesvski} and factor out the unitary group corresponding to $L= i(1- e_1e_1^*)\Delta$,   
which is clearly an isometry on the spaces $\cA_{\sigma}$.
Thus, for verifying the other assumption of \cref{lem:CauchyKowalesvski}, we now bound the remaining terms.

The inhomogenous term is easily bounded as 
\begin{equation*}    
\norm{U^*g}_{T,\sigma} 
\leq   \norm{U}_{T,\sigma} \norm{g}_{T,\sigma} 
\leq  C_0 \norm{g}_{T,\sigma}.
\end{equation*}
For estimating the operator norm of the modified subleading terms we take  $0 < \sigma'' < \sigma' \leq \sigma, \, \sigma '' \leq \sigma (t)$ and compute for any $f\in \cA_{\sigma'}$
\begin{equation*}
\norm{\partial_t U^*(t) U(t) f}_{\sigma''} 
   \leq 
     \norm{\partial_t U^*(t)}_{\sigma''} \norm{U(t)}_{\sigma''} \norm{f}_{\sigma''}
    \leq C_0^2 K_0 \norm{f}_{\sigma''}. 
\end{equation*}

Next, using \cref{lem.bdd.gradient}, {and that $\sigma''  < \sigma' \leq \sigma \leq \sigma_0 \leq 1$}
\begin{align*}
& 
    \norm{\left(1 - e_1e_1^*\right)
    \left(2U^*(t)\nabla U(t) \nabla + U^*(t)\Delta U(t)\right)f}_{\sigma''}
\\ & \quad  
    \leq 
        2   \norm{U(t)}_{\sigma''} \norm{\nabla U(t)}_{\sigma''} \frac{1}{\sigma' - \sigma''}
        \norm{f}_{\sigma'}
        + 
        \norm{U(t)}_{\sigma''} \norm{\Delta U(t)}_{\sigma''}
    \norm{f}_{\sigma''}
    \leq \frac{3  C_0^2}{\sigma'-\sigma''} \norm{f}_{\sigma'}. 
\end{align*}
Finally, 
\begin{align*}
    \norm{U^*(t)F_{t,\boldphi(t)}U(t) f}_ {\sigma''}
    & \leq   \norm{U(t)}_{\sigma''} \norm{F_{t,\boldphi(t)}U(t) f}_ {\sigma''}\\
    & \leq C_0  
    \norm{\frac{(U(t) f) {\boldphi(t)}^* + {\boldphi(t)} (U(t) f)^*}{|{\boldphi(t)}|^2}\Delta{\boldphi(t)}}_ {\sigma''}\\
    &\quad + C_0  
    \norm{\frac{((U(t) f)^*{\boldphi(t)} + {\boldphi(t)}^* (U(t) f)){\boldphi(t)}{\boldphi(t)}^* }{|{\boldphi(t)}|^4}\Delta {\boldphi(t)}}_ {\sigma''}\\
    &\quad + C_0  
    \norm{F_{t,\boldphi(t)}^{(\cG)} (U(t) f)}_ {\sigma''}
    ,
\end{align*}
where we inserted \eqref{eqn.linearized.geo.lower.order}. For the last term we use the bound \eqref{eqn.loss.linear.G} (naming that constant $C_{F^\cG}$ and assuming $C_{F^\cG}\geq 1$ without loss of generality) to obtain
\begin{align*}
    \norm{F_{t,\boldphi(t)}^{(\cG)} (U(t) f)}_ {\sigma''} 
    \leq 
    C_0   C_{F^\cG}
    (\norm{ U(t) f}_ {\sigma''} + \norm{\nabla(U(t) f)}_ {\sigma''})
     \leq \frac{3   C_0 C_{F^\cG}}{\sigma'-\sigma''} \norm{f}_{\sigma'}
\end{align*}
The first two terms are bounded by
\begin{align*}
    2C_0^2  
    \left(
    \norm{\boldphi(t)}_{\sigma''}\norm{\Delta \boldphi(t)}_{\sigma''}\norm{\frac{1}{\abs{\boldphi(t)}^2}}_{\sigma''}
    +\norm{\boldphi(t)}_{\sigma''}^3\norm{\Delta \boldphi(t)}_{\sigma''}\norm{\frac{1}{\abs{\boldphi(t)}^2}}_{\sigma''}^2
    \right)
    \norm{f}_{\sigma'}\\
    \leq 4C_0^2  
    C_1^6
    \norm{f}_{\sigma'}.
\end{align*}
We thus have that the relevant operator norm is bounded by
$$
\frac{C_0^2 }{\sigma' - \sigma''} 
\left(
4 K_0
+3 C_{F^\cG}
+4 C_1^6
\right)
\leq
\frac{4C_0^2 }{\sigma' - \sigma''} 
\left(
K_0
+C_{F^\cG}
+C_1^6
\right)
=: \frac{\tilde C_1}{\sigma' - \sigma''}.
$$
Note that the linear operator is also continuous in time in the operator topology due to the continuity of $F_{\cdot,\boldphi(\cdot)}^{(\cG)}$ and that of $U$.
Hence, the assumptions of \cref{lem:CauchyKowalesvski} are satisfied with $C_L = 1$ and this modified constant 
$\tilde C_1$ which only depends on $\boldphi_0$, $R_0$, $K_0$ and $C_{F^\cG}$.
From \cref{lem:CauchyKowalesvski} we thus find a unique solution $k$ with $\norm{k}_{T',\sigma} \leq 4 C_0 T' \norm{g}_{T',\sigma}$ for any $T' \leq \min \{\sigma/(16 \tilde C_1), T \} =: \min\{\tilde c \sigma, T\}$.  
Noting the bound $\norm{h}_{T',\sigma}\leq C_0  \norm{k}_{T',\sigma}$, we obtain the desired bound on the solution.
Lastly, as the constants are uniform in $T$, we can pick $T'=T$ if $T < \tilde c \sigma$.
\end{proof}

\subsection{Final steps in the proof of \texorpdfstring{\cref{thm.geo.main}}{Proposition~\ref*{thm.geo.main}}}

With the above analysis we can finally give the

\begin{proof}[Proof of \cref{thm.geo.main}]
The proof uses \cref{thm.abstract}. The assumption on compatibility of norms (\cref{ass.norms}) follows by \cref{lem.bdd.gradient}, recall \cref{rmk.Ass.norms.verified}. Here we have $a_1=\max\{2,a\}$. 
Next, the assumption on boundedness of both the nonlinear and linear terms (\cref{ass.bdd.nonlinearity}) follows by \cref{lem.bdd.linear.operator.geo.abstract}. Here we have $ a_2=\max\{2,a\}$. 
Finally, the assumption on solvability of the linearized problem (\cref{ass.lin.solve}) follows by \cref{prop.geo.linear.is.solvable} taking $K_0 = 2 K_\cF (\norm{{\boldphi}_0}_{\sigma_0}'+1) +1$, noting that $K_\cF < \infty$ by \cref{lem.bdd.linear.operator.geo.abstract}. Here we have $a_3 = 0$. Hence, the statement follows from by \cref{thm.abstract}.
\end{proof}

\subsection{Final steps in the proof of \texorpdfstring{\cref{thm.main.W}}{Theorem \ref*{thm.main.W}}}
\label{sec.proof.main.thm}

Finally, we give the 

\begin{proof}[Proof of \cref{thm.main.W}]
First, by \cref{lem.assumptions.geo} we have that $\boldphi_0$ satisfies \cref{ass.geo.abstract} for some $\sigma_0 \leq \sigma$. 
From \cref{thm.geo.main} we thus have a unique solution 
${\boldphi}\in \cA_{T, \sigma_0/2}'$.
Recalling first the definition of $\cA_{T,\sigma_0}'$ we see that $\boldphi \in C^0([0,T/2]; \cA_{\sigma_0/4}')$. 
Next, recalling the equation \eqref{eqn.nonlinear.main.geo}, we see that for $\sigma' < \sigma_0/4$ the derivative satisfies
\begin{equation*}
        \norm{\partial_t \boldphi }_{\sigma'}
       \leq \norm{\left(1-\frac{\boldphi\boldphi^*}{|\boldphi|^2}\right)(-\Delta\boldphi) }_{\sigma'}
        + \norm{ \cG(t, \boldphi)}_{\sigma'}
         \leq C
        \norm{ \boldphi }_{\sigma'}'\left(1+ \norm{ \boldphi }_{\sigma'}^2\norm{\frac{1}{|\boldphi|}}_{\sigma'}^2\right)
        ,
\end{equation*}
where we used the product rule from \cref{lem.N=1.algebra} together with \cref{def.norm.prime} as well as \cref{ass.G.abstract}. Then by using also \cref{lem.bdd.reciprocals} and again \cref{def.norm.prime}, the right-hand-side is controlled using $\sup_t \norm{ \boldphi(t) }_{\sigma_0/4}$. Note that similarly, $\partial_t \boldphi$ is continuous in time since $\boldphi$ and $\cG$ are (using \cref{ass.G.abstract}), showing that $\boldphi\in C^1([0,T'];\cA_{\sigma'})$ where $T'=T/2$. This shows the existence.

Next, we prove the uniqueness of the solution in the space $C^1([0,T'];\cA_{\sigma'})$.
Assume that there are two solutions $\boldphi_1, \boldphi_2\in C^1([0,T'];\cA_{\sigma'})$ that agree only up to some time $T_u< T'$ (meaning that there exists $t_n\searrow T_u$ with $\boldphi_1(t_n) \ne \boldphi_2(t_n)$). We then consider the PDE at starting time $T_u$. Note that \cref{ass.geo.abstract} still holds for the initial data $\boldphi_1(T_u)=\boldphi_2(T_u)$. Without loss of generality we set then $T_u=0$. Then we can apply \cref{thm.geo.main} again to find a unique solution in ${\boldphi}\in \cA_{T'', \sigma''}'$ where $0<T''\leq T'$, $0<\sigma''< \sigma'$. But both $\boldphi_1, \boldphi_2$ are solutions in this space, hence they are equal on $[0,T'']$ contradicting the definition of $T_u$.
Note that the same argument also works for \cref{rmk:main_stronger_uniqueness}.

Finally, the local Lipschitz continuity of the solution map follows from that in \cref{thm.geo.main}. 
Indeed, the Lipschitz continuity $\cA_\sigma \ni \boldphi_0 \mapsto \boldphi \in C^0([0,T'];\cA_{\sigma'})$ follows from \cref{thm.geo.main}. Next, noting that $\cG$ is Lipschitz continuous in the state (from \eqref{eq:linearize_abstract}), the Lipschitz continuity of $\cA_\sigma \ni \boldphi_0 \mapsto \partial_t\boldphi \in C^0([0,T'];\cA_{\sigma'})$ follows from \eqref{eqn.nonlinear.main.geo}.
\end{proof}

\section{Well-posedness of the geometric Kohn--Sham equations}\label{sec:geometric_equation}

In this section we explain in detail how one arrives at the nonlinear \cref{eq:geometric_KS_matrixM,eq:geometric_KS_noM} and we properly define the  nonlinear expressions to be used for $W$ and $M$ in~\eqref{eq:geometric_KS_matrixM}, so that the corresponding $\cG$ satisfies \cref{ass.G.abstract}. Finally, we give the proof of \cref{thm.geo.W.exists}.

\subsection{Geometric considerations}
Recall the non-interacting Schrödinger equation \eqref{eq:Schrodinger_non_interacting}
\begin{equation}\label{eqn.SE.rewritten}
    \partial_t \boldphi(t) = -i(-\Delta + V(t)) \boldphi(t), 
    \qquad \boldphi(0) = \boldphi_0. 
\end{equation}
As explained in the introduction, to enforce the constraint \eqref{eq:constraint_rho} that $|\boldphi|^2 = \rho$ for a given (time-independent) function $\rho$, we replace the equation by adding to the right-hand-side a vector in the ``normal space'' $\cN_\boldphi\cM$ of the set of all vectors satisfying the constraint $\cM = \{\boldphi : |\boldphi|^2 = \rho\}$. 
This arose from geometric considerations of replacing the equation by that of $\partial_t\boldphi$ being instead the projection onto the tangent space of the right-hand-side of \eqref{eqn.SE.rewritten}.

Analogously, to enforce the orthonormality constraint $\int \boldphi\boldphi^* \,\rd x = 1_N$ that the orbitals in $\boldphi$ stay orthonormal, we must thus add to the right-hand-side of \eqref{eqn.SE.rewritten} a term from the normal space of the manifold $\tilde\cM = \{\boldphi : \int \boldphi\boldphi^*=1_N\}$ of vectors of orthonormal orbitals.

We easily compute the tangent space as  
\begin{align*}
\cT_{\boldphi}\tilde\cM 
    & = \left\{
        \boldsymbol{\delta} 
        \in \cA_\sigma
        \ : \ 
        \int_\Lambda (\boldsymbol{\delta} \boldphi^* + \boldphi\boldsymbol{\delta}^*) \, \rd x = 0
    \right\}. 
\end{align*}
Noting that a matrix vanishes if and only if its trace against all hermitian matrices does, we find 
\begin{equation*}
    \cT_{\boldphi}\tilde\cM 
    = \left\{ \boldsymbol{\delta} \in \cA_\sigma \ : \ \Re \pscal{\boldsymbol{\delta}, M \boldphi} = 0 \quad \forall M=M^*\in \C^{N\times N}\right\}. 
\end{equation*}
Thus, we see that the normal space is 
\begin{equation*}
        \cN_\boldphi \tilde\cM 
        = \left\{
        M \boldphi \ :\  M^* = M \in \C^{N\times N} 
    \right\}
\end{equation*}
and thus the resulting equation is 
\begin{equation}\label{eqn.nonlinear.geo.ini}
    i \partial_t \boldphi(t) = (-\Delta + V(t) + i W(t) - i M(t)) \boldphi(t),
    \qquad \boldphi(0) = \boldphi_0
\end{equation}
where the (real-valued) function $W(t,x)$ and (hermitian) matrix $M(t)$ are given implicitly by the constraints 
\begin{equation}\label{eqn.nonlinear.geo.constraints}
    |\boldphi|^2 = \rho, 
    \qquad \textnormal{and} \qquad 
    \int \boldphi\boldphi^* \, \rd x = 1_N. 
\end{equation}
Finally, as explained in \cite{MAQUI_TDDFT-26,MAQUI_finite-26,MAQUI_continuous_long-26}, the equation does not change if one considers time-dependent constraints.\footnote{The argument is essentially that the change of manifold leads one to add a vector in the normal space to the equation. Since we anyway leave the correcting vectors in the normal space(s) (being here $W\boldphi$ and $M\boldphi$) as implicitly given by the constraints, these additional terms can simply be absorbed in them. That is, for a time-dependent density $\rho(t)$, the problem to solve is still \eqref{eqn.nonlinear.geo.ini}--\eqref{eqn.nonlinear.geo.constraints}.}

\subsection{Modified continuity equation}

For later purposes, it will be useful to consider \eqref{eq:geometric_KS_matrixM} (being the same as \eqref{eqn.nonlinear.geo.ini}) with a more general function $W$ and matrix $M$ and determine an equation linking the density $|\boldphi|^2$ with the particular pair $(W,M)$. From this link we then \emph{define} the functionals $W_\boldphi$ and $M_\boldphi$ for which we claim then that the corresponding solution satisfies $|\boldphi|^2=\rho$. This is similar to the study of the \emph{force-balance equation} in \cite{LauLewOld-V-26_ppt} and how it is used there to define the nonlinear potential $V_\Psi$.

More precisely, we will not consider any pair $(W,M)$, but only those preserving the orthonormality \eqref{eq:orthonormality} of $\boldphi$. 
Recall from~\eqref{eqn.derive.formula.M} that the orthonormality constraint~\eqref{eq:orthonormality} holds if and only if the matrix $M$ satisfies
$M=\int_\Lambda W\boldphi\boldphi^*\,\dx$
for all times. 
Thus, we consider for any real-valued function $W$ the equation
\begin{equation}
\label{eq.external.W.to.prove.force.balance}
    i\partial_t \boldphi = \left(-\Delta + V + i W - iM_{W,\boldphi} \right)\boldphi, 
    \qquad 
    M_{W,\boldphi} = \int \boldphi W \boldphi^*. 
\end{equation}
Write $\rho_\boldphi = |\boldphi|^2$ and compute the time-derivative $\partial_t \rho_\boldphi = \partial_t|\boldphi|^2$. We find 
\begin{align*}
    \partial_t \rho_\boldphi 
     = 2 \Re {\boldphi}^* (i\Delta {\boldphi} - iV{\boldphi} +W\boldphi - M_{W,\boldphi}\boldphi)
    = 2 \Re ({\boldphi}^* i\Delta {\boldphi}) + 2W \rho_\boldphi - 2{\boldphi}^*M_{W,\boldphi}{\boldphi}. 
\end{align*}
To this we next add and subtract 
$2i\Im{\boldphi}^*i\Delta{\boldphi}$. 
Note that 
\begin{equation}\label{eqn.Delta.rho.phi}
    \Delta\rho_\boldphi
    =\Delta|{\boldphi}|^2
    =2\Re{\boldphi}^*\Delta{\boldphi} +2|\nabla{\boldphi}|^2 
    =2\Im{\boldphi}^*i\Delta{\boldphi} + 2|\nabla{\boldphi}|^2. 
\end{equation}
Thus, we have 
\begin{equation}
    \partial_t\rho_\boldphi = 2 {\boldphi}^*i\Delta{\boldphi} - i(\Delta\rho_\boldphi - 2|\nabla{\boldphi}|^2) + 2W\rho_\boldphi - 2{\boldphi}^*M_{W,\boldphi}{\boldphi}.
    \label{eqn.solve.W.ini}
\end{equation}
Next, recalling that $M_{W,\boldphi} = \int W \boldphi \boldphi^*$, we thus see that 
\begin{align*}
    M_{W,\boldphi} - \int \frac{1}{\rho_\boldphi} \boldphi\boldphi^* M_{W,\boldphi} \boldphi\boldphi^*
&
    = \int \frac{\partial_t \rho_\boldphi - 2i{\boldphi}^*\Delta{\boldphi} + i\Delta\rho_\boldphi - 2i|\nabla{\boldphi}|^2}{2\rho_\boldphi}
    \boldphi\boldphi^*
\\ & 
    = \int \frac{\partial_t \rho_\boldphi - 2 \Re ({\boldphi}^*i\Delta{\boldphi})}{2\rho_\boldphi}
    \boldphi\boldphi^*,
\end{align*}
where we used \eqref{eqn.Delta.rho.phi}. 
Recalling that $\boldphi$ is orthonormal, $\int\boldphi\boldphi^*=1_N$, we can rewrite the left-hand-side as 
\begin{equation*}
    M_{W,\boldphi} - \int \frac{1}{\rho_\boldphi} {\boldphi}{\boldphi}^* M_{W,\boldphi} {\boldphi}{\boldphi}^* \, \rd x 
    = \int \left(1 - \frac{{\boldphi}{\boldphi}^*}{|{\boldphi}|^2}\right) M_{W,\boldphi} {\boldphi}{\boldphi}^*\,\rd x
    = S_\boldphi M_{W,\boldphi},
\end{equation*}
where we defined $S_{{\boldphi}} : \C^{N\times N} \to \C^{N\times N}$ by $S_{{\boldphi}} A = \int \left(1 - \frac{{\boldphi}{\boldphi}^*}{|{\boldphi}|^2}\right) A {\boldphi}{\boldphi}^*\,\rd x$. That is, we have 
\begin{equation}
    S_\boldphi M_{W,\boldphi} = 
    \int \frac{\partial_t \rho_\boldphi - 2 \Re (\boldphi^* i \Delta\boldphi)}{2\rho_\boldphi} \boldphi\boldphi^*
    .
    \label{eqn.solve.M.ini}
\end{equation}
\Cref{eqn.solve.M.ini,eqn.solve.W.ini} are together the \emph{modified continuity equation}, which here assumes the same role as the force-balance equation did in \cite{LauLewOld-V-26_ppt}.

\begin{definition}[{Matrix operator on traceless matrices}]
\label{rmk.def.S.perp}
Note that, for any state ${\boldphi}$, $S_{{\boldphi}}$ satisfies $S_{\boldphi} 1_N = 0$ and $\Tr S_{\boldphi} A = 0$ for any $A \in \C^{N\times N}$ using cyclicity of the trace. 
Moreover, for orthonormal $\boldphi$, we have that $S_\boldphi$ preserves hermiticity. 
Since we shall consider $\boldphi$ not necessarily orthonormal cf.~\cref{thm.abstract}, we define $\mfh_0 = \{A \in \C^{N\times N} : A^* = A, \Tr A = 0\}$ as the space of traceless hermitian matrices, and $\Pi_{0}$ as the orthogonal projection (with respect to the real Hilbert--Schmidt inner product) onto $\mfh_0$, i.e., $\Pi_{0}A = \frac{A + A^*}{2} - \frac{\Re \Tr A}{N}1_N$. Then, we define the restriction 
\begin{equation}\label{eqn.define.S.perp}
    S_{{\boldphi}}^\perp : 
    \mfh_0 \to \mfh_0, 
    \qquad 
    S_{\boldphi}^\perp A = \Pi_{0}( S_{\boldphi} A)
    = \Pi_0 \int \left(1 - \frac{{\boldphi}{\boldphi}^*}{|{\boldphi}|^2}\right) A {\boldphi}{\boldphi}^*\,\rd x. 
\end{equation}
Note that if $\boldphi$ is orthonormal, then the projection $\Pi_0$ in \eqref{eqn.define.S.perp} is superfluous. 
Moreover, $\Re \Tr B S_{\boldphi}^\perp A = \Tr\left(\frac{AB + BA}{2} \int \boldphi\boldphi^* \, \rd x\right) -  \int \frac{\boldphi^*B \boldphi \boldphi^* A \boldphi}{|\boldphi|^2} \, \rd x$ for any $\boldphi$ and $A,B\in \mfh_0$. Since this is symmetric in $A$ and $B$, we conclude that $S_\boldphi^\perp$ is self-adjoint on $\mfh_0$ for any $\boldphi$.
(The notation $\perp$ arises from the fact that $\mfh_0$ is the set of hermitian matrices orthogonal to the identity.)
\end{definition}

\begin{definition}[The nonlinear geometric functionals]\label{def:WM_formulas}
Solving \eqref{eqn.solve.W.ini} for $W$ and replacing most instances of $\rho_\boldphi$ by $\rho$ in \eqref{eqn.solve.W.ini} and \eqref{eqn.solve.M.ini} we are led to the definitions of the nonlinear geometric functionals. 
With the choice of gauge $\int W\rho = 0$ we have $\Tr M_{W,\boldphi}=0$ if $|\boldphi|^2=\rho$. We thus impose a vanishing trace and define $M_\boldphi$ as (recall \cref{rmk.def.S.perp})
\begin{equation}
    \label{eqn.def.M.phi}
    M_\boldphi = \left(S_{{\boldphi}(t)}^\perp\right)^{-1} \Pi_0
    \int \frac{\partial_t \rho - 2 \Re(\boldphi^* i \Delta\boldphi)}{2\rho} \boldphi\boldphi^* \, \rd x.
\end{equation}
Then, recalling \eqref{eqn.solve.W.ini}
we define the function $W_\boldphi$ as 
\begin{equation}
\label{eqn.def.W.phi}
    W_\boldphi = -i \frac{\boldphi^*\Delta\boldphi}{|\boldphi|^2} + \frac{\partial_t \rho + i\Delta\rho - 2i|\nabla{\boldphi}|^2 + 2{\boldphi}^*M_{\boldphi}{\boldphi}}{2\rho}
    .
\end{equation}
We shall consider initial conditions ${\boldphi}_0$ for which the operator $S_{{\boldphi}_0}^\perp$ is invertible and propagate this in time. 
(Note that $M_\boldphi$ is not necessarily the same as $\int W_\boldphi \boldphi \boldphi^*$. They are not the same functional. 
From \eqref{eqn.solve.W.ini} and \eqref{eqn.solve.M.ini} above, they in fact agree if $\boldphi$ is orthonormal with $|\boldphi|^2=\rho$, but not necessarily otherwise.)
\end{definition}

Inserting $W=W_\boldphi$ and $M=M_\boldphi$ (defined in \eqref{eqn.def.M.phi} and \eqref{eqn.def.W.phi}) into \eqref{eqn.nonlinear.geo.ini}, we find the equation
\begin{equation}  
\label{eqn.nonlinear.main.geoKS}
\boxed{
    \partial_t {\boldphi} 
    = i \left(1 - \frac{{\boldphi}{\boldphi}^*}{|{\boldphi}|^2}\right) \Delta {\boldphi} + \frac{\partial_t\rho -2i\rho V + i\Delta\rho - 2 i |\nabla{\boldphi}|^2}{2\rho}{\boldphi} 
    + \frac{{\boldphi}^*M_\boldphi{\boldphi}}{\rho}{\boldphi} - M_\boldphi {\boldphi}
    .
}
\end{equation}
This is indeed of the form \eqref{eq:geometric_KS_vague}.
\Cref{eqn.nonlinear.main.geoKS} is the central equation to study in order to prove \cref{thm.geo.W.exists}. This is done in the subsequent subsections.

\begin{remark}[Order of solving the constraints]
\label{rmk.order.solving.constraints}
In the above computation we essentially ``solved first for $W$ and subsequently for $M$''. More precisely, viewing \eqref{eqn.solve.W.ini} as a formula for $W$, it is given in terms of $M_{W,\boldphi}$, which we of course know to be given by $M_{W,\boldphi} = \int \boldphi W \boldphi^*$. Had we expanded this and solved the equation for $W$, we would have had to invert an operator on the infinite-dimensional space $\cA_\sigma$. With our way of writing the equations, we instead only have to invert an operator when we subsequently solve for $M$; namely the operator $S_\boldphi$. 
This is an operator on a finite-dimensional space (of $N\times N$ matrices), and is thus much better behaved. 
\end{remark}

\begin{remark}[Interacting problem]
\label{rmk.interacting.details}
For the interacting case discussed above in \cref{rmk.interacting}, we cannot write the equation in terms of orbitals. This effectively means that we are forced to ``solve the equations first for $M$ and then for $W$'' in the language of the non-interacting problem discussed above. That is, we cannot circumvent having to invert an operator on the infinite-dimensional space $\cA_\sigma$ (or rather, its many-body analogue). This is a key difficulty in studying the interacting system. 
\end{remark}

\subsection{Bounds on the functional \texorpdfstring{$\cG$}{G}}
In this section, we verify that the functional $\cG$ appearing in \eqref{eqn.nonlinear.main.geoKS} (recall \eqref{eqn.nonlinear.main.geo}) satisfies \cref{ass.G.abstract}. First, as in \cref{lem.assumptions.geo}, we have that the following is satisfied for some $\sigma_0 >0$ for any $\rho,\boldphi_0,V$ as in \cref{thm.geo.W.exists}.

\begin{assumption}[Time and regularity parameters]
\label{ass.geo}
We assume that there exists some $T_0 > 0$ and $\sigma_0>0$
such that $\rho, \frac{1}{\rho}, \partial_t\rho,V\in \cA_{T_0,\sigma_0}'$ and ${\boldphi}_0, |\boldphi_0|, \frac{1}{|{\boldphi}_0|}\in\cA_{\sigma_0}'$ with $|{\boldphi}_0|^2 = \rho(t=0)$ and $\boldphi_0$ orthonormal
and that there exists a unitary matrix $U_0\in \cA_{\sigma_0}'$ with $\boldphi_0 = \sqrt{\rho(0)}U_0 e_1$.
Further, without loss of generality, we assume $\sigma_0\leq 1$. 
\end{assumption}

We shall henceforth always work under \cref{ass.geo}. 
The first step in bounding $\cG$ is to show that the operator $S_{\boldphi_0}^\perp$ (defined in \eqref{eqn.define.S.perp}) is invertible.

\begin{notation}[Norm of matrix-operators]
We denote the operator norm on the space $B(\C^{N\times N})$ of bounded operators on $N\times N$ matrices by $\norm{\cdot}_\mathrm{op}$. 
\end{notation}

\begin{lemma}[Invertibility of $S_{\boldphi}^\perp$]
\label{lemm.Sperp.invertible}
Let $\sigma \geq 0$ and let $\boldphi\in \cA_\sigma$ be orthonormal with $|{\boldphi}|^2 >0$. 
Then $S_{\boldphi}^\perp$ as defined in \eqref{eqn.define.S.perp} is invertible. 
In particular, for $\boldphi_0$ as in \cref{ass.geo} $S_{\boldphi_0}^\perp$ is invertible. 
\end{lemma}
\begin{proof}
Let $P = \frac{\boldphi\boldphi^*}{|\boldphi|^2}$ be the orthogonal projection (in $\C^N$) onto $\boldphi$ and observe that $\int P |\boldphi|^2 \, \rd x = 1_N$ and so  $S_{\boldphi}A = \int (PA - PAP) |\boldphi|^2 \, \rd x$. 
Consider then the quadratic form (using the Hilbert--Schmidt inner product on matrices) associated to $S_{\boldphi}$
\begin{equation*}
\label{eqn.commutator.form.Sphi}
    \Tr A^* S_{\boldphi} A = \int \Tr A^*(PA - PAP) |\boldphi|^2 \, \rd x
    = \frac{1}{2} \int \Tr \left([A,P]^*[A,P]\right) |\boldphi|^2 \, \rd x. 
\end{equation*}
From this we see that $S_{\boldphi} \geq 0$ as an operator, and, moreover, 
that the kernel is given by the matrices which commute with $P(x)$ for all points $x\in \Lambda$ (recall that $\boldphi$ is non-vanishing). 
In formulas, $\ker S_{\boldphi} = \{A \in \C^{N\times N} \,:\, [A,P(x)] =0 \quad \forall x\in \Lambda\}$.

Thus, for a hermitian $A=A^*\in \ker S_{\boldphi}$ we have that $\boldphi(x)$ is an eigenvector of $A$ for all $x$. 
By continuity in $x$ of $\boldphi(x)$ (from $\boldphi\in H^2$ and Sobolev embedding) we thus have that $\boldphi(x)$ is an eigenvector of $A$ with the same associated eigenvalue for all $x\in \Lambda$. 
By the condition $\int \boldphi \boldphi^* \, \rd x = 1_N$ we see that the vectors $\{ \boldphi(x) : x \in \Lambda\}$ span the whole of $\C^N$. Thus, the associated eigenspace of $A$ must be all of $\C^N$ and so $A$ is a multiple of the identity. 
Recalling the definition of $S_{\boldphi}^\perp$ in \eqref{eqn.define.S.perp} we conclude the proof. 
\end{proof}

\begin{lemma}[Propagation of invertibility of $S_\boldphi^\perp$]
\label{lem.bdd.Sinverse}
Let ${\boldphi}_0\in\cA_{\sigma_0}'$ with $|\boldphi_0| > 0$ be such that $S_{{\boldphi}_0}^\perp$ as defined in \eqref{eqn.define.S.perp} is invertible. 
Then there exists $R_0>0$ such that all ${\boldphi}\in L^\infty$ with $\norm{{\boldphi} - {\boldphi}_0}_{L^\infty} \leq R_0$ satisfies 
\begin{equation*}
    \norm{(S_{{\boldphi}}^\perp)^{-1}}_{\mathrm{op}} \leq C. 
\end{equation*}
Since the $\norm{\cdot}_\sigma$-norms dominate $L^\infty$ for any $\sigma\geq 0$ the same holds for any ${\boldphi}\in \cA_\sigma$ with $\norm{{\boldphi} - {\boldphi}_0}_{\sigma} \leq R_0$ up to changing the value of $R_0$ (uniformly in $\sigma$).
\end{lemma}

\begin{proof}
This follows immediately by the continuity 
of ${\boldphi} \mapsto S_{{\boldphi}}^\perp$. 
We give a brief sketch. For $S_{{\boldphi}_0}^\perp$ invertible, there is some interval $[-c,c]$ (with $c>0$) with no eigenvalues (since this is an operator on a finite-dimensional space). 
By the aforementioned continuity there is some $R_0$ such that 
$\snorm{S_{\boldphi}^\perp - S_{{\boldphi}_0}^\perp}_{\mathrm{op}}\leq c/2$ for all $\norm{{\boldphi} - {\boldphi}_0}_{L^\infty}\leq R_0$. 
By the Rayleigh--Ritz variational principle $S_{\boldphi}^\perp$ has no eigenvalues in the interval $[-c/2, c/2]$ and thus 
$\norm{(S_{{\boldphi}}^\perp)^{-1}}_{\mathrm{op}} \leq 2/c$ as desired. 
\end{proof}

Finally, we have the bounds on the nonlinearity appearing in \eqref{eqn.nonlinear.main.geoKS}. Recalling \eqref{eqn.nonlinear.main.geo}, we see that the nonlinear functional $\cG$ is given by 
\begin{equation}
\label{eq:defintioncGgeometric}
\cG(t,\boldphi) = 
    \frac{i\partial_t\rho +2\rho V - \Delta\rho + 2 |\nabla{\boldphi}|^2}{2\rho}{\boldphi} 
    + i \frac{{\boldphi}^*M_\boldphi{\boldphi}}{\rho}{\boldphi} - i M_\boldphi {\boldphi},
\end{equation}
where $M_\boldphi$ is as in \eqref{eqn.def.M.phi}.

\begin{lemma}[Validity of \cref{ass.G.abstract}]
\label{lem.bdd.nonlinearity.geo}
Let ${\boldphi}_0,\rho,V$ satisfy \cref{ass.geo} and let $\cG$ be as given in \eqref{eq:defintioncGgeometric}. 
Then there exists $R_0>0$ and $C > 0$ such that,
for all $0\leq t \leq T_0$, all $\sigma \leq \sigma_0(1-t/T_0)$
and all ${\boldphi_j}\in\cA_{\sigma}'$ with $\norm{{\boldphi_j} - {\boldphi}_0}_\sigma'\leq R_0$ we have 
\begin{align}
    \norm{\cG(t,\boldphi_1)}_\sigma & \leq C \norm{(1-\Delta)\boldphi_1}_\sigma
    \label{eqn.bdd.nonlinearity.geo}
    \\
    \norm{F_{t,\boldphi_1}^{(\cG)}h}_\sigma & \leq C \norm{(1-\Delta)^{1/2}h}_{\sigma},
    \label{eqn.bdd.nonlinearity.linear.geo}
    \\
    \norm{\cQ^{(\cG)}(t,\boldphi_2,\boldphi_1)}_\sigma & \leq C (\norm{(1-\Delta)(\boldphi_2 - \boldphi_1)}_\sigma)^2. 
    \label{eqn.bdd.nonlinearity.remainder.geo}
\end{align}
Furthermore, for fixed ${\boldphi}\in\cA_{\sigma}'$ with $\norm{{\boldphi} - {\boldphi}_0}_\sigma'\leq R_0$  we find $\cG(\cdot,\boldphi)\in C^0([0,T_0/2]; \cA_\sigma)$ for all $\sigma \leq \sigma_0/2$.
In particular, $\cG$ satisfies \cref{ass.G.abstract} on $[0,T_0/2]$ with $a=2$ and regularity $\sigma_0/2$. 
\end{lemma}

\begin{proof}
We note first that by \cref{lem.bdd.Sinverse,lemm.Sperp.invertible} $S_{\boldphi}^\perp$ is invertible with bounded inverse for all ${\boldphi}$'s with $\norm{{\boldphi} - {\boldphi}_0}_\sigma' \leq R_0$ for sufficiently small $R_0>0$. Next, from \cref{lem.bdd.reciprocals,lem.N=1.algebra,lem.bdd.gradient} it is clear that \eqref{eqn.bdd.nonlinearity.geo} holds for $R_0$ sufficiently small. 

To prove the bound in \eqref{eqn.bdd.nonlinearity.linear.geo} we compute explicitly the operator $F_{t,\boldphi}^{(\cG)}$. 
We have $F_{t,\boldphi}^{(\cG)} = F_{t,{\boldphi}}^{(\cG,1)} + F_{t,{\boldphi}}^{(\cG,2)} + F_{t,{\boldphi}}^{(\cG,3)}$, with (where we suppress $t$ in the notation)
\begin{align}
    F_{t,{\boldphi}}^{(\cG,1)} h 
& 
    = \frac{i\partial_t\rho +2\rho V - \Delta\rho + 2|\nabla{\boldphi}|^2 + 2i{\boldphi}^*M_\boldphi{\boldphi}}{2\rho} h 
    - iM_\boldphi h
\nn
\\* & \quad 
    +\frac{(\nabla h^* \nabla {\boldphi} + \nabla {\boldphi}^*\nabla h) + ih^*M_\boldphi{\boldphi} + i{\boldphi}^*M_\boldphi h}{\rho} {\boldphi}, 
\nn
\\
F_{t,{\boldphi}}^{(\cG,2)} h 
    & = i \left(\frac{1}{\rho}{\boldphi}{\boldphi}^*-1 \right)
    \left(S_{{\boldphi}}^\perp\right)^{-1} 
    \Pi_0
    \Biggl[
    \int 
    \frac{1}{2\rho} 
    \Biggl(
        (\partial_t \rho - 2 \Re( \boldphi^* i \Delta\boldphi) )
        (h {\boldphi}^* + {\boldphi} h^*)
\nn \\* & \qquad 
        - 2 \Re( h^* i \Delta \boldphi + \boldphi^* i \Delta h) \boldphi\boldphi^*
    \Biggr) \, \rd x 
    \Biggr] \boldphi
,
\nn
\\
F_{t,{\boldphi}}^{(\cG,3)} h 
    & = -i \left(\frac{1}{\rho}{\boldphi}{\boldphi}^*- 1\right) 
    (S^\perp_{{\boldphi}})^{-1}
    \Pi_0
    \Biggl[
        \int \Biggl(
            \left(1 - \frac{{\boldphi}{\boldphi}^*}{|{\boldphi}|^2}\right)
            M_\boldphi
            \left(h {\boldphi}^* + {\boldphi} h^*\right)
\nn \\* & \qquad 
            +
            \left(
            - \frac{{\boldphi} h^* + h {\boldphi}^*}{|{\boldphi}|^2}
        + \frac{h^*{\boldphi} + {\boldphi}^* h}{|{\boldphi}|^4} {\boldphi}{\boldphi}^*
            \right)
             M_\boldphi
        {\boldphi}{\boldphi}^*
        \Biggr)
    \rd x 
    \Biggr] \boldphi 
    .
\nn
\end{align}
From \cref{lem.bdd.reciprocals,lem.N=1.algebra,lem.bdd.gradient} we conclude the bound in \eqref{eqn.bdd.nonlinearity.linear.geo}.
(Note that for $F_{t,\boldphi}^{(\cG,2)}$ we can integrate by parts inside the integral and thus have no loss of derivatives on $h$.)
Next, by a similar but tedious computation we find an explicit formula for $\cQ^{(\cG)}$ and from this we can conclude the bound in \eqref{eqn.bdd.nonlinearity.remainder.geo}.

Lastly, note that, for fixed $\boldphi$, the only time-dependence in $\cG$ as given in \eqref{eq:defintioncGgeometric} stems from $\rho$ and $V$. Thus, continuity in time follows from that of $\rho$ and $V$ in \cref{ass.geo} combined with the boundedness of $(S_\boldphi^\perp)^{-1}$ from \cref{lem.bdd.Sinverse} as it enters \eqref{eqn.def.M.phi}. We halve the time and regularity parameter since \cref{ass.geo} only controls norms on a triangle (in $(T,\sigma)$-space).
\end{proof}

\subsection{Final steps in the proof of \texorpdfstring{\cref{thm.geo.W.exists}}{Theorem \ref*{thm.geo.W.exists}}}

We can finally give the 

\begin{proof}[Proof of \cref{thm.geo.W.exists}]
Both the existence and uniqueness parts use \cref{thm.main.W}.

\smallskip\noindent
{\underline{Existence:}}
First, we note that, by \cref{lemma.1/f.analytic,lem.assumptions.geo,lemm.Sperp.invertible} we may assume that $1/\rho \in C^0([0,T];\cA_{\sigma'})$ and that $S^\perp_{\boldphi_0}$ is invertible up to possibly reducing $\sigma$.

Consider next, \eqref{eqn.nonlinear.main.geoKS}. It is of the form \eqref{eqn.nonlinear.main.geo} and by \cref{lem.bdd.nonlinearity.geo} the nonlinearity satisfies \cref{ass.G.abstract}. By \cref{thm.main.W} we conclude the existence of a $T'>0$, a $\sigma' > 0$, and a $\boldphi \in C^1([0,T'];\cA_{\sigma'})$ which solves \eqref{eqn.nonlinear.main.geoKS}. 
We then claim that $W=W_{\boldphi }$ and $M=\int W_{\boldphi } \boldphi \boldphi ^*$, with $W_{\boldphi }$ as given in \eqref{eqn.def.W.phi}, 
is the desired pair $(W,M)$. 
Thus, we must prove that 
\begin{enumerate}[(A)]
    \item $W,M$ are of the desired regularity,
    \item $W$ is real-valued and $M$ is hermitian, and
    \item the solution $\boldphi_{\rm inv}$ to $i\partial_t \boldphi_{\rm inv} = (-\Delta + V + i(W - M))\boldphi_{\rm inv}$ has $|\boldphi_{\rm inv}|^2=\rho$ and is orthonormal.
\end{enumerate}

\emph{Proof of} (A):
To see that $(W,M)$ has the claimed regularity, we note first by \eqref{eqn.def.M.phi} and \cref{lem.bdd.Sinverse} that $M_\boldphi\in C^0([0,T'];\C^{N\times N})$. 
Then, by \eqref{eqn.def.W.phi} and \cref{lem.bdd.gradient,lem.N=1.algebra} we have $W\in C^0([0,T'];\cA_{\sigma''})$ for any $0 < \sigma'' < \sigma'$. 
From this it immediately follows that $M\in C^0([0,T'];\C^{N\times N})$. Finally, if $\rho$ is $C^2$ in time then clearly $W$ and $M$ are $C^1$ in time. 
Fix a $\sigma''$ as above and rename it as $\sigma'$. This proves the stated regularity in \cref{thm.geo.W.exists}.

\emph{Proof of} (B):
Next, to show that $W$ is in fact real-valued and $M$ is hermitian, we analyze the solution $\boldphi $ to the nonlinear \eqref{eqn.nonlinear.main.geoKS} further. First, we have 
\begin{equation*}
    \partial_t |\boldphi |^2 = \frac{\partial_t\rho}{\rho} |\boldphi |^2 + \frac{2 \boldphi ^* M_{\boldphi } \boldphi }{\rho} (|\boldphi |^2 - \rho).
\end{equation*}
Thus, $h = \rho - |\boldphi |^2$ satisfies $\partial_t h = (\partial_t\rho + 2 \boldphi ^* M_{\boldphi } \boldphi ) h / \rho$ and $h(0) = 0$.
The unique solution to this linear equation is $h\equiv 0$ and thus $|\boldphi (t)|^2 = \rho(t)$ for all $t$. Recalling \eqref{eqn.Delta.rho.phi} and \eqref{eqn.def.W.phi}, it follows that 
\begin{equation}
    W_{\boldphi } = \frac{\partial_t \rho -2\Re(\boldphi ^* i \Delta\boldphi ) + 2 \boldphi ^*M_{\boldphi } \boldphi }{2\rho}
    \label{eqn.formula.Wphi.density.rep.solution}
\end{equation}
is real-valued and thus that $M = \int W \boldphi \boldphi ^* \, \rd x$ is hermitian.

\emph{Proof of} (C):
First, we show that $\boldphi$ is orthonormal. This will be useful later. Recalling \eqref{eqn.def.M.phi}, we have 
\begin{equation}
S_{\boldphi }^\perp M_{\boldphi } = \Pi_0 \int \frac{\partial_t \rho - 2\Re (\boldphi ^* i \Delta \boldphi )}{2\rho} \boldphi  \boldphi ^* \, \rd x = \int \frac{\partial_t \rho - 2\Re (\boldphi ^* i \Delta \boldphi )}{2\rho} \boldphi  \boldphi ^* \, \rd x,
\label{eqn.formula.Sperp.Mphi1}
\end{equation}
where we used that the integral is clearly a hermitian matrix and, since $|\boldphi |^2 = \rho$, it is also traceless. 
Next, recalling \eqref{eqn.define.S.perp} we have
\begin{align}
    S_{\boldphi }^\perp M_{\boldphi }
    & = \Pi_0 \int \left(M_\boldphi \boldphi \boldphi^* - \frac{\boldphi\boldphi^* M_\boldphi \boldphi\boldphi^*}{|\boldphi|^2}\right) \rd x
    \nn \\ & = \frac{1}{2} M_\boldphi \int  \boldphi \boldphi^* \, \rd x
    + \frac{1}{2}\int  \boldphi \boldphi^* \, \rd x \, M_\boldphi  
    - \int \frac{\boldphi\boldphi^* M_\boldphi \boldphi\boldphi^*}{|\boldphi|^2} \, \rd x 
    \label{eqn.formula.Sperp.Mphi2}
\end{align}
since the integral in the first line is traceless, but not necessarily hermitian. 
Combining \eqref{eqn.formula.Wphi.density.rep.solution}, \eqref{eqn.formula.Sperp.Mphi1}, and \eqref{eqn.formula.Sperp.Mphi2} we then have (using $|\boldphi |^2=\rho$)
\begin{align}
    M 
    & = \int \frac{\partial_t \rho -2\Re(\boldphi ^* i \Delta\boldphi )}{2\rho} \boldphi \boldphi ^*
    \,\rd x
    + \int \frac{1}{|\boldphi |^2} \boldphi  \boldphi ^* M_{\boldphi } \boldphi  \boldphi ^* \, \rd x
    \nn \\ & 
    = \frac{1}{2} M_\boldphi \int  \boldphi \boldphi^* \, \rd x
    + \frac{1}{2}\int  \boldphi \boldphi^* \, \rd x \, M_\boldphi. 
    \label{eqn.formula.2M=M1+1M}
\end{align}

Next, recall that $\boldphi$ solves \eqref{eqn.nonlinear.main.geoKS}. This equation can equivalently be written as $i\partial_t \boldphi = (-\Delta + V + iW_\boldphi - i M_\boldphi)\boldphi$. Then, computing $\partial_t \int \boldphi\boldphi^* \, \rd x $ the terms from $-\Delta + V$ drop out (by self-adjointness) and we find, using \eqref{eqn.formula.2M=M1+1M},
\begin{align*}
    \partial_t \int \boldphi\boldphi^* \, \rd x 
    & = \int \left(2 W_\boldphi \boldphi \boldphi^* - M_\boldphi \boldphi\boldphi^* - \boldphi\boldphi^* M_\boldphi\right) \, \rd x
    \\ & = 2M - M_\boldphi \int  \boldphi \boldphi^* \, \rd x
    - \int  \boldphi \boldphi^* \, \rd x M_\boldphi
    = 0. 
\end{align*}
Since $\int \boldphi_0 \boldphi_0^* = 1_N$ we conclude that $\boldphi(t)$ is orthonormal for all times and thus by \eqref{eqn.formula.2M=M1+1M} that $M=M_\boldphi$.

We conclude that $\boldphi$ solves $i\partial_t \boldphi = (-\Delta + V + i W_\boldphi - iM_\boldphi)\boldphi = (-\Delta + V + i W - iM)\boldphi$ with initial condition $\boldphi(0) = \boldphi_0$. That is, $\boldphi$ solves the linear problem. By uniqueness of solutions (\cref{prop.direct.geometric}) we have $\boldphi = \boldphi_{\rm inv}$. We showed above that $\boldphi$ is orthonormal and has $|\boldphi|^2=\rho$. Thus, the pair $(W,M)$ constructed above solves the inverse problem as desired.

\smallskip\noindent
{\underline{Uniqueness:}}
To verify the uniqueness of $(W,M)$, we assume that there is another pair $(\tilde W,\tilde M) \in C^0([0,T''];\cA_{\sigma''} \times \C^{N\times N})$ for some $0 < \sigma'' \leq \sigma'$ and $0 < T'' \leq T'$ with $\int \rho \tilde W = \int \rho W = 0$ (note that the $W$ constructed above satisfies this gauge) and such that $\tilde\boldphi$ solving $i\partial_t\tilde\boldphi = \bigl(-\Delta + V + i (\tilde W - \tilde M) \bigr)\tilde \boldphi $ has $|\tilde\boldphi|^2=\rho$ and $\tilde\boldphi$ orthonormal. 
By \eqref{eqn.derive.formula.M} we have $\tilde M = \int \tilde W \tilde\boldphi\tilde\boldphi^*$ and so $\tilde\boldphi$ is a solution to \eqref{eq.external.W.to.prove.force.balance} with $\tilde W$ instead of $W$. We thus consider this equation with the two functions $W$ and $\tilde W$.

By \cref{prop.direct.geometric},  $\tilde\boldphi\in C^0([0,T''];\cA_{\sigma''})$, and   
as in \eqref{eqn.solve.W.ini} and \eqref{eqn.solve.M.ini},
differentiating the constraint $|\tilde\boldphi|^2=\rho$, we find 
\begin{align*}
\partial_t \rho = \partial_t |\tilde\boldphi|^2
    & = 2\tilde \boldphi^* i \Delta \tilde\boldphi - i\Delta\rho + 2i|\nabla\tilde\boldphi|^2 + 2 \tilde W \rho - 2 \tilde \boldphi^* \tilde M \tilde\boldphi
    , 
    \\
    S_{\tilde \boldphi} \tilde M
    & = \int \frac{\partial_t \rho - 2 \Re(\tilde\boldphi^* i \Delta\tilde\boldphi)}{2\rho} \tilde\boldphi\tilde\boldphi^*
    .
\end{align*}
Recalling \eqref{eqn.def.M.phi} and noting $\Tr \tilde M =0$ we thus have $\tilde M = M_{\tilde\boldphi}$ and thus by \eqref{eqn.def.W.phi} $\tilde W = W_{\tilde\boldphi}$. (Here we used that $S_{\tilde \boldphi}^\perp$ is invertible by \cref{lemm.Sperp.invertible}.)
Thus, $\tilde\boldphi$ is a solution to the nonlinear equation \eqref{eqn.nonlinear.main.geoKS}. 
By the uniqueness of \cref{thm.main.W} (see also \cref{rmk:main_stronger_uniqueness} for the slightly stronger notion we need here) we thus have $\tilde \boldphi = \boldphi$ on $[0,T'']$ and thus, $\tilde W = W_{\tilde \boldphi} = W_\boldphi = W$ on $[0,T'']$. We conclude the uniqueness of $(W,M)$ as claimed. 
\end{proof}

\appendix

\section{Proof of the abstract Nash--Moser and linear Cauchy--Kovalevskaya theorems \texorpdfstring{(\cref{thm.abstract} and \cref{lem:CauchyKowalesvski})}{(Theorem~\ref*{thm.abstract} and Proposition~\ref*{lem:CauchyKowalesvski})}}
\label{app:Nash-Moser-proof}

In this appendix we give the proof of \cref{thm.abstract,lem:CauchyKowalesvski}. 
We first give the proof of \cref{thm.abstract}.

\subsection{Setup of the fixed-point argument}

To prove the existence of solution in \cref{thm.abstract} we use a fixed-point argument, which we construct as follows.

\subsubsection{Defining the sequence}
We rewrite~\eqref{eq:abstract_PDE} in Duhamel form
\begin{equation}
    u(t)= u_0+\int_0^t \cF(s,u(s))\,\rd s
\label{eq:abstract_PDE_Duhamel}
\end{equation}
and apply the classical Nash--Moser scheme in the analytic setting~\cite{Zehnder-75,Zehnder-76}.
That is, 
we linearize the right side of~\eqref{eq:abstract_PDE_Duhamel} at $u_n$ and solve the implicit Newton equation\footnote{A usual fixed point iteration would correspond to $u_{n+1}(t)=u_0+\int_0^t \cF(s,u_n(s))\,\rd s$ instead.}
\begin{equation}
\boxed{u_{n+1}(t)
=u_0+\int_0^t \left(\cF(s,u_n(s))+\cL_{s,u_n(s)}(u_{n+1}(s)-u_n(s))\right)\,\rd s.}
    \label{eq:u_n_iteration}
\end{equation}
In other words, the increment $\delta_{n+1}:=u_{n+1}-u_n$ is taken to be the solution to the linearized equation
\begin{equation}
\partial_t \delta_{n+1} - \cL_{t,u_n(t)}\delta_{n+1}=\cF(t,u_n(t))-\cF(t,u_{n-1}(t))-\cL_{t,u_{n-1}(t)}\delta_{n}.
    \label{eq:delta}
\end{equation}

For $n=0$ we find $u_1=u_0+\delta_1$ where $\delta_1$ solves
\begin{equation}\label{eq:delta_n=0}
\partial_t \delta_{1}=\cL_{t,u_0}(\delta_1)+\cF(t,u_0).    
\end{equation}
For $n\geq1$, the right side of~\eqref{eq:delta} is
\begin{align*}
\cF(t,u_n(t))-\cF(t,u_{n-1}(t))-\cL_{t,u_{n-1}(t)}\delta_{n}= \cQ(t,u_n,u_{n-1}),
\end{align*}
hence $\delta_{n+1}$ solves
\begin{equation}
\partial_t \delta_{n+1}-\cL_{t,u_n(t)}\delta_{n+1}=\cQ(t,u_n,u_{n-1}).
    \label{eq:delta_n}
\end{equation}
Equation~\eqref{eq:delta_n} is what we will use to study the fixed point argument.

\subsubsection{Time and regularity parameters}

We define the time and regularity parameters as follows. 
First, recall that $\sigma_0$ is the initial regularity and $\sigma_*<\sigma_0$ the target regularity.

Let $\sigma_1:=(\sigma_0+\sigma_*)/2$ and let $T_1< \min \{  T_0, T_{\rm lin} \sigma_1/\sigma_0 \} $ to be determined later (with $T_{\rm lin}$ from \cref{ass.lin.solve}; the second condition then ensures solvability of the relevant linear problem).
Next, for $n\geq 2$ we define 
\begin{equation*}
\sigma_n:=\sigma_1+(\sigma_*-\sigma_1)\sum_{j=2}^n\frac1{2^j}=\frac{\sigma_0+\sigma_*}{2}+\frac{\sigma_*-\sigma_0}2\sum_{j=2}^n\frac1{2^j},
\qquad 
T_n := \frac{\sigma_n}{\sigma_1}T_1.
\end{equation*}
We further introduce the function
$$\sigma_n(t) = \sigma_n \left(1-\frac{t}{T_n}\right) = \sigma_n - \frac{\sigma_1}{T_1}t
,\qquad \forall t\leq T_n.$$
We note that $\sigma_n \to \sigma_\infty = 3\sigma_*/4 + \sigma_0/4 > \sigma_*$ and $T_n \to T_\infty = \frac{\sigma_\infty}{\sigma_1}T_1$. 
We define the target existence time $T_* = \frac{\sigma_*}{\sigma_1}T_1$ and note that $T_\infty > T_*$. This additional regularity (and time) will be useful later.

Next, note that all the $\sigma_n(t)$ have the same slope $- \sigma_1 / T_1$, implying in particular
$$\sigma_n(t)-\sigma_{n+1}(t)=\frac{\sigma_1-\sigma_*}{2^{n+1}}=\frac{\sigma_0-\sigma_*}{2^{n+2}}$$
for all $t\leq T_{n+1}$.
Finally, we note that, by construction, 
$$
\norm{v}_{T_n,\sigma_n}=\sup_{0\leq t\leq T_n}\norm{v(t)}_{\sigma_n(t)},
\qquad 
\norm{v}_{T_n,\sigma_n}'=\sup_{0\leq t\leq T_n}\norm{v(t)}_{\sigma_n(t)}'. 
$$

\subsection{Propagating bounds}

The main step in proving that the sequence $u_n$ converges is the following bound, showing that the norms of the increments decay sufficiently fast. 
We claim that\footnote{In fact one can take any desired $\eps<1$ because the decay is in fact super-exponential and adapt the value of 
$T_1$ accordingly. We do not prove such super-exponential decay, but restrict ourselves to the exponential decay, as this gives a simpler proof.}  
\begin{equation}
\boxed{
\norm{\delta_{n}}'_{T_n,\sigma_{n}}\leq \eps^n
}
\label{eq:to_be_proven}
\end{equation}
for some well-chosen
$0 < \eps < 1$ and $T_1>0$.
Throughout the proof, we find (and assume) many conditions on $\eps$ and $T_1$. We finally choose $\eps$ and $T_1$ satisfying all these desiderata in Appendix~\ref{sec.choice.eps.T1}.
We give an inductive proof of \eqref{eq:to_be_proven} below. 
We first explore some consequences of \eqref{eq:to_be_proven}.

\subsubsection{Consequences of \texorpdfstring{\eqref{eq:to_be_proven}}{(\ref*{eq:to_be_proven})}}

From \eqref{eq:to_be_proven} it follows that 
$$\norm{u_n-u_0}'_{T_n,\sigma_n}\leq \sum_{j=1}^n\norm{\delta_j}'_{T_n,\sigma_n}\leq \sum_{j=1}^n\norm{\delta_j}'_{T_j,\sigma_j}\leq \frac{\eps}{1-\eps}.$$
Thus, if we choose 
$\eps$ such that 
\begin{equation}
    \boxed{\frac{\eps}{1-\eps}\leq \frac{R_0}{2}}
    \label{eq:condition_R_0}
\end{equation}
then we satisfy the bound $\norm{u_n - u_0}_{T_n,\sigma_n}' \leq R_0/2$. The reason for the factor $1/2$ is that for the proof of Lipschitz continuity we need to use this construction at slightly shifted initial data.

Next, we find conditions on
$\eps$ such that the $u_n$'s satisfy the velocity bound $\norm{\partial_t u_n}_{T_n,\sigma_n}\leq K_0$. 
If $K_0=+\infty$ this is obviously satisfied. Note that by assumption we have $K_0=+\infty$ if $K_\cF=+\infty$. For finite $K_0$ we have the following computation.

Recalling \eqref{eq:delta_n=0} and using that $\partial_t u_0 = 0$ as well as the convention $\delta_0 = 0$, we have 
\begin{align*}
    \norm{\partial_t u_n}_{T_n,\sigma_n}
& 
    \leq  \sum_{j=1}^n \norm{\partial_t \delta_j}_{T_j,\sigma_j}
\\ & 
    \leq 
    \norm{\cF(t,u_0)}_{T_1,\sigma_1}
    +
        \sum_{j=1}^n \norm{\cL_{t,u_{j-1}(t)}\delta_{j}}_{T_j,\sigma_j} 
        + \sum_{j=2}^n\norm{\cQ(t,u_{j-1},u_{j-2})}_{T_j,\sigma_j}
        .
\end{align*}
To bound this, we have, recalling \cref{def.KF.B'.to.B.norm}, 
\begin{equation*}
    \norm{\cF(t,u_0)}_{T_1,\sigma_1} 
    = \sup_{0\leq t \leq T_1} \norm{\cF(t,u_0)}_{\sigma_1(t)}
    \leq 
    K_\cF \norm{u_0}_{\sigma_0}'
\end{equation*}
and
\begin{equation*}
    \norm{\cL_{t,u_{j-1}(t)}\delta_j}_{T_j,\sigma_j}
    = \sup_{0\leq t \leq T_j} \norm{\cL_{t,u_{j-1}(t)}\delta_{j}(t)}_{\sigma_j(t)} 
    \leq \sup_{0\leq t \leq T_j}
    K_\cF \norm{\delta_j(t)}_{\sigma_j(t)}'
    = K_\cF \norm{\delta_j}_{T_j,\sigma_j}'. 
\end{equation*}
A similar computation holds for $\cQ$, yielding 
\begin{equation*}
    \norm{\cQ(t,u_{j-1},u_{j-2})}_{T_j,\sigma_j} 
    \leq K_\cF (\norm{\delta_{j-1}}_{T_j,\sigma_j}')^2
    \leq K_\cF (\norm{\delta_{j-1}}_{T_{j-1},\sigma_{j-1}}')^2. 
\end{equation*}
We thus conclude that (using \eqref{eq:to_be_proven} and $\eps < 1$)
\begin{align*}
    \norm{\partial_t u_n}_{T_n,\sigma_n}
&
    \leq K_\cF \norm{u_0}_{\sigma_0}'
    + K_\cF \sum_{j=1}^n \eps^j 
    + K_\cF \sum_{j=2}^n \eps^{2j-2}
\\ & 
    \leq K_\cF \left(\norm{u_0}_{\sigma_0}'
    + \frac{\eps}{1-\eps} + \frac{\eps^2}{1-\eps^2}
    \right)
    \leq K_\cF \left(\norm{u_0}_{\sigma_0}'
    + \frac{2\eps}{1-\eps}
    \right)
    .
\end{align*}
We conclude that, if we choose $\eps$ such that\footnote{From this it is clear that we must choose $K_0 > K_\cF \norm{u_0}_{\sigma_0}'$. In particular, if $K_\mathcal{F}=+\infty$ we must choose $K_0=+\infty$.} 
\begin{equation}\label{eqn.condition.M}
    \boxed{
    \frac{\eps}{1-\eps}
    \leq \frac{K_0}{2 K_\cF } -  \frac{\norm{u_0}_{\sigma_0}'}{2}
    }
\end{equation}
then we satisfy that $\norm{\partial_t u_n}_{T_n,\sigma_n}\leq K_0$.
In fact, we impose a slightly stronger condition that allows small variations of the initial datum here.

\subsubsection{Proof of \texorpdfstring{\eqref{eq:to_be_proven}}{(\ref*{eq:to_be_proven})}}
We now prove \eqref{eq:to_be_proven} by induction.

\medskip
\noindent
\underline{Base case, $\delta_1$:}

First, we have that $\delta_1$ solves \eqref{eq:delta_n=0}. 
Define the intermediate regularities and times
\begin{equation*}
    \sigma_r = r \sigma_1 + (1-r)\sigma_0, 
    \qquad 
    T_r = \frac{\sigma_r}{\sigma_1} T_1, 
    \qquad 
    r \in \left\{\frac{1}{3}, \frac{2}{3}\right\}
    .
\end{equation*}
From~\eqref{eq:F_bounded} we know that 
$$\norm{\cF(t,u_0)}_{\sigma_{1/3}}
\leq \frac{\kappa_2}{(\sigma_0-\sigma_{1/3})^{a_2}}\norm{u_0}_{\sigma_0}
$$
for all $t\leq T_0$. 
The trajectory $\delta_1$ is thus well-defined by the assumption of the solvability of the linear problem. In particular, $\delta_1 \in C^0\left([0,T_{2/3}]; {\textstyle\cB_0}\right)$ and we have by~\eqref{eq:ass_linearized} and $T_{1/3}\leq 2 T_1$ (which follows from $\sigma_* \geq \sigma_0/2$)
\begin{equation*}
    \norm{\delta_1}_{T_{2/3},\sigma_{2/3}}
    \leq \frac{\kappa_2 \kappa_3  T_{1/3}}{(\sigma_{1/3}-\sigma_{2/3})^{a_3}(\sigma_0-\sigma_{1/3})^{a_2}}\norm{u_0}_{\sigma_0}
    \leq \frac{2\cdot 6^{a_2+a_3}\kappa_2 \kappa_3 T_1}{(\sigma_0-
    \sigma_*)^{a_2 + a_3}}\norm{u_0}_{\sigma_0}.
\end{equation*}
Finally, from~\eqref{eq:new_norm} we get for the stronger norm
\begin{equation*}
        \norm{\delta_1}'_{T_{1},\sigma_{1}}
        \leq \frac{\kappa_1}{(\sigma_{\frac23}-\sigma_1)^{a_1}}\norm{\delta_1}_{T_{\frac23},\sigma_{\frac23}}
        \leq \frac{2\cdot 6^{a_1+a_2+a_3}\kappa_1\kappa_2\kappa_3 T_1}{(\sigma_0-\sigma_*)^{a_1+a_2+a_3}}\norm{u_0}_{\sigma_0}.
\end{equation*}
Thus,  we see that \eqref{eq:to_be_proven} is valid for $n=1$ if 
\begin{equation}
\boxed{\frac{2\cdot 6^{a_1+a_2+a_3}\kappa_1\kappa_2\kappa_3  T_1}{(\sigma_0-\sigma_*)^{a_1+a_2+a_3}}\norm{u_0}_{\sigma_0}\leq \eps.}
\label{eq:condition_delta_1}
\end{equation}
As before, we impose a stronger condition that can allow all intial data in a small neighbourhood around $u_0$.

\medskip
\noindent
\underline{Induction step, $\delta_{n+1}$, $n\geq1$:}

Finally, to prove~\eqref{eq:to_be_proven} by induction we use the assumption~\eqref{eq:ass_linearized} on the linearized equation and the bound~\eqref{eq:cQ_estim} to obtain, with $\sigma_{n+1/3}=(2\sigma_n+\sigma_{n+1})/3$ and $\sigma_{n+2/3}=(\sigma_n+2\sigma_{n+1})/3$ and $T_{n+\frac13}$ and $T_{n+\frac23}$ chosen analogously, using also $T_{n+1/3} \leq T_1$,
\begin{align*}
\norm{\delta_{n+1}}_{T_{n+\frac23},\sigma_{n+\frac23}}
&\leq \frac{\kappa_3T_1}{(\sigma_{n+\frac13}-\sigma_{n+\frac23})^{a_3}}\norm{\cQ(\cdot,u_n,u_{n-1})}_{T_{n+\frac13},\sigma_{n+\frac13}}\\
&= \frac{\kappa_3T_1}{(\sigma_{n+\frac13}-\sigma_{n+\frac23})^{a_3}}\sup_{0\leq t\leq T_{n+\frac13}}\norm{\cQ(t,u_n(t),u_{n-1}(t))}_{\sigma_{n+\frac13}(t)} \\
&\leq \frac{\kappa_2\kappa_3T_1}{(\sigma_{n+\frac13}-\sigma_{n+\frac23})^{a_3} (\sigma_n- \sigma_{n+\frac13})^{2a_2}} 
\norm{\delta_n}^2_{T_n,\sigma_n}.
\end{align*}
Hence by~\eqref{eq:new_norm}
\begin{align*}
\norm{\delta_{n+1}}_{T_{n+1},\sigma_{n+1}}'
\leq \frac{\kappa_1}{(\sigma_{n+\frac23}-\sigma_{n+1})^{a_1}}\norm{\delta_{n+1}}_{T_{n+\frac23},\sigma_{n+\frac23}}
\leq \frac{3^{a_1+2a_2+a_3}\kappa_1\kappa_2\kappa_3T_1}{(\sigma_{n}-\sigma_{n+1})^{a_1+2a_2+a_3}} 
\norm{\delta_n}^2_{T_n,\sigma_n}.
\end{align*}
Inserting the definition of $\sigma_n$ and using $\norm{\delta_n}_{T_n,\sigma_n} \leq \norm{\delta_n}_{T_n,\sigma_n}' \leq \eps^n$ by the induction hypothesis, we get 
\begin{equation*}
    \norm{\delta_{n+1}}_{T_{n+1},\sigma_{n+1}}'
    \leq \frac{12^{a_1+2a_2+a_3}\kappa_1\kappa_2\kappa_3T_1}{(\sigma_0-\sigma_*)^{a_1+2a_2+a_3}}2^{(a_1+2a_2+a_3)n} \eps^{2n}
    .
\end{equation*} 
Thus, if 
\begin{equation}
\boxed{
    \frac{12^{a_1+2a_2+a_3}\kappa_1\kappa_2\kappa_3T_1}{(\sigma_0- \sigma_*)^{a_1+2a_2+a_3}}( 2^{a_1+2a_2+a_3}\eps)^{n}\leq \eps
}
    \label{eq:condition_delta_n}
\end{equation}
for all $n\geq1$, 
then the induction step is valid and we conclude the validity of \eqref{eq:to_be_proven}. Note also that $\delta_{n+1} \in C^0\left([0,T_{n+\frac23}]; {\textstyle\cB_0}\right)$ by assumption.

\subsection{Limit of the \texorpdfstring{$u_n$}{un}'s}

From \eqref{eq:to_be_proven}, it follows that the sequence $u_n$ converges to $u=u_0 + \sum_{j=1}^\infty\delta_j$ in $\cB'_{T_\ii,\sigma_\ii}$ hence in $\cB_{T_\ii,\sigma_\ii}$, where we recall $\sigma_\ii=\frac{3{ \sigma_*}+\sigma_0}{4}$ and $T_\ii= \sigma_\ii T_1/\sigma_1$. 
Indeed, by \eqref{eq:to_be_proven}, we have the bound 
\begin{equation}
\norm{u-u_n}'_{T_\ii,\sigma_\ii}\leq \sum_{j=n+1}^\infty\norm{\delta_j}'_{T_\ii,\sigma_\ii}\leq \sum_{j=n+1}^\ii\norm{\delta_j}'_{T_j,\sigma_j}\leq \frac{\eps^{n+1}}{1-\eps}.
    \label{eq:estim_CV_limit_u}
\end{equation}
The limiting function satisfies in particular $u\in C^0\left([0,T_\ii], {\textstyle\cB_0}\right)$ as a limit of continuous functions as $\sup_t\norm{u(t)-u_n(t)}_{\cB_0} \to 0$.
We next show that the limiting function $u$ solves \eqref{eq:abstract_PDE_Duhamel}. That is, we bound the difference in the $\norm{\cdot}_{T_\#,\sigma_\#}$-norm, where we define $\sigma_\# = (\sigma_* + \sigma_\infty)/2$ and $T_\# = \sigma_\# T_1/\sigma_1$,
\begin{multline}
    \norm{u(t) - u_0 - \int_0^t \cF(s,u(s))\,\rd s}_{ T_\#, \sigma_\#}
    \\*
    \leq \norm{u - u_n}_{ T_\#, \sigma_\#}
    + \norm{u_n(t) - u_0 - \int_0^t\cF(s,u_n(s))\,\rd s}_{ T_\#, \sigma_\#}
    \\*
    +\norm{\int_0^t(\cF(s,u_n(s)) - \cF(s,u(s)))\,\rd s}_{ T_\#, \sigma_\#}
    .
    \label{eqn.bdd.u.solution.duhamel}
\end{multline}
To show that the right-hand-side here vanishes it is crucial that $\sigma_\infty > \sigma_\#$ and $T_\infty > T_\#$ (recall the construction of the $\sigma_n$'s and $T_n$'s).

The first term on the right-hand-side of \eqref{eqn.bdd.u.solution.duhamel} vanishes in the limit $n\to\infty$ by the above analysis.

Next, using \eqref{eq:cQ_estim}, we bound the second term on the right-hand-side of \eqref{eqn.bdd.u.solution.duhamel} as
\begin{multline*}
\norm{u_n(t)-u_0-\int_0^t  \cF(s,u_n(s))\,\rd s}_{  T_\#,\sigma_\#}
=\norm{\int_0^t  \cQ(s,u_n(s),u_{n-1}(s))\,\rd s}_{  T_\#,\sigma_\#}
\\*
\leq  T_\# \norm{\cQ(\cdot,u_n,u_{n-1})}_{  T_\#,\sigma_\#}
\leq \frac{\kappa_2   T_\#}{(\sigma_{n}-{ \sigma_\#})^{2a_2}}\norm{\delta_n}_{T_n,\sigma_{n}}^2
\leq \frac{2^{6a_2}\kappa_2    T_\#}{(\sigma_0 - \sigma_*)^{2a_2}} \eps^{2n}\underset{n\to\ii}{\longrightarrow}0.
\end{multline*}
Finally, using~\eqref{eq:cL_estim} and~\eqref{eq:cQ_estim},
\begin{align*}
&\norm{\int_0^t \cF(s,u(s)) - \cF(s,u_n(s))\,\rd s}_{ T_\#,\sigma_\#}
\leq  \int_0^{ T_\#} \norm{ \cF(s,u(s)) - \cF(s,u_n(s))}_{{ \sigma_\#}(s)} \,\rd s\\
&\qquad \leq  \int_0^{ T_\#}\norm{\cL_{s,u_n(s)}(u(s)-u_n(s))+\cQ(s,u(s),u_n(s))}_{{ \sigma_\#}(s)} \,\rd s\\
&\qquad\leq
\int_0^{ T_\#}
 \left( \frac{\kappa_2 \norm{u(s)-u_n(s)}_{\sigma_\ii(s)}}{(\sigma_\ii-{ \sigma_\#})^{a_2}} 
 + \frac{\kappa_2 \norm{u(s)-u_n(s)}_{\sigma_\ii(s)}^2}{(\sigma_\ii-{ \sigma_\#})^{2a_2}}
 \right)\,\rd s\\
 &\qquad \leq\frac{C \kappa_2   T_\#}{(\sigma_\ii-{ \sigma_\#})^{2a_2}}
 \left(\norm{u-u_n}_{T_\ii,\sigma_\ii}+\norm{u-u_n}_{T_\ii,\sigma_\ii}^2 \right).
\end{align*}
This vanishes as $n\to \infty$ by~\eqref{eq:estim_CV_limit_u}.
We conclude that $u$ solves \eqref{eq:abstract_PDE_Duhamel} as desired.

\subsection{Lipschitz continuity of the constucted solutions in \texorpdfstring{$u_0$}{u0}}
Next, to show the Lipschitz continuity in the initial state, let $\tilde u_0$ be another initial condition and let $\tilde u$ be the solution with this initial condition coming from the above iterative construction (note that we only show uniqueness later).
We show that $\norm{\tilde u - u}_{T_*, \sigma_*} \leq C \norm{\tilde u_0 - u_0}_{\sigma_0}$ if $\norm{\tilde u_0 - u_0}'_{\sigma_0}\leq r_0$ for some sufficiently small $r_0$.
In particular, we require that $r_0 \leq R_0/2$ in order for the constructive proof starting at $\tilde u_0$ to remain in the ball of radius $R_0$ around $u_0$ where all the quantities are defined. Furthermore, we assume that $r_0 \leq 1$ so that the variation in \eqref{eqn.condition.M} can be absorbed in the $1$ coming from $K_0$.

We define a sequence of regularity and time parameters as follows. 
\begin{equation*}
\tilde \sigma_n:=\sigma_\infty+(\sigma_*-\sigma_\infty)\sum_{j=1}^n\frac1{2^j}
=\frac{\sigma_\infty +\sigma_*}{2}+ (\sigma_*-\sigma_\infty)\sum_{j=2}^n\frac1{2^j},
\qquad 
\tilde T_n := \frac{\tilde \sigma_n}{\sigma_1} T_1.
\end{equation*}
Then $\tilde \sigma_1 = \sigma_\# = (\sigma_\infty + \sigma_*)/2 = (7\sigma_*+\sigma_0)/8$ and $\tilde T_1 = T_\# = \sigma_\# T_1 / \sigma_1$. Moreover, $\tilde \sigma_n \to \sigma_*$ and $\tilde T_n \to T_* = \sigma_* T_1 / \sigma_1$. 
Now, we consider the difference $\tilde u - u$. It solves 
\begin{equation*}
    \partial_t (\tilde u(t) - u(t))
    = \cL_{t,u(t)} (\tilde u(t) - u(t)) + \cQ(t,\tilde u(t) , u(t)), \qquad (\tilde u - u)(0) = \tilde u_0 - u_0.
\end{equation*}
Define $h$ to solve the linear part
\begin{equation*}
    \partial_t h(t) = \cL_{t,u(t)} h(t) + \cL_{t,u(t)}(\tilde u_0 - u_0), 
    \qquad h(0) = 0.
\end{equation*} 
Then, $w = \tilde u - u - (h + \tilde u_0 - u_0)$ solves
\begin{equation*}
    \partial_t w(t) 
    = \cL_{t,u(t)} w(t) + \cQ(t,\tilde u(t) , u(t)), \qquad w(0) = 0. 
\end{equation*}
Thus, by \cref{ass.lin.solve,ass.bdd.nonlinearity} we have 
\begin{align*}
    \norm{w}_{\tilde T_{n+1},\tilde \sigma_{n+1}} 
    & \leq \frac{\kappa_3 T_1}{(\sigma_{n+1/2} - \sigma_{n+1})^{a_3}} \norm{\cQ(t,\tilde u(t) , u(t))}_{\tilde T_{n+1/2}, \tilde \sigma_{n+1/2}}
    \\ 
    & 
    \leq \frac{2^{(n+3)(2a_2+a_3)}\kappa_2 \kappa_3 T_1}{(\sigma_\ii -\sigma_*)^{2a_2+a_3}} 
    \norm{\tilde u - u}_{\tilde T_{n},\tilde\sigma_n}^2. 
\end{align*}
Similarly, for $h$ we have
\begin{align*}
    \norm{h}_{\tilde T_{n+1},\tilde \sigma_{n+1}} 
    & \leq \frac{2^{a_3}\kappa_3 \tilde T_1 }{(\sigma_1 - \sigma_{n+1})^{a_3}} \norm{\cL_{t,u(t)}(\tilde u_0 - u_0)}_{(\tilde T_{n+1}+ \tilde T_1)/2, (\tilde \sigma_{n+1}+\tilde \sigma_1)/2}
    \\ 
    & 
    \leq \frac{2^{(a_3+a_2)}\kappa_2 \kappa_3 \tilde T_1 }{(\tilde\sigma_1 - \tilde \sigma_{n+1})^{a_3+a_2} } \norm{\tilde u_0 - u_0}_{\tilde \sigma_1}
    \leq \frac{8^{(a_3+a_2)} \kappa_2 \kappa_3 \tilde T_1 }{(\sigma_\ii -\sigma_*)^{a_3+a_2} } \norm{\tilde u_0 - u_0}_{\sigma_0}
\end{align*}
Thus, we conclude that 
\begin{multline*}
    \norm{\tilde u - u}_{\tilde T_{n+1},\tilde \sigma_{n+1}}
    \leq \norm{w}_{\tilde T_{n+1},\tilde \sigma_{n+1}} + \norm{h}_{\tilde T_{n+1},\tilde \sigma_{n+1}} + \norm{\tilde u_0 - u_0}_{\sigma_{0}} 
    \\ 
    \leq 
    \left(1 +  \frac{8^{(a_3+a_2)}\kappa_2 \kappa_3 \tilde T_1 }{(\sigma_\ii -\sigma_*)^{a_3+a_2} }\right) \norm{\tilde u_0 - u_0}_{\sigma_0}
    + \frac{2^{(n+3)(2a_2+a_3)}\kappa_2 \kappa_3 \tilde T_1}{(\sigma_\ii -\sigma_*)^{2a_2+a_3}} 
    \norm{\tilde u - u}_{\tilde T_{n},\tilde \sigma_n}^2. 
\end{multline*}

To bound this, we apply the following lemma, whose proof is given below.
\begin{lemma}[Sequence]\label{lem.abstract.sequence}
Let $\{x_n\}_{n=1}^\infty \subset \R$ be a non-increasing sequence with $x_n\geq 0$ and $x_{n+1}\leq A + B C^n x_n^2$ for all $n$ and $x_1 \leq 1/(2C)$ for some $A\geq 0, B>0$, and $C\geq 1$ with $2BC \leq 1$. 
Then, $\lim_{n\to \infty} x_n \leq 2A$. 
\end{lemma}

We now use this lemma with
$
x_n=\norm{\tilde u - u}_{\tilde T_{n},\tilde \sigma_n}
$
(which clearly is a non-increasing sequence) to conclude that
$\norm{\tilde u - u}_{T_*,\sigma_*} \leq \lim_{n\to \infty} x_n \leq C' \norm{\tilde u_0 - u_0}_{\sigma_0}$ for some $C'>0$ as desired. 
The parameters are
\begin{align*}
    A&=\left(1 +  \frac{8^{(a_3+a_2)}\kappa_2 \kappa_3 \tilde T_1 }{(\sigma_\ii -\sigma_*)^{a_3+a_2} }\right) \norm{\tilde u_0 - u_0}_{\sigma_0}
    \leq \left(1 +  \frac{2^{5(a_3+a_2)}\kappa_2 \kappa_3 T_1 }{(\sigma_0 -\sigma_*)^{a_3+a_2} }\right) \norm{\tilde u_0 - u_0}_{\sigma_0},\\
    B&= \frac{2^{3(2a_2+a_3)}\kappa_2 \kappa_3 \tilde T_1}{(\sigma_\ii -\sigma_*)^{2a_2+a_3}}
    \leq \frac{2^{5(2a_2+a_3)}\kappa_2 \kappa_3 T_1}{(\sigma_0 -\sigma_*)^{2a_2+a_3}},\\
    C&=2^{2a_2+a_3}
\end{align*}
where we used $\tilde T_1\leq T_1$ and $\sigma_\ii = \frac{3}{4}\sigma_* + \frac{1}{4} \sigma_0$.
Using \eqref{eq:estim_CV_limit_u} (for both solutions $u$ and $\tilde u$) and $\eps\leq 1/2$ we see that the condition $x_1 \leq 1/(2C)$ is satisfied if
\begin{equation}\label{eq.bdd.initial.difference}
\norm{\tilde u - u}_{\sigma_0} \leq \norm{\tilde u_0 - u_0}_{\sigma_0} + 4\eps \leq 2^{-2a_2-a_3-1}
,
\end{equation}
which is satisfied for $\norm{\tilde u - u}_{\sigma_0}\leq r_0$ if $r_0 \leq 2^{-2a_2-a_3-2}$ if we assume
\begin{equation}\label{eq:condition_epsilon_Lipschitz}
\boxed{
  \eps \leq 2^{-2a_2-a_3-4}.
  }
\end{equation}
Next, the condition $2BC\leq 1$ is satisfied if we assume
\begin{equation}\label{eq:condition_T1_Lipschitz}
\boxed{
  T_1 \leq \frac{(\sigma_0 -\sigma_*)^{2a_2+a_3}}{2^{6(2a_2+a_3)+1}\kappa_2 \kappa_3}
  .
  }
\end{equation}
We thus conclude that (using \cref{eq:condition_T1_Lipschitz})
\begin{equation}\label{eqn.Lipschitz.in.state}
    \norm{\tilde u - u}_{T_*,\sigma_*}
    \leq 2A 
    \leq 2\left(1 + \frac{(\sigma_0-\sigma_*)^{a_2}}{2^{2a_2+a_3}}\right) \norm{\tilde u_0 - u_0}_{\sigma_0}
\end{equation}
as desired.

It remains to give the 

\begin{proof}[Proof of \cref{lem.abstract.sequence}]
If $x_n\leq 2A$ for some $n$ we are done, so assume that $x_n > 2A$ for all $n$. 
Then, $2x_{n+1} \geq x_{n+1} + 2A$ so $A \leq x_{n+1}/2$ and thus $x_{n+1} \leq 2 BC^n x_n^2$. 
Using that $2BC\leq 1$ and $C\geq 1$, so $2BC^n (1/(2C)^n)^2 \leq 1/(2C)^{n+1}$ we conclude by induction that $x_n \leq 1/(2C)^n$. Since $2C>1$ then $x_n \to 0 \leq 2A$ as claimed. 
\end{proof}

\subsection{Uniqueness:}
Next, we show the uniqueness of solutions. 
Let $u$ be the solution constructed above and assume that there is a second solution $\tilde u$ as in the theorem. We use the Lipschitz continuity argument above, noting that the only part of the argument where we used the particular construction is in the a priori bound on $\norm{\tilde u - u}_{\tilde T_1,\tilde\sigma_1}$. Thus, if we can prove a similar a priori bound for the two solutions $\tilde u$ and $u$, we can apply the same argument and conclude that $\tilde u = u$ (since the right-hand-side of \eqref{eqn.Lipschitz.in.state} is zero in this case).

The difference $w=\tilde u-u \in \cB_{T_*,\sigma_*} $ satisfies $w(0)=0$. Assume by contradiction that uniqueness only holds up to some time $0 \leq T_u < T_*$. Then $\tilde w := w(\cdot+T_u)\in \cB_{T_*-T_u, \sigma_*(1-T_u/T_*)}$ satisfies $\tilde w(0)=0$ and $\tilde w \ne 0$ on any interval $[0,T']$ with $T'>0$.

Denote $\tilde T_\# = \frac{T_* - T_u}{2}$ and $\tilde \sigma_\# = \frac{\sigma_*(1- T_u/T_*)}{2}$. Then, we have 
$\tilde w \in C^0([0,\tilde T_\#];\cB_0) \cap L^\infty([0,\tilde T_\#];\cB_{\tilde\sigma_\#})$. Thus, by the interpolation property (\cref{ass.norms}) we have $\tilde w \in C^0([0,\tilde T_\#]; \cB_{\sigma_\#'})$ with $\sigma_\#' = \tilde\sigma_\#/2$.
We now use the Lipschitz argument above with $\sigma_\#'$ replacing $\sigma_\#$, any $\sigma_*' < \sigma_*$ replacing $\sigma_*$, $T_\#'$ (to be determined) replacing $T_\#$, and any $T_*' < T_\#'$ replacing $T_*$. 
By the continuity of $\tilde w$ in $\cB_{\sigma_\#'}$ we can ensure that, for $T_\#'$ sufficiently small, 
$\norm{\tilde w}_{T_\#',\sigma_\#'} \leq \sup_{0\leq t \leq T_\#'} \norm{\tilde w(t) - \tilde w(0)}_{\sigma_\#'}$ is sufficiently small. 

We thus conclude, exactly as above, that for any $T_*'< T_\#'$ and $\sigma_*'<\sigma_\#'$ we have 
$\norm{\tilde w}_{T_*',\sigma_*'} = 0$ (since the initial condition is $\tilde w(0)=0$) if $T_\#'$ is sufficiently small. (Note that both constraints needed to apply \cref{lem.abstract.sequence} are ensured for $T_\#'$ sufficiently small.)
This contradicts that $\tilde w$ is non-vanishing on any interval $[0,T']$. 
We conclude that $\tilde u = u$ on $[0,T_*]$ and thus the claimed uniqueness.

\subsection{Choice of \texorpdfstring{$\eps,T_1$}{eps,T1}}
\label{sec.choice.eps.T1}
We finally choose $\eps$ and $T_1$ such that the required inequalities 
\eqref{eq:condition_R_0}, \eqref{eqn.condition.M}, \eqref{eq:condition_delta_1}, \eqref{eq:condition_delta_n},\eqref{eq:condition_epsilon_Lipschitz}, and \eqref{eq:condition_T1_Lipschitz} are satisfied.

First, we fix the Lipschitz neighbourhood to be
$r_0 = \min \left\{R_0/2, 1/2^{2a_2+a_3+2}\right\}.$
Then, clearly the choices
\begin{align*}
    \eps & \dps= \min\left\{\frac{1}{2}
    ,\, 
    \frac{R_0}{4}
    ,\, 
    \frac{1}{4} \left(\frac{K_0}{K_\cF} -(\norm{u_0}_{\sigma_0}' + r_0)
    \right)
    ,\, 
    \frac{1}{2^{a_1+2a_2+a_3}},
    \,
    \frac{1}{2^{2a_2+a_3+4}}\right\}
    ,
    \nn
    \\*
    T_1 & \dps 
    = \min\Biggl\{  
    \frac{(\sigma_0+\sigma_*) T_{\rm lin}}{4\sigma_0}
    ,\, 
     \frac{\eps (\sigma_0 -   \sigma_*)^{a_1 + 2a_2 + a_3}}{4\cdot 12^{a_1 + 2a_2 + a_3}\kappa_1\kappa_2\kappa_3 (2 + \norm{u_0}_{\sigma_0} )(1+\sigma_0^{a_2})},
     \,
     \frac{(\sigma_0 -\sigma_*)^{2a_2+a_3}}{2^{6(2a_2+a_3)+1}\kappa_2 \kappa_3}
    \Biggr\}
\end{align*}
satisfy the desiderata in the case $K_\cF < \ii$; in the other case the third entry in the $\min$ for $\eps$ disappears as the corresponding condition is void.

With these choices, all the required bounds above are valid. 
Note that the dependence on $\norm{u_0}_{\sigma_0}' + r_0$ ensures that the construction of the solution works uniformly in a ball of size $r_0$ around $u_0$ as the required bounds there only need the norm of the corresponding initial state.
Moreover, recalling that $T_* = \sigma_* T_1/\sigma_1$ and $\sigma_* \geq \sigma_0/2$ we see that $T_* \geq C (\sigma_0 - \sigma_*)^{a_1 + 2a_2 + a_3}$ as claimed.

This concludes the proof of Theorem~\ref{thm.abstract}. 
\qed

\subsection{Proof of \texorpdfstring{\cref{lem:CauchyKowalesvski}}{Proposition~\ref*{lem:CauchyKowalesvski}}}
\label{sec.abstract.proof.CK}

Lastly, we come to the linearized problem. 
In Duhamel form, the equation reads
$$h(t)=\int_0^{t} e^{(t-s)L}\left(   F(s) h (s)+  g(s)\right)\rd s.$$

By the assumption in \eqref{eq:group_L_bounded} on $L$, we can let $k=e^{-tL}h$ and prove the claimed bound on $k$. The latter solves
$\partial_t k= e^{-tL}F(t)e^{tL}k+ e^{-tL} g =: \tilde F(t) k+ \tilde g(t)$
or, in Duhamel form,
$$k(t)=\int_0^{t}\left(  \tilde F k+ \tilde g\right)\rd s=:\cK(k)+\int_0^{t} \tilde g(s)\,\rd s$$
where $\cK$ is seen as a linear operator. Note that
\begin{equation}\label{eq:bound_tilde_F}
    \norm{\tilde F(t)}_{\cB_{\sigma'} \to \cB_{\sigma''}} \leq \frac{C_F C_L^2}{\sigma'-\sigma''} 
    \quad \textnormal{for all } 0 < \sigma'' < \sigma' \leq \sigma, \, \sigma '' \leq \sigma (t)
    \textnormal{ and all } 0\leq t \leq T.
\end{equation}
We use the approach of~\cite{BaoGou-77,BaoGou-77b} and prove that $1-\cK$ is an invertible operator.
To this end, we work in a new Banach space $\tilde\cB_{T',\sigma}$ endowed with the norm
\begin{equation*}
\nnorm{k}_{T',\sigma}:=\sup_{\substack{0\leq\sigma'<\sigma\\ 0\leq t\leq T'\frac{\sigma-\sigma'}{\sigma}}}\left\{\norm{\partial_t k}_{\sigma'}\frac{\sigma-\sigma'}{\sigma}\sqrt{1-\frac{t\sigma}{T'(\sigma-\sigma')}}\right\}.
\end{equation*}
All functions in $\tilde\cB_{T',\sigma}$ are assumed to vanish at $t=0$ (Dirichlet). 
Concretely, 
$\tilde\cB_{T',\sigma} = \{ k \in C^1([0,T'];\cB_0) \ :\  k(0) = 0, \  \nnorm{k}_{T',\sigma} < \infty\}$.
This norm is stronger than that of $\cB_{T',\sigma}$ by~\cite[Lem.~1]{BaoGou-77}. Indeed, using $k(t)=\int_0^t \partial_t k(s)\,\rd s$ since we have assumed $k(0)=0$, we obtain with $\sigma_{T'}(t)=\sigma(1-t/T')$  (here the interpolation property of the norms in \cref{ass.norms} allows us to pull the norms inside the integral).
\begin{align*}
\norm{k(t)}_{\sigma_{T'}(t)}
&\leq \nnorm{k}_{T',\sigma} \frac{\sigma}{\sigma-\sigma_{T'}(t)}\int_0^t\frac1{\sqrt{1-\frac{s\sigma}{T'(\sigma-\sigma_{T'}(t))}}}\rd s
\\ & 
= \nnorm{k}_{T',\sigma} \frac{T'}{t}\int_0^t\frac1{\sqrt{1-\frac{s}{t}}}\rd s
=2T'\nnorm{k}_{T',\sigma},
\end{align*}
since $\frac{\sigma-\sigma_{T'}(t)}{\sigma}=\frac{t}{T'}$.
Hence we have 
\begin{equation}
\norm{k}_{T',\sigma}\leq 2T'\nnorm{k}_{T',\sigma}.
\label{eq:BG_norm1}
\end{equation}
On the other hand, we have from the definition (note that the constraint in the supremum is the same as for the $\norm{\cdot}_{T',\sigma}$-norm)
\begin{equation}
\nnorm{k}_{T',\sigma}\leq \norm{\partial_tk}_{T',\sigma}.
\label{eq:BG_norm2}
\end{equation}
Note also $\tilde\cB_{T',\sigma} \subset  C^0\left([0,T']; {\textstyle\cB_0}\right)$  by similarly writing $\norm{k(t)-k(t')}$ as an integral.

To estimate the operator norm of $\cK$, we write with $\sigma'<\sigma_{T'}(t)$ and some $\tau(s)$ to be chosen
\begin{align*}
\norm{\tilde F(t) k(t)}_{\sigma'}
&\leq \norm{\tilde{F}(t)\int_0^t\partial_t k(s)\,\rd s}_{\sigma'}\\
&\leq \int_0^t  \norm{\tilde F(t)}_{\cB_{\tau(s)} \to \cB_{\sigma'}}\norm{\partial_tk(s)}_{\tau(s)}\rd s\\
&\leq C_F C_L^2 \int_0^t  \frac{\norm{\partial_tk(s)}_{\tau(s)}}{\tau(s)-\sigma'}\rd s\\
&\leq C_F C_L^2 \nnorm{k}_{T',\sigma}\int_0^t\frac{\sigma\,\rd s}{(\tau(s)-\sigma')(\sigma-\tau(s))\sqrt{1-\frac{s\sigma}{T'(\sigma-\tau(s))}}}\\
&= C_F C_L^2 \nnorm{k}_{T',\sigma}\sqrt{T'}\int_0^t\frac{\sigma\,\rd s}{(\tau(s)-\sigma')\sqrt{\sigma-\tau(s)}\sqrt{T'(\sigma-\tau(s))-s\sigma}}.
\end{align*}
We choose
$$\tau(s)=\frac{\sigma(1-s/T')+\sigma'}{2}=\frac{\sigma_{T'}(s)+\sigma'}{2}$$
so that
\begin{align*}
    T'(\sigma-\tau(s))-s\sigma
    & = \frac{T'}{2}(\sigma_{T'}(s)-\sigma'),
    & 
    \tau(s)-\sigma' & =\frac{\sigma_{T'}(s)-\sigma'}{2},
    \\
    \sigma-\tau(s)& =\frac{\sigma(1+s/T')-\sigma'}{2}.
\end{align*}
This gives
\begin{align*}
\norm{\tilde F(t) k(t)}_{\sigma'}
&\leq 4C_F C_L^2 \nnorm{k}_{T',\sigma}\int_0^t\frac{\sigma\,\rd s}{(\sigma(1-s/T')-\sigma')^{3/2}\sqrt{\sigma(1+s/T')-\sigma'}}\\
&= \frac{4C_F C_L^2 \nnorm{k}_{T',\sigma}}{(\sigma-\sigma')^2}\int_0^t\frac{\sigma\,\rd s}{\left(1-\frac{s\sigma}{T'(\sigma-\sigma')}\right)^{3/2}\left(1+\frac{s\sigma}{T'(\sigma-\sigma')}\right)^{1/2}}
\\ & 
    \leq \frac{4 C_F C_L^2 T' \nnorm{k}_{T',\sigma}}{\sigma-\sigma'} 
    \int_0^{\frac{t\sigma}{T'(\sigma-\sigma')}} \frac{\rd s}{(1-s)^{3/2}}
\\
&
\leq \frac{8C_F C_L^2 T'\nnorm{k}_{T',\sigma}}{(\sigma-\sigma')\left(1-\frac{t\sigma}{T'(\sigma-\sigma')}\right)^{1/2}},
\end{align*}
where we changed variables $s \to \frac{T'(\sigma-\sigma')}{\sigma}s$, used $\sqrt{1+s}\geq 1$, and evaluated  
$\int_0^t \frac{\rd s}{(1-s)^{3/2}} = \frac{2 - 2(1-t)^{1/2}}{(1-t)^{1/2}} \leq \frac{2}{(1-t)^{1/2}}$. 
Recalling the definition of $\nnorm{\cdot}_{T',\sigma}$ we have thus proved that 
\begin{equation*}
\nnorm{\int_0^t\tilde F(s) k(s) \,\rd s}_{T',\sigma} \leq \frac{8C_F C_L^2 T'}{\sigma} \nnorm{k}_{T',\sigma}.
\end{equation*}
Thus, recalling the assumption on $T'$,
$$\norm{\cK}_{\tilde\cB_{T',\sigma}\to\tilde\cB_{T',\sigma}}
\leq \frac{8C_F C_L^2 T'}{\sigma}
\leq \frac{1}{2}.$$
Finally, applying \eqref{eq:BG_norm1} we have
$$\norm{k}_{T',\sigma}
\leq 2T'\nnorm{k}_{T',\sigma}
\leq \frac{2T'}{1-\|\cK\|}\nnorm{\int_0^t\tilde g(s) \rd s}_{T',\sigma}
\leq 4T' C_L \norm{g}_{T',\sigma}$$
where we used \eqref{eq:BG_norm2} to bound $\int^t_0 \tilde g(s) \rd s $.
We conclude with the bound $\norm{h}_{T',\sigma} \leq C_L \norm{k}_{T',\sigma}$.
This proves existence and uniqueness in the $\nnorm{\cdot}_{T',\sigma}$-norm and the bound in \eqref{eq:estim_linearized.explicit}. It remains to prove uniqueness in the $\norm{\cdot}_{T',\sigma}$-norm.

Establishing uniqueness of $h$ is the same as that for $k$ by \eqref{eq:group_L_bounded}. 
Thus, assume we have two solutions $k_1,k_2\in \cB_{T',\sigma}$. Then the difference $r=k_1-k_2$
satisfies $r(0)=0$ and $r(t)=\int_0^{t}  \tilde F r \, \rd s $.
Let $0<\alpha <1$. 
Combining \eqref{eq:BG_norm2} with \eqref{eq:bound_tilde_F}, we find
\begin{equation*}
\nnorm{r}_{\alpha T',\alpha \sigma}
\leq \norm{\partial_t r}_{\alpha T',\alpha \sigma}
= \norm{\tilde F r}_{\alpha T',\alpha \sigma}
\leq \frac{C_F C_L^2}{\sigma(1-\alpha)}  \norm{r}_{T',\sigma} < \infty.
\end{equation*}
Thus, $r\in \tilde \cB_{\alpha T', \alpha\sigma}$. Uniqueness in this space follows by the same argument as above using that the operator $\cK$ is bounded in terms of the ratio $T'/\sigma$ and this ratio is the same in the space $\tilde \cB_{\alpha T', \alpha\sigma}$.
By uniqueness in the space $\tilde \cB_{\alpha T', \alpha\sigma}$ we thus conclude that  $r(t) = 0$ for all $t\leq \alpha T'$. 
Next, since $\alpha$ was arbitrary and $r\in \cB_{T',\sigma}\subset C^0([0,T'];\cB_0)$ is continuous in time, this concludes that $r(t)=0$ for all $t\leq T'$ and thus the uniqueness of solutions in $\cB_{T',\sigma}$. 
This concludes the proof of \cref{lem:CauchyKowalesvski}. 
\qed

\section{Self-consistent geometric Kohn--Sham equations}\label{app:universal_fn}

As we have explained in \cref{rmk.reproduce.rho.S.initial}, Theorem~\ref{thm.geo.W.exists}  implies that the geometric Kohn--Sham equations~\eqref{eq:geometric_KS} can reproduce the  true Schrödinger interacting density at the expense of inserting the appropriate unique $W$. This is  scheme is not predictive, however, since it depends on the unknown Schrödinger density as an input. In TDDFT this problem is solved with the introduction of \emph{self-consistent} Kohn--Sham equations. We explain how this works in the context of geometric Kohn--Sham theory, following~\cite{MAQUI_TDDFT-26,MAQUI_continuous_long-26}.

\subsection{Universal functionals}
To state our results, we need the concept of \emph{universal functionals}. First, we give a name to the function provided by \cref{thm.geo.W.exists}.   

\begin{definition}[Geometric non-interacting functional]\label{def:W0_functional}
Let $\boldphi_0,V=V_{\rm ext},\rho$ be as in \cref{thm.geo.W.exists}. 
We denote by $W[\boldphi_0, V_{ \rm ext}, \rho]$ the (unique) function $W$ given in \cref{thm.geo.W.exists}, normalized in the manner $\int_\Lambda\rho W=0$ for all times. 
\end{definition}

Next we  recall from \cite{LauLewOld-V-26_ppt} the similar functional based on the potential $V$ instead of $W$. We need a slight generalization including an externally given $W$. We assume that it satisfies $\int W \rho = 0$, which allows a hermitian rewriting as in \cref{rmk.hermitian.rewriting}. 
Recall the current of a wavefunction $\Psi \in L^2_a(\Lambda^N) = \bigwedge^NL^2(\Lambda)$ which is given by
\begin{equation*}
j_{\Psi}(x):= 2N\Im \idotsint_{\Lambda^{N-1}}\overline{\Psi(x,x_2,...,x_N)} \nabla_x\Psi(x,x_2,...,x_N)\,\dx_2\cdots\dx_N.
\end{equation*}

\begin{theorem}[{Universal functional potential, cf.~\cite[Thm.~2.13]{LauLewOld-V-26_ppt}}]
\label{thm.universal.functional}
Let $T>0$ and $\sigma > 0$, let $V_{ee}\in L^2(\Lambda)$ be real-valued and even, let $W_{\rm ext}\in C^1([0,T];\cA_\sigma)$ be real-valued, let $\Psi_0\in L^2_a(\Lambda^N)$ satisfy 
\begin{equation}\label{eqn.Psi0.in.Bsigma}
    \norm{e^{\sigma \abs{\sum_{j=1}^N \nabla_{x_j}}} \Psi_0}_{H^2} < \infty,
\end{equation}
and let $\rho\in C^2([0,T];\cA_{\sigma})$ be such that $\int_\Lambda \rho(t) \, \rd x = N$, $\rho(t) > 0$, $\rho(0) = \rho_{\Psi_0}$ and 
$$\partial_t \rho(0,x) 
= -\nabla \cdot j_{\Psi_0} (x)
+2\rho_{\Psi_0}(x) W_{\rm ext}(0,x)
    +2\int \rd y \, \rho^{(2)}_{\Psi_0}(x,y) W_{\rm ext}(0,y).$$ 
Assume moreover that $\int_\Lambda W_{\rm ext}(t,x) \rho(t,x)\,\dx = 0$ for all times. 
Then, for some $0 < T'\leq T$ and $0 < \sigma' \leq \sigma$ there exists a (real-valued) potential $V\in C^0([0,T'];\cA_{\sigma'})$ such that 
the solution $\Psi(t)$ to 
\begin{equation}
\left\{
\begin{aligned}
    i \partial_t \Psi (t)
    & = \Biggl(
    \sum_{j=1}^N\Bigl(
        -\Delta_{x_j} 
        + V(t,x_j) 
        + i W_{\rm ext}(t,x_j)
    \Bigr)
    + \sum_{1\leq j < k \leq N} V_{ee}(x_j-x_k)
    \Biggr)
    \Psi(t), 
    \\
    \Psi(0)
    & = \Psi_0
\end{aligned}
\right.
\label{eqn.SE.universal.functional}
\end{equation}
has $\rho_{\Psi(t)} = \rho(t)$ for all $0\leq t \leq T'$.
This potential is unique in the following sense: If we have a real-valued $\tilde V\in C^0([0,T''];\cA_{\sigma''})$ for some $0< \sigma''\leq\sigma'$ and $0<T''\leq T'$ satisfying $\int_\Lambda \tilde V(t,x) \,\rd x =\int_\Lambda V(t,x) \,\rd x$
for all $t\leq T''$ and such that the solution $\tilde\Psi$ to Schrödinger's equation~\eqref{eqn.SE.universal.functional} satisfies $\rho_{\tilde\Psi}(t)=\rho(t)$ for $t\in[0,T'']$, then $\tilde V(t,x)=V(t,x)$ for all $t\in[0,T'']$ and $x\in\Lambda$.

In the case when $W_{\rm ext} = 0$, we denote this unique potential $V$ (normalized such that $\int V = 0$) by $V[\Psi_0, \rho]$. 
\end{theorem}

In \cite{LauLewOld-V-26_ppt}, the function $W_{\rm ext}$ is absent. The proof in \cite{LauLewOld-V-26_ppt} is easily adapted to include also this case. We sketch this extension in Appendix~\ref{app.V.with.W} below, for the convenience of the reader. 

\begin{remark}[Assumption of $V_{ee}$]
We assume that the interaction satisfies $V_{ee}\in L^2(\Lambda)$. This covers the periodic Coulomb interaction in 3D, which admits the Fourier coefficients $\hat V_{ee}(k) = 4\pi/|k|^2$ for $0\ne k \in 2\pi \Z^3$. 
\end{remark}

With this we may give the

\begin{definition}[Universal geometric Kohn--Sham functional]
\label{def:WKS}
Let $\Psi_0$ and $\rho$ be as in \cref{thm.universal.functional}.
Let $\boldphi_0$ be as in Definition~\ref{def:W0_functional}. We define the \emph{universal geometric Kohn--Sham functional} by
\begin{equation*}
    \boxed{W_{\mathrm{GKS}}[\Psi_0,\boldphi_0,\rho] = W[\boldphi_0, V[\Psi_0,\rho], \rho]. }
\end{equation*}
\end{definition}

In words, compared to \cref{def:W0_functional}, we have replaced the non-universal part $V_{\rm ext}$ by the universal functional $V[\Psi_0,\rho]$. These are in fact equal if and only if $\rho$ is equal to the Schrödinger density, by~\cite[Cor.~3.2]{LauLewOld-V-26_ppt}. 

\begin{remark}[The name ``universal'']
The potential $V[\Psi_0,\rho]$ and geometric Kohn--Sham functional $W_{\rm GKS}[\Psi_0,\boldphi_0,\rho]$ are ``universal'' in the sense that they do not depend on the external potential. In quantum chemistry applications, external potentials can and do vary, and one is thus interested in approximating the objects that do not depend on the applied external potential.  
\end{remark}

\subsection{Self-consistent equations}
Next, we give the rigorous justification of \emph{geometric Kohn--Sham theory} where the exact Schrödinger density is reproduced using a nonlinear purely imaginary potential. To state it, we first need to define precisely the reference exact Schrödinger density.

We consider an interacting many-body system evolving according to the time-dependent Schrödinger equation 
\begin{equation}
\left\{
\begin{aligned}
i\partial_t\Psi(t) & = \cH_{V_{\rm ext}(t)}\Psi(t), \\
\Psi(0) & =\Psi_0,
\end{aligned}
    \label{eq:Schrodinger}
\right.
\end{equation}
with the interacting $N$-body Hamiltonian (for any potential $V(x)$)
\begin{equation*}
    \cH_{V} := \sum_{j=1}^N -\Delta_{x_j} + \sum_{j=1}^N V(x_j) + \sum_{1 \leq j < k \leq N} V_{ee}(x_j-x_k), 
\end{equation*}
and the initial state $\Psi_0 \in L^2_a(\Lambda^N)$. 
The density $\rho^{\rm S}$ is then given by 
\begin{equation*}
    \rho^{\rm S}(t,x) := \rho_{\Psi(t)}(x) = N \idotsint |\Psi(t,x,x_2,\ldots,x_N)|^2 \, \rd x_2 \cdots \rd x_N. 
\end{equation*}
We recall from \cite{LauLewOld-V-26_ppt} the following.

\begin{proposition}[Interacting Schrödinger dynamics {\cite[Thm.~2.3]{LauLewOld-V-26_ppt}}]
\label{prop.rho.is.C2}
Let $T>0$ and $\sigma >0$, let $V_{ee}\in L^2(\Lambda)$ be real-valued and even, let $V\in C^0([0,T];\cA_\sigma)$ be real-valued, and let the many-body initial state $\Psi_0\in L^2_a(\Lambda^N)$ satisfy \eqref{eqn.Psi0.in.Bsigma}. 
Then, the density $\rho^{\rm S} = \rho_{\Psi}$ of the unique solution $\Psi$ of \eqref{eq:Schrodinger} satisfies, for any fixed $\sigma' < \sigma$, that $\rho^{\rm S} \in C^0([0,T];\cA_\sigma) \cap C^2([0,T];\cA_{\sigma'})$. 
\end{proposition}

Finally, to state precisely the predictive scheme, it is helpful to define precisely the (non-predictive) scheme discussed in \cref{rmk.reproduce.rho.S.initial}. From \cref{prop.rho.is.C2} we have that $\rho^{\rm S}$ satisfies the assumptions of \cref{thm.geo.W.exists} (up to reducing the time $T$ to ensure that $\rho^{\rm S}(t)\geq c>0$ for all $t\leq T$). Thus, there exists a unique solution $\boldphi^{\rm G} \in C^0([0,T'];\cA_{\sigma'})$ for some $T',\sigma'$ to 
\begin{equation}
    i \partial_t \boldphi^{\rm G}(t)
    = \left(
            -\Delta
            + V_{\rm ext}(t)
            + iW(t) - iM(t)
        \right) \boldphi^{\rm G}(t),
    \qquad
    \boldphi^{\rm G}(0) 
    = \boldphi_0,
\label{eq:KS_PhiG}
\end{equation}
with $W = W[\boldphi_0, V_{\rm ext}, \rho^{\rm S}]$ and $M = \int W \boldphi^{\rm G} (\boldphi^{\rm G})^* \, \rd x$, recall \cref{def:W0_functional}.
The solution has $|\boldphi^{\rm G}|^2=\rho^{\rm S}$. 
The predictive scheme is then a nonlinear equation, not depending on $\rho^{\rm S}$ for which the unique solution is $\boldphi^{\rm G}$. We state this precisely as follows.

\begin{corollary}[Self-consistent geometric Kohn--Sham nonlinear equations]\label{cor:GKS}
Let $T>0$ and $\sigma>0$, let $V_{ee}\in L^2(\Lambda)$ be real-valued and even, let $\Psi_0 \in \bigwedge^N L^2(\Lambda)$ satisfy \eqref{eqn.Psi0.in.Bsigma} and be so that $\rho_{\Psi_0}>0$ on $\Lambda$, let $V_{\rm ext}\in C^0([0,T];\cA_\sigma)$ be a real-valued external potential (normalized such that $\int V_{\rm ext} = 0$), and denote by $\rho^{\rm S}$ the density of the many-body Schrödinger evolution as in \cref{prop.rho.is.C2}. Upon decreasing $T$ we may assume that $\rho^{\rm S}(t,x)>0$ for every $x\in\Lambda$ and $t\leq T$. 
Let finally $\boldphi_0 \in \cA_\sigma$ be a vector of othonormal orbitals with $\abs{\boldphi_0}^2=\rho_{\Psi_0}$.

Then the vector $\boldphi^{\rm G}(t)$ from~\eqref{eq:KS_PhiG} solves the \emph{nonlinear geometric Kohn--Sham equations}
\begin{equation}
\dps
    i \partial_t \boldphi^{\rm GKS}(t)
    = \left(
            -\Delta 
            + V_{\rm ext}(t)
            + iW_{\rm GKS}(t) - i M_{\rm GKS}(t)
        \right)
    \boldphi^{\rm GKS}(t),
    \qquad
    \boldphi^{\rm GKS}(0) 
     = \boldphi_0
\label{eq:TDGKS}
\end{equation}
where 
$W_{\rm GKS} = W_{\rm GKS}\bigl[\Psi_0,\boldphi_0,\abs{\boldphi^{\rm GKS}}^2\bigr]$ and $M_{\rm GKS} = \int \boldphi^{\rm GKS} W_{\rm GKS} (\boldphi^{\rm GKS})^*$. 

This $\boldphi^{\rm G}$ is the unique solution to this nonlinear equation among all  $\boldphi\in C^0([0,T''],\cA_{\sigma''})$ satisfying $\abs{\boldphi}^2\in C^2([0,T''],\cA_{\sigma''})$ for some $0<T''\leq T'$ and $0<\sigma''\leq \sigma'$, with $\boldphi(0)=\boldphi_0$, $2\Re (\boldphi(0)^* \partial_t\boldphi(0)) = -\nabla \cdot j_{\Psi_0}$, and $\int |\boldphi(t)|^2 = N$ for all $t\leq T''$. In particular, this unique solution reproduces the exact Schrödinger density: $\abs{\boldphi^{\rm GKS}(t)}^2= |\boldphi^{\rm G}(t)|^2=\rho^{\rm S}(t)$.
\end{corollary}

\begin{proof}
First, we recall \cite[Cor.~3.2]{LauLewOld-V-26_ppt} that $V[\Psi_0,\rho^{\rm S}] = V_{\rm ext}$. Thus, $\boldphi^{\rm G}$ is indeed a solution to \eqref{eq:TDGKS} since $|\boldphi^{\rm G}|^2=\rho^{\rm S}$.

To prove the uniqueness, let $\boldphi \in C^0([0,T''];\cA_{\sigma''})$ be any other solution satisfying the assumptions. 
Without loss of generality, we assume that $\boldphi^{\rm G}$ and $\boldphi$ start to differ at time $t=0$, meaning more precisely that there exists $t_n \searrow 0$ with $\boldphi(t_n) \ne \boldphi^{\rm G}(t_n)$. (We simply relabel the time at which they start to differ by $t=0$.)

The assumptions on $\boldphi$ allow us to give meaning to the functionals $W[\boldphi_0,V_{\rm ext},|\boldphi|^2]$ and $W_{\rm GKS}[\Psi_0, \boldphi_0, |\boldphi|^2]$ until some time $T'''>0$. 

By definition of the functional $W$ in \cref{def:W0_functional}, and noting that clearly $\boldphi$ has density $|\boldphi|^2$, we thus see that $W[\boldphi_0,V_{\rm ext},|\boldphi|^2] = W_{\rm GKS}[\Psi_0, \boldphi_0, |\boldphi|^2]$. Next, from the uniqueness of $V$ in the presence of a $W$ in \cref{thm.universal.functional} we conclude that $V[\Psi_0,|\boldphi|^2]=V_{\rm ext}$. By \cite[Cor.~3.2]{LauLewOld-V-26_ppt} we conclude that $|\boldphi|^2=\rho^{\rm S}$ and thus that $W_{\rm GKS}[\Psi_0, \boldphi_0, |\boldphi|^2] = W[\boldphi_0, V_{\rm ext}, \rho^{\rm S}]$ and thus that $\boldphi = \boldphi^{\rm G}$ by uniqueness of solutions to \eqref{eq:KS_PhiG}. This contradicts that $\boldphi \ne \boldphi^{\rm G}$. We thus conclude that $\boldphi^{\rm GKS}$ is unique as stated. 
\end{proof}

\begin{remark}[Universal functionals correcting a given Hartree--Fock or DFT approximation]
    In the same vein as in Remark~\ref{rmk:HF} and following~\cite{MAQUI_TDDFT-26,MAQUI_continuous_long-26}, we can introduce universal geometric functionals correcting any given nonlinear approximation to the true interacting Schrödinger equation~\eqref{eq:Schrodinger}, that are certified to provide the same density. 
\end{remark}

\subsection{The functional potential with external geometric term (sketch of proof of \texorpdfstring{\cref{thm.universal.functional}}{Theorem \ref{thm.universal.functional}})}
\label{app.V.with.W}
We sketch here how to adapt the argument in \cite{LauLewOld-V-26_ppt} to include an externally given $W_{\rm ext}$ as in \cref{thm.universal.functional}. We discuss here only the existence; the uniqueness follows by similar modifications.

Recall that a key step in the proof in \cite{LauLewOld-V-26_ppt} consists of studying the \emph{force-balance equation} for the solution of the Schrödinger equation $i\partial_t \Psi = \cH_V \Psi$~\cite[Prop.~5.1]{LauLewOld-V-26_ppt}
\begin{equation}\label{eq:partialt^2rho}
    \partial_t^2 \rho_{\Psi(t)} 
		= - \Delta^2\rho_{\Psi(t)} - 2 K_{\rho_{\Psi(t)}} V(t)
        + Q_{\Psi(t)},
\end{equation}
where 
$
K_\rho (V)=-\nabla\cdot(\rho\nabla V)
$
and (with $\partial^i = \partial_{x^i}$ for $x=(x^1,\ldots,x^D)\in \Lambda$)
\begin{align*}
    Q_\Psi(x) 
    & = 4N\sum_{i,j=1}^D \partial^i\partial^j\int_{\Lambda^{N-1}} \rd X \,\overline{\partial^i \Psi(x,X)} \partial^j\Psi(x,X)
    \\ & \quad 
	+ 2\Delta_x  \int_\Lambda \rd y \,   \rho^{(2)}_\Psi(x,y)   V_{ee}(x-y)
    -2 \nabla_x  \cdot \int_\Lambda \rd y  \left(\nabla_x \rho^{(2)}_\Psi(x,y) V_{ee}(x-y) \right).
\end{align*}

In \eqref{eq:partialt^2rho} we then replace instances of $\rho_\Psi$ by $\rho$ and invert the operator $K_\rho$ to find $V_\Psi = \frac{1}{2}K_\rho^{-1}(-\partial_t^2\rho - \Delta^2\rho + Q_\Psi)$. With this $V_\Psi$, we then solve the nonlinear Schrödinger equation $i\partial_t \Psi = \cH_{V_\Psi} \Psi$ using a Cauchy--Kovalevskaya argument following~\cite{BaoGou-77,BaoGou-77b}. 
The argument uses (variations of) the bound
\begin{equation}\label{eqn.bdd.V.gradient}
    \norm{V_\Psi}_\sigma \leq C \left(1 +  \norm{(1+\cP^2)^{1/2}\Psi}_\sigma^2\right),
\end{equation}
where the constant $C$ depends on $\rho$. This says that $V_\Psi$ morally loses one derivative in the direction of the center of mass. 
Here we introduced, cf.~\cite{LauLewOld-V-26_ppt}
\begin{equation*}
    \norm{V}_\sigma = \norm{e^{\sigma\sqrt{-\Delta}}V}_{H^2(\Lambda)},
    \qquad
    \norm{\Psi}_\sigma = \norm{e^{\sigma|\cP|}\Psi}_{H^2(\Lambda^N)}, 
    \qquad
    \cP = \sum_{j=1}^N -i\nabla_{x_j}.
\end{equation*}
The variations of the bound \eqref{eqn.bdd.V.gradient} that are necessary for the proof are the extension to bilinear estimates where the two occurrences of $\Psi$ in $Q_\Psi$ are replaced by $\Psi_1$ and $\Psi_2$ and the inclusion of an additional factor $(1+\cP^2)^{1/2}$ in the norm. We omit these details as they are rather straightforward extensions of the bound in \eqref{eqn.bdd.V.gradient}.
We sketch the proof of \eqref{eqn.bdd.V.gradient} for the case of an external function $W=W_{\rm ext}$ as in \cref{thm.universal.functional}. Adapting slightly this bound and following the rest of the proof in \cite{LauLewOld-V-26_ppt} concludes the proof of \cref{thm.universal.functional}.

We explain next how the presence of an external $W = W_{\rm ext}$ modifies the force-balance equation \eqref{eq:partialt^2rho} and thus the nonlinear potential $V_\Psi$.
First, consider a $\Psi$ solving \eqref{eqn.SE.universal.functional} 
$i \partial_t \Psi = \cH_{V+iW} \Psi$. The continuity equation then reads
\begin{equation*}
    \partial_t\rho_\Psi = - \nabla \cdot j_{\Psi}
    +2\rho_\Psi W
    +2\int \rd y \, \rho^{(2)}_\Psi(x,y) W(y). 
\end{equation*}
Computing the time-derivative of this and rewriting the terms not involving $W$ as in \cite{LauLewOld-V-26_ppt} we thus have the modified force-balance equation \eqref{eq:partialt^2rho}
\begin{align}
    \partial_t^2 \rho_\Psi 
    & = - \Delta^2\rho_\Psi - 2 K_{\rho_\Psi} V + Q_\Psi + 2\partial_t\left[
    \rho_\Psi W + \int \rd y \, \rho^{(2)}_\Psi(x,y) W(y)
    \right]
    \nn \\ & \quad 
    - 2\nabla \cdot \left[W j_\Psi + \int \rd y \, j^{(2)}_\Psi (x,y) W(y)\right], 
\label{eqn.force-balance.modified}
\end{align}
where we denoted $j_\Psi^{(2)}(x,y) = 2N(N-1) \Im \int_{\Lambda^{N-2}} \overline{\Psi(x,y,Y)} \nabla_x \Psi(x,y,Y) \, \rd Y$. 
In \eqref{eqn.force-balance.modified} we now replace $\rho_\Psi$ by $\rho$ and invert $K_\rho$ to find the nonlinear potential $V_\Psi$. 
To invert $K_\rho$ we need that the additional terms have vanishing integral. This is not necessarily the case unless $\rho_\Psi = \rho$. Thus, we project the additional terms onto the space of mean-zero functions to define $V_\Psi$. (This projection changes slightly the proof that $V_\Psi$ reproduces the density. We omit the details.)
We next prove the bound in \eqref{eqn.bdd.V.gradient} for this modified $V_\Psi$. The terms arising from $\partial_t^2\rho, \Delta^2\rho$, and $Q_\Psi$ give appropriately bounded contributions as is shown in \cite{LauLewOld-V-26_ppt}. We compute the additional terms.

First, we have
\begin{equation*}
    \partial_t [\rho_\Psi W] = \left(- \nabla \cdot j_{\Psi}
    +2\rho_\Psi W
    +2\int \rd y \, \rho^{(2)}_\Psi(x,y) W(y)\right) W + \rho_\Psi \partial_t W.
\end{equation*}
We have to control the norm after applying $K_\rho^{-1}$ to this term. By \cite[Lem.~6.7]{LauLewOld-V-26_ppt}, $K_\rho^{-1}(1-\Delta)$ is a bounded operator such that this bound follows from
\begin{multline*}
    \norm{(1-\Delta)^{-1}\left(\left(- \nabla \cdot j_{\Psi}
    +2\rho W
    +2\int \rd y \, \rho^{(2)}_\Psi(x,y) W(y)\right) W + \rho \partial_t W\right)}_{\sigma}
    \\ 
    \leq C \left(1 + \norm{\Psi}_\sigma^2\right)
\end{multline*}
which in turn is obtained using \cite[Lem.~4.5]{LauLewOld-V-26_ppt} similarly to \cite[Lem.~5.2]{LauLewOld-V-26_ppt}.
 A similar analysis applies to $\nabla \cdot [W j_\Psi + \int \rd y \, j^{(2)}_\Psi (x,y) W(y)]$. 
As a result, these terms lead to contributions to $V_\Psi$ that are bounded as in \eqref{eqn.bdd.V.gradient}.

Second, the term $\int \rho_\Psi^{(2)} \partial_t W$ clearly gives a bounded contribution. For the other term we have 
\begin{align*}
    \int \rd y \,  \partial_t\rho^{(2)}_\Psi(x,y)  W(y)
    & = - 2 N(N-1)\Im \iint \rd y \, \rd Y \, W(y) \overline{\Psi(x,y,Y)}(\Delta_x+\Delta_y)\Psi(x,y,Y) 
\\* & \quad 
    +2 W(x)\int \rd y \, \rho^{(2)}_\Psi(x,y)  W(y)
    +2 \int \rd y  \, \rho^{(2)}_\Psi(x,y)  W(y)^2
\\* & \quad 
    + 2 \iint \rd y \, \rd z \, \rho^{(3)}_\Psi(x,y,z)  W(y)W(z). 
\end{align*}
Integrating by parts and using again ideas as in the proof of \cite[Lem.~5.2]{LauLewOld-V-26_ppt}, we get the bound 
\begin{equation*}
    \norm{K_\rho^{-1}\int \rd y \, \partial_t \rho^{(2)}_\Psi(x,y) W(y)}_\sigma \leq C \norm{\Psi}_\sigma^2. 
\end{equation*}
We conclude that also with an external $W$ we still have the bound \eqref{eqn.bdd.V.gradient} as claimed. 
\qed

\printbibliography

\end{document}